\documentclass[pdflatex,sn-basic,Numbered]{sn-jnl}

\usepackage{graphicx}
\usepackage{amsmath,amssymb}
\usepackage{booktabs,multirow,array}
\usepackage[section]{placeins}
\usepackage{subcaption}
\begin{document}

\title{A physics-informed neural network solver for isentropic Navier–Stokes flows}

\author[1]{\fnm{Tom\'as} \sur{Gandara}}\email{tomas.gandara.imilqueo@upc.edu}
\author*[1,2]{\fnm{Ramon} \sur{Codina}}\email{ramon.codina@upc.edu}
\author[1,2]{\fnm{Joan} \sur{Baiges}}\email{joan.baiges@upc.edu}

\affil[1]{\orgname{Universitat Polit\`ecnica de Catalunya},
  \orgaddress{\street{Jordi Girona 1-3, Edifici C1},
    \city{Barcelona}, \postcode{08034}, \country{Spain}}}
\affil[2]{\orgname{Centre Internacional de M\`etodes Num\`erics en Enginyeria (CIMNE)},
  \orgaddress{\street{Edifici C1, Campus Nord UPC, Gran Capit\`a S/N},
    \city{Barcelona}, \postcode{08034}, \country{Spain}}}

\abstract{The isentropic Navier--Stokes equations provide a velocity--pressure formulation to study coupled flow and acoustic phenomena. The fidelity of physics-informed neural networks (PINNs) in reproducing vortex shedding and associated pressure fluctuations within this formulation remains insufficiently characterized. This study develops a PINN solver that retains the nonlinear pressure--density coupling in the normalized governing residuals. For flow past a circular cylinder in a truncated domain, the solver combines perfectly matched layer (PML) damping with sequential training over consecutive time windows. Steady and unsteady manufactured solutions are used for verification, and stabilized finite element method (FEM) solutions serve as references for flow over a backward-facing step and past a circular cylinder. In the steady manufactured cases, the selected training configuration reduces relative $L^2$ errors from the order of $10^{-4}$ to the order of $10^{-6}$. In the unsteady cases, accuracy depends on the training configuration and time horizon. In the backward-facing step, the PINN reproduces the changes in primary recirculation between the incompressible and isentropic configurations. Initialized from a developed FEM flow field, the PINN sustains vortex shedding in the cylinder case without fitting the subsequent reference trajectory. The dominant pressure peaks fall within the same frequency bins as the FEM peaks, while the transverse wake velocity develops a phase shift and the pressure spectra show discrepancies in peak amplitudes and weaker components. These results support the feasibility of the solver for the investigated flows and show that the recovered fidelity depends on the observable.}


\maketitle

\section{Introduction}
\label{sec:Intro}
The Navier--Stokes equations provide a general framework for describing fluid flows. Numerical models commonly adopt either incompressible or compressible formulations. Fully compressible formulations typically include an energy equation and are used to describe flows with significant compressibility effects, including transonic and supersonic regimes, but can present numerical difficulties and higher computational costs at low Mach numbers~\cite{PONT201811}. For barotropic Euler flow, Bruel et al.~\cite{BRUEL2019723} showed that some low-Mach corrections designed for steady flows can excessively damp acoustic waves. When heat transfer and entropy variations can be neglected, an isentropic closure can be adopted~\cite{oosthuizen1997compressible}. This closure establishes an algebraic relation between pressure and density, avoiding an independent energy equation while retaining their thermodynamic coupling within a velocity--pressure formulation. This approach has been developed using the finite element method (FEM)~\cite{PONT201811} and provides a basis for studying coupled flow and acoustic phenomena at low and moderate Mach numbers.

Aeroacoustics refers to the generation and propagation of sound by unsteady flows in a compressible medium. Flow past a circular cylinder provides a representative example, in which periodic vortex shedding produces pressure fluctuations and radiated sound~\cite{INOUE_HATAKEYAMA_2002}. Hydrodynamic and acoustic disturbances can differ considerably in amplitude and spatial extent: hydrodynamic fluctuations are generally concentrated near the source region and wake, whereas acoustic waves can propagate far beyond the characteristic length of the flow. In computational aeroacoustics (CAA), one approach is to compute the hydrodynamic and acoustic fields separately. For the cylinder dipole tone at low Mach number, Seo and Moon~\cite{SEO2006702} used an incompressible flow solution to drive the linearized perturbed compressible equations (LPCE). Since computational domains are necessarily truncated, nonreflecting boundary conditions (NRBCs) and absorbing layers are employed to reduce spurious reflections at artificial boundaries~\cite{annurev:/content/journals/10.1146/annurev.fluid.36.050802.121930,HU2008336}. Perfectly matched layers (PMLs), originally introduced by B\'erenger~\cite{BERENGER1994185}, provide one such treatment. In this work, PML damping is incorporated into the isentropic formulation following Pont et al.~\cite{PONT201811}.

Physics-informed neural networks (PINNs)~\cite{RAISSI2019686} provide a neural-network-based framework for approximating solutions to partial differential equations (PDEs). The network maps spatial and temporal coordinates to the unknown fields, while the governing equation residuals, boundary conditions, and initial conditions are incorporated into a composite loss function. The required derivatives are computed through automatic differentiation~\cite{Baydin2018}. This approach avoids a conventional mesh discretization of the governing equations and can be used with observational data or as a data-free solver, relying on the governing equations and prescribed conditions during training. For the velocity--pressure formulation considered here, this approach avoids the need to select a compatible pair of finite element spaces for velocity and pressure. However, PINN training can be difficult for problems dominated by convection, long temporal horizons, or multiple scales~\cite{Cuomo2022}. Developments in network architectures, feature representations, loss weighting, optimization algorithms, and temporal training strategies have sought to address these difficulties~\cite{wang2023expertsguidetrainingphysicsinformed}.

Applications to incompressible Navier--Stokes equations cover both steady and unsteady flows. For the cylinder wake at $\mathrm{Re}=100$, Jin et al.~\cite{JIN2021109951} used direct numerical simulation (DNS) data to prescribe initial and boundary conditions for training their NSFnets in a downstream subdomain. Predicting the evolution of separated flows, however, remains challenging. Chuang and Barba~\cite{chuang2023predictivelimitationsphysicsinformedneural} reported that data-free PINNs, under the configurations they investigated, converged towards steady solutions rather than recovering vortex shedding past a circular cylinder at $\mathrm{Re}=200$. In contrast, Wang et al.~\cite{wang2023expertsguidetrainingphysicsinformed} obtained a qualitative representation of vortex shedding at $\mathrm{Re}=100$ using advanced training strategies and an initial condition obtained from a coarse CFD simulation. Jiang and Chen~\cite{JIANG2025104304} also reproduced vortex shedding past a two-dimensional square cylinder using a gradient-free PINN formulation, comparing the Strouhal number and aerodynamic force coefficients with reference results. These studies motivate evaluating not only the recovery of unsteady flow structures but also the fidelity of their associated physical observables.

For compressible flows, PINN studies have considered steady parametric Euler problems~\cite{WASSING2024106164} and steady Navier--Stokes problems retaining the energy equation~\cite{SONG2026100679}. In transient gas transport, Strelow et al.~\cite{STRELOW2023112041} evaluated PINNs for the one-dimensional isentropic Euler equations. Kim and Zaki~\cite{KIM2025113910} used Multi-EDNN to simulate compressible Taylor--Green flow at $\mathrm{Ma}=0.1$ by advancing the network parameters in time. Other studies have applied PINNs to acoustic and aeroacoustic problems governed by the linearized Euler equations~\cite{ugur2025} or to frequency-domain wave propagation with PML treatment~\cite{WU2023}. The coupled prediction of vortex shedding and associated pressure fluctuations has received comparatively little attention in PINN studies of low-Mach isentropic Navier--Stokes flows. Here, we examine how faithfully a PINN predicts these dynamics in a truncated domain when advanced from a prescribed initial state without fitting a reference trajectory.

This study develops and evaluates a PINN solver for the isentropic Navier--Stokes equations in a normalized velocity--pressure formulation that retains the nonlinear coupling between pressure and density. Several architectural and training strategies are examined, and representative configurations are selected for each benchmark through targeted sensitivity analyses, without seeking a universal ranking of individual techniques. For transient simulations in truncated domains, the solver incorporates PML damping into the governing residuals and advances the solution through consecutive training windows.

Through three benchmark problems, the study examines how these strategies influence approximation accuracy, convergence, and the prediction of transient flow dynamics and associated pressure fluctuations. First, the method of manufactured solutions (MMS) is used to verify the resulting solver for the incompressible and isentropic formulations in steady and unsteady regimes. The steady tests assess approximation accuracy, while the unsteady tests examine sensitivity to training configurations and temporal horizons. Second, the backward-facing step (BFS) problem examines steady separated flows in both formulations, focusing on primary recirculation measures and localized flow structures. Finally, an aeolian-tone problem in a compact computational domain investigates transient vortex shedding and associated pressure fluctuations. The MMS predictions are compared with exact manufactured solutions, while BFS and aeolian-tone predictions are assessed against stabilized FEM reference solutions. The comparisons consider field errors, flow observables, temporal signals, and spectral characteristics. For the aeolian-tone problem, a developed FEM flow field provides the initial condition, while the subsequent evolution is predicted without using reference trajectory data for training.

The remainder of this paper is organized as follows. Section~\ref{sec:2Gob} presents the incompressible and isentropic governing equations, including the thermodynamic closure, boundary conditions, normalized formulation, and PML treatment. Section~\ref{sec:Methodology} describes the stabilized FEM and PINN numerical frameworks. Section~\ref{sec4:Implementation} details the numerical implementation and the configurations adopted for the MMS, BFS, and aeolian-tone benchmarks. Section~\ref{sec5:numerical} presents the numerical results for the three problems and discusses the results across the complete benchmark sequence and their implications for the use of PINNs in isentropic flow and aeroacoustic problems. Finally, Section~\ref{sec:6concl} summarizes the main conclusions of the study.

\section{Governing equations and physical formulation}
\label{sec:2Gob}

\subsection{Isentropic formulation and constitutive closure}\label{subsec:2.1_isen}

For an ideal gas under the isentropic assumption, pressure and density satisfy the following relation (see \cite{oosthuizen1997compressible}):
\begin{equation}
\frac{p}{\rho^{\gamma}} = C\qquad (\text{a constant}),
\label{eq:isen}
\end{equation}
where \(p\) and \(\rho\) denote the static thermodynamic pressure and density fields, respectively, and \(\gamma := c_p/c_v\) is the specific heat ratio, with \(c_p\) and \(c_v\) denoting the specific heat capacities at constant pressure and constant volume, respectively. 

Stagnation conditions are obtained when the flow at a given point is brought to rest isentropically. The static and stagnation properties are related by
\begin{align}
\frac{\rho_0}{\rho}
&=
\left(
1+\frac{\gamma-1}{2}\,\mathrm{Ma}^2
\right)^{\frac{1}{\gamma-1}},
\label{eq:stagn_rho}
\\
\frac{p_0}{p}
&=
\left(
1+\frac{\gamma-1}{2}\,\mathrm{Ma}^2
\right)^{\frac{\gamma}{\gamma-1}}.
\label{eq:stagn_p}
\end{align}
Here, \((\cdot)_0\) denotes stagnation properties. The local Mach number is defined as $\mathrm{Ma}(\mathbf{x},t)=\frac{\lVert\mathbf{u}(\mathbf{x},t)\rVert}{c_0},$ where $\mathbf{u}$ is the pointwise velocity and \(c_0\) is the speed of sound under stagnation conditions. When a characteristic Mach number is required for a given benchmark, the corresponding characteristic velocity \(U\) is used instead, leading to the reference value $\mathrm{Ma}_{\mathrm{ref}}=\frac{U}{c_0}$.

For an ideal gas, the stagnation speed of sound is $c_0 = \sqrt{\frac{\gamma R \Theta_0}{M}}$, where \(R\) is the universal gas constant, \(M\) is the molar mass, and \(\Theta_0\) is the stagnation temperature. All quantities are expressed in SI units. The stagnation quantities \(p_0\), \(\rho_0\), and \(\Theta_0\) are assumed to be constant reference thermodynamic quantities. Combining Eqs.~\eqref{eq:stagn_rho} and \eqref{eq:stagn_p} gives
\begin{equation}
\frac{p}{p_{0}} = \left( \frac{\rho}{\rho_{0}} \right)^{\!\gamma}.
\label{eq:p0rho0}
\end{equation}

The stagnation speed of sound can equivalently be expressed as
\begin{equation}
    c_0^2 = \gamma \frac{p_0}{\rho_0}.
    \label{eq:stagnc_0}
\end{equation} 

Differentiating Eq.~\eqref{eq:p0rho0} with respect to time and using Eq.~\eqref{eq:stagn_rho} together with the ideal-gas relation at stagnation conditions, i.e. $p_{0} M = \rho_{0} R \Theta_{0}$, yields
\begin{equation}
\frac{\partial p}{\partial t} = \gamma\,\frac{p_{0}}{\rho_{0}} \left( 1 + \frac{\gamma-1}{2}\,\mathrm{Ma}^{2}\right)^{-1} \frac{\partial \rho}{\partial t} = \gamma\,\frac{R \Theta_0}{M} \left( 1 + \frac{\gamma-1}{2}\,\mathrm{Ma}^{2}\right)^{-1} \frac{\partial \rho}{\partial t} .
\label{eq:dpdt_intermediate}
\end{equation}

Introducing the local speed of sound,
\begin{equation}
    c = c_0 \left( 1 + \frac{\gamma-1}{2}\,\mathrm{Ma}^{2}\right)^{-\frac{1}{2}},
    \label{eq:localc}
\end{equation}
and using Eq.~\eqref{eq:stagnc_0}, Eq.~\eqref{eq:dpdt_intermediate} can be rewritten as
\begin{equation}
\frac{\partial p}{\partial t} = c^{2}\,\frac{\partial \rho}{\partial t}.
\label{eq:dpdt}
\end{equation}

An analogous derivation for the spatial gradient gives
\begin{equation}
\nabla p = c^{2}\,\nabla \rho.
\label{eq:gradp}
\end{equation}

In addition, Eq.~\eqref{eq:p0rho0} gives the density as an algebraic function of the pressure, and the local speed of sound follows from the isentropic derivative $c^2 = \mathrm{d}p/\mathrm{d}\rho = \gamma p/\rho$:
\begin{align}
\rho
&=
\rho(p)
=
\rho_0
\left(
\frac{p}{p_0}
\right)^{\frac{1}{\gamma}},
\label{eq:closure_rho}
\\
c
&=
c(p)
=
\sqrt{\gamma\frac{p}{\rho}}.
\label{eq:closure_rel__c2}
\end{align}

These relations eliminate the need for an explicit energy equation, leaving velocity and pressure as the only independent fields. The density and local speed of sound are consequently recovered algebraically from the thermodynamic pressure.

\subsection{Governing equations}

Let \(\Omega\) be an open bounded domain in \(\mathbb{R}^d\), with \(d=2\) or \(3\), occupied by the fluid over the time interval \([0,T]\), and let \(\Gamma=\partial\Omega\) denote its boundary. We consider a Newtonian fluid under isentropic compressible-flow conditions. The viscous stress tensor is defined under the Stokes hypothesis, for which the second coefficient of viscosity satisfies \(\lambda=-2\mu/3\). The equations for conservation of linear momentum and mass read, respectively,
\begin{align}
\rho\left(\frac{\partial \mathbf{u}}{\partial t} + (\mathbf{u}\cdot\nabla)\mathbf{u}\right) - \mu\nabla^{2}\mathbf{u} - \frac{1}{3}\mu\,\nabla(\nabla\cdot\mathbf{u}) + \nabla p  &= \mathbf{f} &&\text{in } \Omega\times[0,T], \label{eq:momentum}\\
\frac{\partial \rho}{\partial t} + \mathbf{u}\cdot\nabla\rho + \rho\,\nabla\cdot\mathbf{u} &= 0 &&\text{in } \Omega\times[0,T]. \label{eq:continuity_rho}
\end{align}
Here, \(\mathbf{u}:\Omega\times(0,T)\rightarrow\mathbb{R}^d\) is the velocity field, \(\mu\) is the constant dynamic viscosity, and \(\mathbf{f}\) denotes the body-force density per unit volume.

Substituting Eqs.~\eqref{eq:dpdt} and \eqref{eq:gradp} into the mass conservation equation yields
\begin{equation}
\frac{1}{c^2}
\left(
\frac{\partial p}{\partial t}
+
\mathbf{u}\cdot\nabla p
\right)
+
\rho \nabla\cdot\mathbf{u}
=
0
\quad\text{in }\Omega\times[0,T].
\label{eq:continuity_p}
\end{equation}

For comparison, the incompressible Navier--Stokes equations considered in this work are
\begin{align}
\rho
\left(
\frac{\partial\mathbf{u}}{\partial t}
+
(\mathbf{u}\cdot\nabla)\mathbf{u}
\right)
-\mu\nabla^2\mathbf{u}
+\nabla p
&=
\mathbf{f}
&&\text{in }\Omega\times[0,T],
\label{eq:momentum_incomp}
\\
\nabla\cdot\mathbf{u}
&=
0
&&\text{in }\Omega\times[0,T],
\label{eq:continuity_incomp}
\end{align}
where \(\rho\) and \(\mu\) are the constant density and dynamic viscosity, respectively.

\subsection{Classical initial and boundary conditions}

To define the isentropic initial-boundary value problem, let the boundary \(\Gamma\) be partitioned into two disjoint subsets, \(\Gamma_D\) and \(\Gamma_N\), such that \(\Gamma = \Gamma_D \cup \Gamma_N\) and \(\Gamma_D \cap \Gamma_N = \emptyset\), on which Dirichlet and traction (natural) conditions are imposed, respectively. Denoting by \(\mathbf{u}_{\rm{IC}}\) and \(p_{\rm{IC}}\) the initial velocity and pressure fields, the classical conditions are
\begin{align}
\mathbf{u}(\mathbf{x},t)
&=
\mathbf{g}(\mathbf{x},t)
&&\text{on }\Gamma_D\times[0,T],
\label{eq:bc_D}
\\
\boldsymbol{\sigma}(\mathbf{u},p)\,\mathbf{n}
&=
\mathbf{h}(\mathbf{x},t)
&&\text{on }\Gamma_N\times[0,T],
\label{eq:bc_N}
\\
\mathbf{u}(\mathbf{x},0)
&=
\mathbf{u}_{\rm{IC}}(\mathbf{x})
&&\text{in }\Omega,
\label{eq:icu}
\\
p(\mathbf{x},0)
&=
p_{\rm{IC}}(\mathbf{x})
&&\text{in }\Omega.
\label{eq:icp}
\end{align}
Here, \(\mathbf{n}\) is the outward unit normal to \(\Gamma\), and the Cauchy stress tensor for an isentropic Newtonian fluid satisfying the Stokes hypothesis is \(\boldsymbol{\sigma}(\mathbf{u},p) = -p\,\mathbf{I} + \mu\bigl(\nabla\mathbf{u} + (\nabla\mathbf{u})^{T}\bigr) - \tfrac{2}{3}\mu(\nabla\cdot\mathbf{u})\,\mathbf{I}\). The functions $\mathbf{g}$ and $\mathbf{h}$ denote the prescribed velocity and traction, respectively.

For the incompressible system in Eqs.~\eqref{eq:momentum_incomp}--\eqref{eq:continuity_incomp}, the velocity and traction boundary conditions, as well as the initial velocity condition, retain the same form. Since \(\nabla\cdot\mathbf{u}=0\), the Cauchy stress tensor reduces to \(\boldsymbol{\sigma}(\mathbf{u},p)=-p\mathbf I+\mu(\nabla\mathbf u+(\nabla\mathbf u)^T)\). The pressure acts as a constraint variable rather than as an independently evolved field.

\subsection{Perfectly Matched Layer for domain truncation}
\label{subsec:2.4PML}

In the analysis of acoustic wave propagation, the physical domain of interest is generally unbounded and must therefore be truncated to a finite computational domain. The extent of this domain must be selected to balance the computational cost, in terms of the number of degrees of freedom, with the spatial resolution required to resolve both the flow and acoustic scales.

In this work, we adopt the PML technique, originally introduced by B\'erenger for electromagnetic waves~\cite{BERENGER1994185} and subsequently extended to acoustic and aeroacoustic applications (see~\cite{Liu1997,HU2008336} for further details). The PML attenuates outgoing waves before they reach the artificial boundary, reducing spurious reflections and backscattering. Following Pont et al.~\cite{PONT201811}, damping terms are introduced directly into the nonlinear isentropic momentum and continuity equations, without linearization or coordinate transformation. Unlike the outlet-adjacent layer considered in that work, the present configuration employs a radial absorbing layer adjacent to the artificial outer boundary.

Let \(\Omega_{\mathrm{PML}}\) denote the region where the PML is active and $r=||\mathbf{x}- \mathbf{x}_{\rm ctr}||$ the radial distance from the center $\mathbf{x}_{\rm ctr}$ of the computational domain. The contribution added to the left-hand side of the momentum equation~\eqref{eq:momentum} is
\begin{equation}
\mathbf{R}_{\mathrm{PML}}^{u}
=
\hat{\alpha}(\mathbf{x})
\left(
\mathbf{u}
-
\mathbf{u}_{\mathrm{ref}}
\right),
\end{equation}
while the corresponding contribution to the continuity equation~\eqref{eq:continuity_p} is
\begin{equation}
R_{\mathrm{PML}}^{p}
=
\rho\alpha(\mathbf{x})\,p.
\end{equation}
Here, $
\hat{\alpha} := \alpha\rho^{2}c^{2}$,
and \(\alpha(\mathbf{x})\geq0\) is the spatially varying damping coefficient. The first contribution drives the velocity towards the prescribed reference velocity \(\mathbf{u}_{\mathrm{ref}}\), while the second damps the pressure within the absorbing layer. In the implementation, the pressure entering the PML damping term is measured relative to the prescribed static reference pressure, as detailed in Section~\ref{subsec:common_physical}. Both contributions vanish where \(\alpha=0\), leaving the original governing equations unchanged outside the PML region.

While a quiescent far field permits \(\mathbf{u}_{\mathrm{ref}}=\mathbf{0}\), the present aeroacoustic configuration uses a non-zero reference velocity consistent with the prescribed inflow, avoiding artificial damping towards rest within the PML.

The damping coefficient is prescribed as
\begin{equation}
\alpha(r)
=
\begin{cases}
0,
&
\text{in }\Omega\backslash\Omega_{\rm PML},
\\[6pt]
\displaystyle
\alpha_{\rm PML}
\frac{(r-r_0)^2}{(r_f-r_0)^3}
\bigl(-2r+3r_f-r_0\bigr),
&
\text{in }\Omega_{\rm PML},
\end{cases}
\label{eq:alpha_profile}
\end{equation}
where \(r_0\) marks the interface between the physical region and the PML, \(r_f\) is the outer radius of the computational domain, and \(\alpha_{\rm PML}>0\) controls the strength of the absorption. The profile is constructed so that both \(\alpha\) and its derivative with respect to \(r\) vanish at \(r=r_0\), providing a smooth transition between the physical and absorbing regions. The PML modifies the governing equations only within the absorbing layer.

\subsection{Normalized formulation}
\label{subsec:normalized_formulation}

The FEM reference solution is computed directly from the dimensional governing equations presented above, whereas the PINNs employ a normalized formulation to improve the numerical scaling of variables and PDE residuals during training.

For the normalization, characteristic length and velocity scales, \(L\) and \(U\), are defined together with the corresponding convective time scale \(T_{\mathrm{ref}}=L/U\), the reference density \(\rho_{\mathrm{ref}}\), and the pressure scale \(
p_{\mathrm{dyn}}=\rho_{\mathrm{ref}}U^2.\)

The corresponding Reynolds number is
\begin{equation*}
\mathrm{Re}=\frac{\rho_{\mathrm{ref}}UL}{\mu}.
\end{equation*}
Here, \(\rho_{\mathrm{ref}}\) is introduced as a characteristic scaling quantity and is not, in general, identical to the stagnation density \(\rho_0\). Likewise, \(p_{\mathrm{dyn}}\) is a pressure scale and is distinct from both the stagnation pressure \(p_0\) and any static reference pressure used in the implementation.

Throughout this subsection, the superscript \((\cdot)^*\) denotes dimensionless quantities. The normalized variables are defined as
\begin{equation}
\begin{gathered}
\mathbf{x}^*
=
\frac{\mathbf{x}}{L},
\qquad
t^*
=
\frac{Ut}{L},
\qquad
\mathbf{u}^*
=
\frac{\mathbf{u}}{U},
\\
p^*
=
\frac{p}{p_{\mathrm{dyn}}},
\qquad
\rho^*
=
\frac{\rho}{\rho_{\mathrm{ref}}},
\qquad
\mathbf{f}^*=\frac{L\mathbf{f}}{\rho_{\mathrm{ref}}U^2},
\qquad
\nabla^*
=
L\nabla,
\end{gathered}
\end{equation}
and the dimensionless speed of sound is
\begin{equation*}
c^*=\frac{c}{U}.
\end{equation*}

The corresponding dimensionless stagnation quantities are
\begin{equation*}
\rho_0^*
=
\frac{\rho_0}{\rho_{\mathrm{ref}}},
\qquad
p_0^*
=
\frac{p_0}{p_{\mathrm{dyn}}}.
\end{equation*}

The normalized spatial domain and time horizon are given by \(\Omega^*=\{\mathbf{x}/L:\mathbf{x}\in\Omega\}\) and \(T^*=UT/L\), respectively.

Using the characteristic scales introduced above, the isentropic Navier--Stokes equations can be written in normalized form as
\begin{align}
\rho^*
\left(
\frac{\partial\mathbf{u}^*}{\partial t^*}
+
\mathbf{u}^*\cdot\nabla^*\mathbf{u}^*
\right)
+
\nabla^*p^*
-
\frac{1}{\mathrm{Re}}\nabla^{*2}\mathbf{u}^*
-
\frac{1}{3\mathrm{Re}}
\nabla^*
\left(
\nabla^*\cdot\mathbf{u}^*
\right)
&=
\mathbf{f}^*,
\label{eq:nondim_momentum_isen}
\\[2mm]
\frac{1}{c^{*2}}
\left(
\frac{\partial p^*}{\partial t^*}
+
\mathbf{u}^*\cdot\nabla^*p^*
\right) + \rho^*\,\nabla^*\cdot\mathbf{u}^*
&=
0.
\label{eq:nondim_continuity_isen}
\end{align}

The normalized isentropic closure relations are
\begin{align}
\rho^*
&=
\rho_0^*
\left(
\frac{p^*}{p_0^*}
\right)^{1/\gamma},
\label{eq:nondim_closure_rho}
\\
c^{*2}
&=
\gamma\frac{p^*}{\rho^*}.
\label{eq:nondim_closure_c}
\end{align}
In Eqs.~\eqref{eq:nondim_closure_rho} and~\eqref{eq:nondim_closure_c}, $p^*$ denotes the normalized absolute thermodynamic pressure, reconstructed from the pressure perturbation as described in Section~\ref{subsec:common_physical}.

The Mach number does not appear as an explicit independent parameter in the normalized residuals. Its effect is instead contained in the thermodynamic reference state through $\frac{c_0}{U} = \frac{1}{\mathrm{Ma}_{\mathrm{ref}}}$, together with the corresponding values of \(\rho_0^*\) and \(p_0^*\).

For completeness, taking \(\rho_{\mathrm{ref}}=\rho\), the incompressible Navier--Stokes equations in normalized form are
\begin{align}
\frac{\partial\mathbf{u}^*}{\partial t^*}
+
\mathbf{u}^*\cdot\nabla^*\mathbf{u}^*
+
\nabla^*p^*
-
\frac{1}{\mathrm{Re}}\nabla^{*2}\mathbf{u}^*
&=
\mathbf{f}^*,
\label{eq:nondim_momentum_incomp}
\\[2mm]
\nabla^*\cdot\mathbf{u}^*
&=
0.
\label{eq:nondim_continuity_incomp}
\end{align}

The steady formulation for both cases is obtained by setting $\frac{\partial}{\partial t^*}\equiv0$, which yields the stationary systems used in the steady-state benchmarks.

The boundary and initial conditions for the isentropic equations are normalized using the same characteristic scales, defining
\[
\mathbf{g}^*=\frac{\mathbf{g}}{U},
\qquad
\boldsymbol{\sigma}^*=\frac{\boldsymbol{\sigma}}{\rho_{\mathrm{ref}}U^2},
\qquad
\mathbf{h}^*=\frac{\mathbf{h}}{\rho_{\rm{ref}}U^2}.
\]

On \(\Gamma^*=\partial\Omega^*\), where \(\Gamma_D^*\) and \(\Gamma_N^*\) denote the normalized images of \(\Gamma_D\) and \(\Gamma_N\), respectively, we prescribe
\begin{align}
\mathbf{u}^*(\mathbf{x}^*,t^*)
&=
\mathbf{g}^*(\mathbf{x}^*,t^*)
&&\text{on }\Gamma_D^*\times[0,T^*],
\label{eq:nondim_bc_D}
\\
\boldsymbol{\sigma}^*(\mathbf{u}^*,p^*)\,\mathbf{n}
&=
\mathbf{h}^*(\mathbf{x}^*,t^*)
&&\text{on }\Gamma_N^*\times[0,T^*].
\label{eq:nondim_bc_N}
\end{align}

The normalized initial conditions are
\begin{align}
\mathbf{u}^*(\mathbf{x}^*,0)
&=
\mathbf{u}^{*}_{\rm{IC}}(\mathbf{x}^*)
&&\text{in }\Omega^*,
\label{eq:nondim_ic_u}
\\
p^*(\mathbf{x}^*,0)
&=
p^{*}_{\rm{IC}}(\mathbf{x}^*)
&&\text{in }\Omega^*.
\label{eq:nondim_ic_p}
\end{align}

The PML damping terms are normalized using the same characteristic scales introduced above. Let $r^*=r/L$ denote the normalized radial distance from the center of $\Omega^*$, and let $r_0^*=r_0/L$ and $r_f^*=r_f/L$ denote the normalized radii of the inner and outer PML interfaces, respectively. The normalized PML region is denoted by $\Omega_{\mathrm{PML}}^*$. With the normalized damping amplitude $\eta_{\mathrm{PML}}=\rho_{\mathrm{ref}}UL\,\alpha_{\mathrm{PML}}$, the damping profile is given by
\begin{equation}
\alpha^*(r^*)
=
\begin{cases}
0,
&
\text{in }\Omega^*\backslash\Omega_{\rm PML}^*,
\\[6pt]
\displaystyle
\eta_{\rm PML}
\frac{(r^*-r_0^*)^2}{(r_f^*-r_0^*)^3}
\bigl(
-2r^*+3r_f^*-r_0^*
\bigr),
&
\text{in }\Omega_{\rm PML}^*.
\end{cases}
\label{eq:alpha_star_profile}
\end{equation}

The normalized PML contributions added to the left-hand sides of the momentum and continuity equations are, respectively,
\begin{align}
\mathbf{R}_{\mathrm{PML}}^{u*}
&=
\alpha^*(r^*)\,\rho^{*2}c^{*2}
\bigl(
\mathbf{u}^*
-
\mathbf{u}_{\mathrm{ref}}^*
\bigr),
\label{eq:pml_mom_nondim}
\\
R_{\mathrm{PML}}^{p*}
&=
\rho^*\,\alpha^*(r^*)\,p^*.
\label{eq:pml_cont_nondim}
\end{align}

All PINN solutions are obtained using the normalized governing equations. In the isentropic formulation, the density is evaluated through the nonlinear closure using the absolute pressure expressed in terms of the normalized pressure variable. For notational simplicity, the superscript \((\cdot)^*\) is omitted in the subsequent PINN formulation and manufactured solution expressions. Physical configurations and dimensional results are reported with their corresponding units.

\section{Numerical frameworks}
\label{sec:Methodology}

The numerical frameworks employed in this work are described below. First, the stabilized finite element solver used to generate the FEM reference solutions is presented. Next, the PINN methodology is introduced, including the standard formulation and the architectural and training extensions considered in this work.

\subsection{FEM framework}
\label{sec:FEM}

The FEM reference solutions used in this work are obtained with a stabilized finite element solver developed by the research group. The solver is based on the isentropic formulation of the Navier--Stokes equations and employs the unified framework proposed by Pont et al.~\cite{PONT201811}. The incompressible formulation is recovered in the zero Mach number limit, allowing both flow regimes to be treated within the same numerical framework.

The spatial discretization is based on the Galerkin finite element method. For incompressible flow, the discrete inf--sup condition requires a compatible choice of velocity and pressure spaces. Stabilization allows the use of equal-order interpolation and also addresses instabilities in convection-dominated regimes. The solver therefore employs the Algebraic Sub-Grid Scale (ASGS) stabilization within the Variational Multiscale (VMS) framework~\cite{HUGHES19983}. The ASGS method was originally developed for incompressible flows in~\cite{CODINA200061} and subsequently extended to isentropic flows in~\cite{PONT201811}. The ASGS method belongs to the family of residual-based stabilization techniques, in which additional terms proportional to the residuals of the governing equations are introduced into the discrete formulation.

For transient problems, time integration is performed
using the second-order backward differentiation formula
(BDF2), with the first time step computed using the
first-order scheme (BDF1). The nonlinear problem at each time step is solved using a Picard fixed-point iteration. At each iteration, the quantities entering the nonlinear terms are evaluated from the previous Picard iterate, resulting in a sequence of linearized systems that are solved successively until the prescribed convergence criterion is reached. For the isentropic formulation, the density and speed of sound are evaluated from the available pressure iterate and updated as the nonlinear iteration proceeds. At each time level, the BDF discretization uses the converged solutions from preceding time levels, while the converged state initializes the nonlinear iteration at the subsequent time level. The linearized systems are assembled and solved monolithically, with velocity and pressure treated as coupled unknowns.

\subsection{PINN framework}
\label{sec:3.2PINN}

\subsubsection{Standard PINN formulation}
\label{subsec:3.2.1PINN}

PINNs~\cite{RAISSI2019686} approximate PDE solutions using a mesh-free approach based on the minimization of a composite loss function. In general, the governing equations can be written as
\begin{equation*}
\mathcal{F}[\boldsymbol{\phi}](\mathbf{x},t)
=
\mathbf{0},
\qquad
\mathbf{x}\in\Omega,\quad t\in(0,T],
\end{equation*}
where \(\boldsymbol{\phi}\) denotes the solution field and the operator \(\mathcal{F}[\cdot]\) represents the governing PDE system introduced in Section~\ref{sec:2Gob}.

The corresponding initial and boundary conditions are written as
\begin{align*}
\boldsymbol{\phi}(\mathbf{x},0)
&=
\boldsymbol{\phi}_{\mathrm{IC}}(\mathbf{x}),
&&\mathbf{x}\in\Omega,
\\
\mathcal{B}[\boldsymbol{\phi}](\mathbf{x},t)
&=
\mathbf{0},
&&\mathbf{x}\in\partial\Omega,\quad t\in[0,T],
\end{align*}
where \(\mathcal{B}[\cdot]\) denotes the boundary operator
associated with the prescribed boundary condition. The initial
condition is included for transient problems.

The solution is represented by a neural network \(\boldsymbol{\phi}_{\theta}(\mathbf{x},t)\), where \(\theta\) denotes the trainable parameters. For the flow problems considered here, the network outputs the velocity and pressure fields, while the density and speed of sound in the isentropic formulation are recovered algebraically from the pressure through the constitutive relations defined in Section~\ref{subsec:2.1_isen}. The governing equations are enforced in strong form, with the required spatial and temporal derivatives evaluated by automatic differentiation~\cite{Baydin2018}. The velocity and pressure predictions are coupled through the momentum and continuity residuals, whose contributions are minimized jointly in the training loss.

The PDE residual is evaluated at interior spatiotemporal collocation points \((\mathbf{x}_i^{\mathrm{PDE}},t_i^{\mathrm{PDE}})\in\Omega\times(0,T]\). The boundary residual is evaluated at boundary collocation points \((\mathbf{x}_i^{\mathrm{bc}},t_i^{\mathrm{bc}})\in\partial\Omega\times[0,T]\), and the initial-condition residual is evaluated at points \(\mathbf{x}_i^{\mathrm{ic}}\in\Omega\) at the initial time \(t=0\). These residuals are defined as
\begin{equation}
\begin{aligned}
\mathcal{R}_{\theta}^{\mathrm{PDE}}
(\mathbf{x}_i^{\mathrm{PDE}},t_i^{\mathrm{PDE}})
&= \mathcal{F}[\boldsymbol{\phi}_{\theta}]
(\mathbf{x}_i^{\mathrm{PDE}},t_i^{\mathrm{PDE}}), \\
\mathcal{R}_{\theta}^{\mathrm{BC}}
(\mathbf{x}_i^{\mathrm{bc}},t_i^{\mathrm{bc}})
&= \mathcal{B}[\boldsymbol{\phi}_{\theta}]
(\mathbf{x}_i^{\mathrm{bc}},t_i^{\mathrm{bc}}), \\
\mathcal{R}_{\theta}^{\mathrm{IC}}
(\mathbf{x}_i^{\mathrm{ic}})
&= \boldsymbol{\phi}_{\theta}
(\mathbf{x}_i^{\mathrm{ic}},0)
- \boldsymbol{\phi}_{\mathrm{IC}}
(\mathbf{x}_i^{\mathrm{ic}}).
\end{aligned}
\label{eq:PINN_residuals}
\end{equation}

The PDE residual term can be divided into $r_c$, $r_u$ and $r_v$, which represent the individual residuals for continuity and momentum in the \(x\) and \(y\) directions, respectively. In this work, PINN training minimizes a composite loss without observational-data fitting terms,
\begin{equation}
\mathcal{L}(\theta)
=
\sum_{j\in\mathcal{J}}
\lambda_j\mathcal{L}_j(\theta).
\label{eq:pinn_total_loss}
\end{equation}
Here, \(\mathcal J\) denotes the set of individual loss components associated with the governing equations (PDE), boundary conditions (BC), and initial conditions (IC), when applicable. The coefficients \(\lambda_j\) denote their relative weights. The individual loss terms are defined as
\begin{equation}
\mathcal{L}_j(\theta)
=
\frac{1}{N_j}
\sum_{i=1}^{N_j}
\left\|
\mathcal{R}_{j,\theta}
(\boldsymbol{\xi}_{j,i})
\right\|_2^2,
\label{eq:pinn_component_loss}
\end{equation}
where \(N_j\) is the number of collocation points associated with component \(j\), and \(\boldsymbol{\xi}_{j,i}\) denotes the corresponding spatial or spatiotemporal coordinates. The specific sampling and resampling strategies adopted for each numerical problem are described in Section~\ref{sec4:Implementation}.

\subsubsection{Baseline network and training procedure}

The baseline PINN configuration consists of a fully connected multilayer perceptron (MLP), the standard PINN loss defined above, and the corresponding training procedure.

\textbf{MLP architecture}

The fully connected MLP maps the spatial and temporal coordinates \((\mathbf{x},t)\) to the solution fields \(\boldsymbol{\phi}_{\theta}\). Denoting the scaled input representation by \(\mathbf{s}^{(0)}\), the hidden layers are recursively defined as
\begin{equation}
\mathbf{s}^{(\ell)}
=
\mathcal{A}\left(
\mathbf{W}^{(\ell)}
\mathbf{s}^{(\ell-1)}
+
\mathbf{b}^{(\ell)}
\right),
\qquad
\ell=1,\ldots,N_h,
\label{eq:mlp_hidden}
\end{equation}
with the output layer
\begin{equation}
\boldsymbol{\phi}_{\theta}
=
\mathbf{W}^{(N_h+1)}
\mathbf{s}^{(N_h)}
+
\mathbf{b}^{(N_h+1)}.
\label{eq:mlp_output}
\end{equation}
Here, \(N_h\) denotes the number of hidden layers, \(\mathcal{A}\) is the pointwise activation function, such as \(\tanh\) or  Gaussian error linear unit (GELU)~\cite{hendrycks2016gaussian}, and \(\theta=\{\mathbf{W}^{(\ell)},\mathbf{b}^{(\ell)}\} _{\ell=1}^{N_h+1}\) denotes the set of trainable parameters.

\textbf{Training procedure}

Before being supplied to the neural network, the input coordinates are rescaled as \(x/L_x\), \(y/L_y\), and, for transient problems, \(t/T\), where \(L_x\) and \(L_y\) are the spatial domain extents and \(T\) is the prescribed final time. This scaling brings the input coordinates to comparable numerical ranges, with the resulting bounds depending on the original coordinate intervals. It serves as preprocessing of the network inputs and is applied independently of the normalization of the governing equations.

The network parameters are initialized using the Glorot (Xavier) scheme~\cite{pmlr-v9-glorot10a} and optimized by minimizing the composite loss function \(\mathcal{L}(\theta)\). Training employs the Adam optimizer~\cite{kingma2014adam} together with a learning rate (LR) decay schedule. The baseline PINN described above is extended through additional architectural, loss-balancing, temporal, and optimization strategies. These components are employed according to the numerical problem considered and the corresponding training configuration.

\subsubsection{Architectural extensions}
\label{sec:3.2.3PINNEXT}

\paragraph{Modified MLP}
The standard fully connected MLP can be modified by incorporating
a gating mechanism, as proposed by Wang et al.~\cite{doi:10.1137/20M1318043}. Two feature vectors are first generated through separate transformations of the input,
\begin{equation}
\mathbf{U}
=
\mathcal{A}\left(
\mathbf{W}_{U}\mathbf{s}^{(0)}
+
\mathbf{b}_{U}
\right),
\qquad
\mathbf{V}
=
\mathcal{A}\left(
\mathbf{W}_{V}\mathbf{s}^{(0)}
+
\mathbf{b}_{V}
\right).
\end{equation}

At each hidden layer, an intermediate representation is first
computed from the previous layer,
\begin{equation}
\mathbf{z}^{(\ell)}
=
\mathcal{A}\left(
\mathbf{W}^{(\ell)}
\mathbf{s}^{(\ell-1)}
+
\mathbf{b}^{(\ell)}
\right),
\end{equation}
and then combined with the two feature vectors according to
\begin{equation}
\mathbf{s}^{(\ell)}
=
\mathbf{z}^{(\ell)}\odot\mathbf{U}
+
\left(
\mathbf{1}-\mathbf{z}^{(\ell)}
\right)\odot\mathbf{V},
\qquad
\ell=1,\ldots,N_h,
\label{eq:modified_mlp}
\end{equation}
where \(\odot\) denotes the element-wise (Hadamard) product. The resulting gating operation depends on the choice of basis for the feature vectors.

\paragraph{Fourier feature embeddings}
Fourier feature (FF) embeddings are used to enrich the input representation with multiple spatial and temporal frequencies~\cite{NEURIPS2020_55053683}. Wang et al.~\cite{WANG2021113938} applied Fourier feature embeddings within the PINN framework. The input coordinates \(\mathbf{v}\) are transformed according to 
\begin{equation}
\mathcal{E}_{\mathrm{FF}}(\mathbf{v})
=
\begin{bmatrix}
\cos(\mathbf{B}\mathbf{v})
\\
\sin(\mathbf{B}\mathbf{v})
\end{bmatrix},
\label{eq:fourier_features}
\end{equation}
where \(\mathbf{B}\) is a matrix of frequencies initialized from a normal distribution with a prescribed scale. The resulting representation is used as the input to the neural network. The FF scale and FF dimension reported in the configuration tables specify the sampling scale and dimension of the Fourier embedding, respectively.

\paragraph{Random weight factorization}
Random Weight Factorization (RWF) is employed as a reparameterization of the trainable weight matrices~\cite{wang2022randomweightfactorizationimproves}. For a given layer, the weight matrix is represented as
\begin{equation}
\mathbf{W}^{(\ell)}
=
\operatorname{diag}
\left(
\exp\left(
\mathbf{s}_{\mathrm{rwf}}^{(\ell)}
\right)
\right)
\widetilde{\mathbf{W}}^{(\ell)},
\label{eq:weight_factorization}
\end{equation}
where \(\mathbf{s}_{\mathrm{rwf}}^{(\ell)}\) denotes the trainable per-neuron log-scaling factors, initialized from a normal distribution, and \(\widetilde{\mathbf W}^{(\ell)}\) is the corresponding factored weight matrix. The mean and standard deviation used for this initialization are reported as RWF (mean, std) in the configuration tables.

\subsubsection{Adaptive loss balancing}

The different components of the PINN loss may exhibit distinct magnitudes and sensitivities with respect to the network parameters, which can lead to an imbalance during training. To address this issue, two alternative adaptive loss-balancing strategies are considered: a neural tangent kernel (NTK) approach~\cite{WANG2022110768} and a gradient-norm-based approach~\cite{doi:10.1137/20M1318043}. Both strategies dynamically adjust the relative weights assigned to the individual loss components.

For each loss component \(\mathcal{L}_j\), let \(\mathsf{K}^{(j)}\) denote its neural tangent kernel matrix. NTK-based weighting uses the mean of the diagonal entries of \(K^{(j)}\), whereas gradient-norm-based weighting uses the norm of the corresponding loss gradient with respect to the network parameters. Both strategies can be expressed through a component-wise metric \(q_j\), defined as

\begin{equation}
q_j
=
\begin{cases}
\displaystyle
\frac{1}{N_j}
\sum_{i=1}^{N_j}
\mathsf{K}_{ii}^{(j)},
&
\text{NTK-based weighting},
\\[8pt]
\displaystyle
\left\|
\nabla_{\theta}\mathcal{L}_j
\right\|_2,
&
\text{gradient-norm-based weighting}.
\end{cases}
\label{eq:adaptive_metric}
\end{equation}

The mean over all loss components and the corresponding candidate
adaptive weight are defined as
\begin{equation}
\overline{q}
=
\frac{1}{N_{\mathcal{L}}}
\sum_{j=1}^{N_{\mathcal{L}}}q_j,
\qquad
\widehat{\lambda}_j
=
\frac{\overline{q}}
{q_j+\varepsilon_{\lambda}\overline{q}},
\label{eq:adaptive_weight}
\end{equation}
where \(N_{\mathcal{L}}\) denotes the number of loss components and \(\varepsilon_{\lambda}\) is a small numerical parameter introduced for regularization.

The adaptive weights are updated during training using an exponential moving average, 
\begin{equation}
\lambda_j^{(m+1)}
=
\beta_{\lambda}\lambda_j^{(m)}
+
(1-\beta_{\lambda})
\widehat{\lambda}_j^{(m)},
\label{eq:adaptive_moving_average}
\end{equation}
where \(m\) denotes the weight-update index and \(\beta_{\lambda}\) controls the moving average. The resulting weights are incorporated into the composite loss.

\subsubsection{Temporal strategies}
\label{subsec:temporal_strategies}

Two complementary temporal strategies are considered for transient problems. Temporal causality reweights the contribution of residuals across ordered temporal regions within a training window, promoting the sequential learning of the solution in time~\cite{WANG2024116813}. Temporal domain decomposition, in contrast, partitions the temporal domain into consecutive training windows and transfers the solution state between them. This distinction between weighting residuals within a training window and advancing the solution across windows is consistent with the classification of Penwarden et al.~\cite{PENWARDEN2023112464}. The two strategies can be used separately or in combination.

\paragraph{Temporal causality}

For time-dependent problems, the residual collocation points within each training window are partitioned into \(N_c\) ordered temporal chunks. Let \(\mathcal{L}_{\mathrm{res},i}\) denote the mean-squared residual loss within temporal chunk \(i\).
The causally weighted residual loss is defined as
\begin{equation}
\mathcal{L}_{\mathrm{res}}^{\mathrm{causal}}
=
\frac{1}{N_c}
\sum_{i=1}^{N_c}
w_i^{\mathrm{c}}
\mathcal{L}_{\mathrm{res},i}.
\end{equation}

The causal weights are defined as
\begin{equation}
w_i^{\mathrm{c}}
=
\exp\left(
-\varepsilon_{\mathrm{c}}
\sum_{k=1}^{i-1}
\mathcal{L}_{\mathrm{res},k}
\right),
\qquad
i=1,\ldots,N_c,
\label{eq:causal_weight}
\end{equation}
where \(\varepsilon_{\mathrm{c}}\) controls the strength of
the causal weighting~\cite{WANG2024116813}.

For systems involving multiple governing-equation residuals, the causal weights can be constructed for each residual component and combined according to the adopted loss formulation. The specific combination used for the isentropic Navier--Stokes equations is described in Section~\ref{sec4:Implementation}.

\paragraph{Temporal domain decomposition}

For long transient problems, the complete temporal domain is divided into a sequence of consecutive temporal windows,
\begin{equation*}
[0,T]
=
\bigcup_{k=0}^{N_w-1}
[T_k,T_{k+1}],
\qquad
T_0=0,
\quad
T_{N_w}=T,
\label{eq:temporal_decomposition}
\end{equation*}
where \(N_w\) denotes the number of temporal windows. Each window defines a separate spatiotemporal training problem. For the first window, the prescribed physical initial condition is imposed through the initial-condition loss. For each subsequent window, the initial state is obtained from the solution predicted at the final time of the preceding window. For a generic solution field, this can be written as
\begin{equation}
\boldsymbol{\phi}_{\mathrm{IC}}^{(k)}(\mathbf{x})
=
\boldsymbol{\phi}_{\theta_{k-1}}
\left(
\mathbf{x},T_k
\right),
\qquad
k=1,\ldots,N_w-1.
\label{eq:temporal_window_ic}
\end{equation}

\subsubsection{Optimization}

\paragraph{SOAP optimizer}

As an alternative to Adam, we consider SOAP~\cite{vyas2025soapimprovingstabilizingshampoo}, which combines Adam-style adaptive moment estimation with matrix preconditioning based on the eigenbasis of the Shampoo preconditioner. Its effectiveness for PINN training was subsequently investigated by Wang et al.~\cite{NEURIPS2025_f6557065}. Its numerical settings, including the moment parameters and learning-rate schedule, are specified for each numerical configuration in Section~\ref{sec4:Implementation}.

\section{Numerical setup\label{sec4:Implementation}}

This section presents the numerical configurations and evaluation procedures adopted for three benchmark problems: MMS for controlled verification of the incompressible and isentropic formulations; steady BFS flow to examine separation and compressibility effects; and transient flow past a circular cylinder to investigate vortex shedding and associated aeroacoustic fluctuations. Common implementation and comparison procedures are presented first, followed by the FEM and PINN configurations specific to each benchmark.

\subsection{Common setup and evaluation procedures}
\label{sec:general_implementation}

\subsubsection{Common physical parameters and scaling}
\label{subsec:common_physical}

For all isentropic simulations, the working fluid is air, modeled as an ideal gas with specific heat ratio \(\gamma=1.4\), molar mass \(M=0.02897\) kg/mol, and stagnation temperature \(\Theta_0=293.15\) K. The stagnation speed of sound is set to \(c_0=343\) m/s throughout the numerical experiments. 

The thermodynamic pressure entering the constitutive closure is reconstructed from a prescribed static reference pressure and a pressure perturbation according to $p_{\mathrm{abs}} = p_{\mathrm{ref}} + p'$. Here, \(p_{\mathrm{ref}}\) denotes the prescribed static reference pressure, while \(p'\) represents the pressure perturbation in dimensional units. Both the FEM and PINN solvers use the pressure perturbation $p'$ as the pressure unknown; in the PINN, the network output is the normalized perturbation $p'/p_{\mathrm{dyn}}$. The closure relations of Section~\ref{subsec:2.1_isen} are evaluated with the reconstructed absolute pressure $p_{\mathrm{abs}}$, whereas the pressure term in the outlet traction condition is evaluated directly with $p'$. 

For the MMS isentropic cases, the thermodynamic reference state is chosen consistently with the manufactured construction, with \(\rho_{\mathrm{ref}}=\rho_0\). For the physical BFS and aeolian-tone configurations, \(\rho_{\mathrm{ref}}\) and \(\rho_0\) are treated according to their respective reference states and are not assumed to coincide.

\subsubsection{FEM and PINN implementation}
\label{subsec:fem_pinn_implementation}

The FEM computations follow the numerical framework described in Section~\ref{sec:FEM}. The mesh resolution, stabilization parameters, temporal discretization settings, nonlinear tolerances, and linear solvers are specified according to the requirements of each benchmark. The linear system solvers employed are implemented in the PETSc parallel solver library~\cite{petsc-efficient}.

For PINN simulations, the training configurations are selected through problem-dependent exploratory runs and targeted sensitivity analyses, taking into account approximation accuracy and computational cost. The stochastic components of training are controlled using a pseudorandom number generator (PRNG) with prescribed seeds, specified for each benchmark. The training budget is selected according to the requirements and computational cost of each problem. 

Preliminary baseline runs are used to verify the numerical setup, examine the evolution of the loss components, and identify a suitable training budget. Then, advanced configurations are constructed using selected components described in Section~\ref{sec:3.2PINN}, depending on the problem studied. Their effects are assessed empirically through targeted sensitivity analyses. The resulting selected configurations are reported separately for each benchmark.

For the PINN implementation, the JAXPI library~\cite{wang2023expertsguidetrainingphysicsinformed}, built on JAX~\cite{jax2018github}, is employed (publicly available at \url{https://github.com/PredictiveIntelligenceLab/jaxpi}). JAX provides the numerical and automatic-differentiation backend required for the evaluation of the network and loss functions, while JAXPI provides the PINN framework and the associated training components. The experiments use a customized version of the \texttt{pirate} branch of JAXPI to provide the required optimization and training components. The configurations considered in this work use the standard MLP and the Modified MLP. ChatGPT (OpenAI) assisted with the development and debugging of selected PINN routines. The changes were reviewed and tested before use in the numerical experiments.

\subsubsection{Computational resources}

The FEM reference solutions were computed on a workstation with an Intel Core i9-13900 processor and 32~GB of RAM. All PINN runs used a single graphics processing unit (GPU). Selected PINN runs were performed on an NVIDIA T1000 (4~GB of GPU memory), while an NVIDIA GeForce 940MX (2~GB of GPU memory) was used for local development and smaller runs.

\subsubsection{Comparison and convergence assessment}
\label{sec:Comp_and_cvg}

The evaluation strategy depends on the type of numerical problem considered. The MMS benchmark is used for verification, with the PINN predictions compared against the exact manufactured solutions for the incompressible and isentropic formulations. For the BFS and aeolian-tone benchmarks, the PINN predictions are compared with the corresponding FEM reference solutions. After training, the predicted fields are transformed back to dimensional variables for comparison with the FEM reference solutions. 

For comparison purposes, an amplitude-normalized discrete \(L^2\) error is defined as
\begin{equation}
L_{2,\mathrm{rel}}
=
\frac{
\lVert
\phi_{\mathrm{PINN}}
-
\phi_{\mathrm{ref}}
\rVert_2
}{
\lVert
\phi_{\mathrm{ref}}
\rVert_\infty
\sqrt{N}
}.
\label{eq:l2rel_amp}
\end{equation}
Here, \(N\) denotes the total number of evaluation samples. For the Cartesian verification grids used in MMS, \(N=N_xN_y\) for steady problems and \(N=N_xN_yN_t\) for unsteady problems, where \(N_t\) denotes the number of evaluated time levels. For comparisons performed at FEM solution locations, \(N\) is determined by the number of spatial evaluation points and temporal samples considered. Here, \(N_x\) and \(N_y\) denote the numbers of spatial evaluation points in each coordinate direction. When an error is evaluated at an individual time level, \(N=N_xN_y\).

The relative \(L^\infty\) error is defined, for completeness, as
\begin{equation}
L_{\infty,\mathrm{rel}}
=
\frac{
\lVert
\phi_{\mathrm{PINN}}
-
\phi_{\mathrm{ref}}
\rVert_\infty
}{
\lVert
\phi_{\mathrm{ref}}
\rVert_\infty
},
\end{equation}
where \(\phi\) denotes the field of interest, such as \(u\), \(v\), or \(p\), and \(\phi_{\mathrm{ref}}\) denotes either the exact manufactured solution or the FEM reference solution, depending on the benchmark. All comparisons are performed using fields expressed in consistent scales or units and, for pressure, the same reference convention. For the MMS cases, the PINN predictions are evaluated on a uniform Cartesian verification grid and compared directly with the prescribed manufactured fields. For the BFS and aeolian-tone cases, the PINN predictions are evaluated at the FEM solution points, allowing the corresponding error norms to be computed at common spatial locations. For brevity, these normalized error measures are subsequently denoted by \(L^2\) and \(L^\infty\).

For the unsteady MMS benchmarks, the relative $L^2$ error is evaluated separately at each time level. Following the notation introduced in Section~\ref{sec:2Gob}, $q\in\{u,v,p\}$ denotes the corresponding dimensionless field, with the superscript $*$ omitted. Each field error is normalized by the maximum absolute value of its reference solution over the complete space--time verification domain. The temporal root mean square (RMS) error of each field is then defined as
\begin{equation}
\mathrm{RMS}_t[L^2(q)]
=
\left[
\frac{1}{N_t}
\sum_{i=1}^{N_t}
L^2(q,t_i)^2
\right]^{1/2},
\qquad q\in\{u,v,p\}.
\end{equation}

The global RMS gives equal weight to the dimensionless relative $L^2$ errors of the three fields:
\begin{equation}
\mathrm{RMS}_{\mathrm{global}}
=
\left[
\frac{1}{3N_t}
\sum_{q\in\{u,v,p\}}
\sum_{i=1}^{N_t}
L^2(q,t_i)^2
\right]^{1/2}.
\end{equation}

The training behavior is assessed through the evolution of the approximation error with the number of training steps. Where checkpoint evaluations are available, they are used to characterize convergence and support the selection of a suitable training budget, taking into account approximation accuracy and computational cost.

\subsection{MMS setup}
The MMS benchmark is employed to verify the incompressible and isentropic PINN formulations under steady and unsteady conditions using prescribed analytical solutions.

\subsubsection{Common MMS setup}

The manufactured fields and their corresponding source terms are expressed in the normalized variables introduced in Section~\ref{subsec:normalized_formulation}. All MMS cases are defined on the unit square $\Omega=(0,1)^2$. For the reference unsteady cases, the temporal domain is \(t\in[0,0.25]\). A Reynolds number of \(\mathrm{Re}=100\) is considered for all cases. The characteristic scales used for the PINN normalization are \(U=34.3\) m/s and \(L=1\) m. For the isentropic formulation, air is modeled as an ideal gas with \(\gamma=1.4\) and \(c_0=343\) m/s, corresponding to \(\mathrm{Ma}_{\mathrm{ref}}=0.1\). The reference density is set to \(\rho_{\mathrm{ref}}=\rho_0=1\), giving the corresponding normalized stagnation pressure
\begin{equation*}
\frac{p_0}{p_{\mathrm{dyn}}}
=
\frac{1}{\gamma\mathrm{Ma}_{\mathrm{ref}}^2}.
\end{equation*}

The manufactured fields are constructed using the amplitudes \(A=100\) and \(B=1\), which control the magnitudes of the velocity and pressure fields, respectively. The common spatial dependence is defined through the boundary-vanishing polynomial $q(s)=s^2(1-s)^2,$ which satisfies $q(0)=q(1)=q'(0)=q'(1)=0$. The incompressible velocity fields are constructed from a stream function, whereas the isentropic velocity fields are obtained from a velocity potential.

For the unsteady cases, the temporal dependence is introduced through
\begin{equation}
g_u(t)
=
\left(1+e^{-t}\right)\cos(\pi t),
\qquad
g_p(t)
=
\cos(\pi t).
\end{equation}
The steady cases correspond to the time-independent version of the same spatial construction.

The manufactured source terms are obtained by evaluating the corresponding governing operators on the prescribed exact fields. For the incompressible formulation, the stream function construction satisfies the continuity constraint identically. For the isentropic manufactured solutions, source terms are introduced in both the momentum and pressure-based continuity equations as required by the prescribed exact fields. The manufactured fields are summarized in Table~\ref{tab:mms_fields}, while the corresponding source terms and their derivation are provided in~\ref{app:mms_derivation}.

\begin{table}[!htbp]
\caption{Manufactured velocity and pressure fields used for the
incompressible and isentropic test cases.}
\centering
\begin{tabular}{lll}
\toprule
& \textbf{Incompressible} & \textbf{Isentropic} \\
\midrule

\multicolumn{3}{c}{\textit{Steady manufactured solutions}} \\
\addlinespace[0.3em]

$u(x,y)$
& $A\,q(x)q'(y)$
& $A\,q'(x)q(y)$ \\

$v(x,y)$
& $-A\,q'(x)q(y)$
& $A\,q(x)q'(y)$ \\

$p(x,y)$
& $B\cos(\pi x)\cos(\pi y)$
& $B\cos(\pi x)\cos(\pi y)$ \\

\midrule

\multicolumn{3}{c}{\textit{Unsteady manufactured solutions}} \\
\addlinespace[0.3em]

$u(x,y,t)$
& $A\,q(x)q'(y)\,g_u(t)$
& $A\,q'(x)q(y)\,g_u(t)$ \\

$v(x,y,t)$
& $-A\,q'(x)q(y)\,g_u(t)$
& $A\,q(x)q'(y)\,g_u(t)$ \\

$p(x,y,t)$
& $B\cos(\pi x)\cos(\pi y)\,g_p(t)$
& $B\cos(\pi x)\cos(\pi y)\,g_p(t)$ \\

\bottomrule
\end{tabular}

\label{tab:mms_fields}
\end{table}

For the incompressible formulation, the tabulated pressure represents the pressure field up to an additive constant. For the isentropic formulation, it represents the manufactured pressure perturbation, from which the thermodynamic pressure is reconstructed using the prescribed reference state.

Homogeneous velocity Dirichlet conditions are prescribed on the entire boundary,
\begin{equation*}
\mathbf{u}_{\mathrm{exact}}
=
\mathbf{0}
\qquad
\text{on }\partial\Omega.
\end{equation*}

For the unsteady cases, the exact initial state is prescribed at \(t=0\). The initial-condition contribution contains the velocity components for the incompressible formulation and the velocity and pressure components for the isentropic formulation.

A pointwise pressure constraint is imposed consistently with the manufactured pressure field. For the incompressible formulation, this constraint fixes the arbitrary additive pressure constant. For the isentropic formulation, it provides an additional prescribed pressure condition without representing a gauge freedom. In the unsteady cases, the constraint is evaluated at the selected temporal samples. For both steady and unsteady cases, the pressure constraint is imposed at \((0.5,0.5)\).

The accuracy of the trained networks is assessed on a uniform Cartesian verification grid. The spatial evaluation grid consists of \(200\times200\) equispaced points, while \(11\) time levels are used for the unsteady cases. The relative error measures are computed following the procedure described in Section~\ref{sec:Comp_and_cvg}. The PINN configurations adopted for the steady and unsteady MMS cases are summarized in Tables~\ref{tab:mms_steady_config} and~\ref{tab:mms_unsteady_config}, respectively.

\begin{table}[!htbp]
\caption{Baseline (Base.) and advanced (Adv.) PINN configurations used for both the steady incompressible and isentropic MMS cases.
Unspecified initial loss weights are set to unity.}
\label{tab:mms_steady_config}
\fontsize{8.5}{10.2}\selectfont
\setlength{\tabcolsep}{3pt}
\renewcommand{\arraystretch}{1.05}
\begin{tabular*}{\textwidth}{@{\extracolsep{\fill}}ll@{}}
\begin{tabular}[t]{@{}lcc@{}}
\toprule
\textbf{Parameter} & \textbf{Base.} & \textbf{Adv.} \\
\midrule
\textbf{Architecture} & & \\
\cmidrule(lr){1-3}
Architecture & MLP & Modified MLP \\
Layers & 5 & 5 \\
Neurons per layer & 128 & 128 \\
Activation function & tanh & GELU \\
FF scale & -- & 2.0 \\
FF dim. & -- & 256 \\
RWF $(mean, std)$ & -- & $(0.5,\,0.1)$ \\
\addlinespace[0.5em]
\textbf{Training} & & \\
\cmidrule(lr){1-3}
Residual batch size & 512 & 256 \\
Boundary batch size & 128 & 128 \\
Training steps & 200\,000 & 200\,000 \\
PRNG seed & 123 & 123 \\
\bottomrule
\end{tabular}
&
\begin{tabular}[t]{@{}lcc@{}}
\toprule
\textbf{Parameter} & \textbf{Base.} & \textbf{Adv.} \\
\midrule
\textbf{Loss weighting} & & \\
\cmidrule(lr){1-3}
Weighting scheme & Fixed & Grad-norm \\
Initial $\lambda_{\mathrm{BC}}$ & 10.0 & 1.0 \\
Initial $\lambda_{\mathrm{PDE}}$ $(r_c,r_u,r_v)$ & 1.0 & 1.0 \\
Weight $\beta_\lambda$ & -- & 0.9 \\
Weight update & -- & 100 \\
\addlinespace[0.5em]
\textbf{Optimization} & & \\
\cmidrule(lr){1-3}
Optimizer & Adam & SOAP \\
Initial learning rate & $10^{-3}$ & $10^{-3}$ \\
First-moment decay $\beta_1$ & 0.9 & 0.9 \\
LR decay rate & 0.9 & 0.9 \\
LR decay steps & 2\,000 & 5\,000 \\
Warm-up steps & 10\,000 & 10\,000 \\
\bottomrule
\end{tabular}
\end{tabular*}
\end{table}

\begin{table}[!htbp]
\caption{PINN configurations used for the unsteady incompressible
and isentropic MMS cases at $T=0.25$.}
\label{tab:mms_unsteady_config}
\fontsize{8.5}{10.2}\selectfont
\setlength{\tabcolsep}{3pt}
\renewcommand{\arraystretch}{1.05}
\begin{tabular*}{\textwidth}{@{\extracolsep{\fill}}ll@{}}
\begin{tabular}[t]{@{}lcc@{}}
\toprule
\textbf{Parameter} & \textbf{Inc.} & \textbf{Isen.} \\
\midrule
\textbf{Architecture} & & \\
\cmidrule(lr){1-3}
Architecture & MLP & MLP \\
Layers & 5 & 5 \\
Neurons per layer & 64 & 64 \\
Activation function & GELU & GELU \\
\addlinespace[0.5em]
\textbf{Training} & & \\
\cmidrule(lr){1-3}
Time horizon $T$ & 0.25 & 0.25 \\
IC batch size & 256 & 256 \\
Boundary batch size & 128 & 128 \\
Pressure batch size & 128 & 128 \\
Residual batch size & 256 & 256 \\
Training steps & 150\,000 & 150\,000 \\
PRNG seed & 123 & 123 \\
\addlinespace[0.5em]
\textbf{Causal weighting} & & \\
\cmidrule(lr){1-3}
Causal weighting & Yes & No \\
Causal tolerance $\varepsilon_c$ & 1.0 & -- \\
Number of causal chunks & 4 & -- \\
\bottomrule
\end{tabular}
&
\begin{tabular}[t]{@{}lcc@{}}
\toprule
\textbf{Parameter} & \textbf{Inc.} & \textbf{Isen.} \\
\midrule
\textbf{Loss weighting} & & \\
\cmidrule(lr){1-3}
Weighting scheme & NTK & NTK \\
Initial $\lambda_{\mathrm{IC}}$ $(u,v)$ & 0.01 & 0.01 \\
Initial $\lambda_{\mathrm{IC},p}$ & -- & 0.01 \\
Initial $\lambda_{\mathrm{BC}}$ & 1.0 & 1.0 \\
Initial $\lambda_{\mathrm{PDE}}$ $(r_c,r_u,r_v)$ & 1.0 & 1.0 \\
Initial $\lambda_p$ (constraint) & 1.0 & 1.0 \\
Weight $\beta_\lambda$ & 0.8 & 0.8 \\
Weight update & 1\,500 & 1\,500 \\
\addlinespace[0.5em]
\textbf{Optimization} & & \\
\cmidrule(lr){1-3}
Optimizer & SOAP & SOAP \\
Initial learning rate & $2\times10^{-3}$ & $2\times10^{-3}$ \\
First-moment decay $\beta_1$ & 0.9 & 0.9 \\
LR decay rate & 0.9 & 0.9 \\
LR decay steps & 6\,000 & 6\,000 \\
Warm-up steps & 2\,000 & 2\,000 \\
\bottomrule
\end{tabular}
\end{tabular*}
\end{table}

\subsection{Backward-facing-step setup}

The backward-facing step was selected because, in the regime considered, the flow remains steady while the incompressible and isentropic formulations yield appreciable differences in the primary recirculation observables. Both configurations use the same nominal reference Reynolds number. The PINN predictions are compared with the corresponding FEM solutions to assess whether they reproduce these differences.

\subsubsection{Physical configuration}

\begin{figure}[ht]
    \centering
    \includegraphics[width=1.0\linewidth]{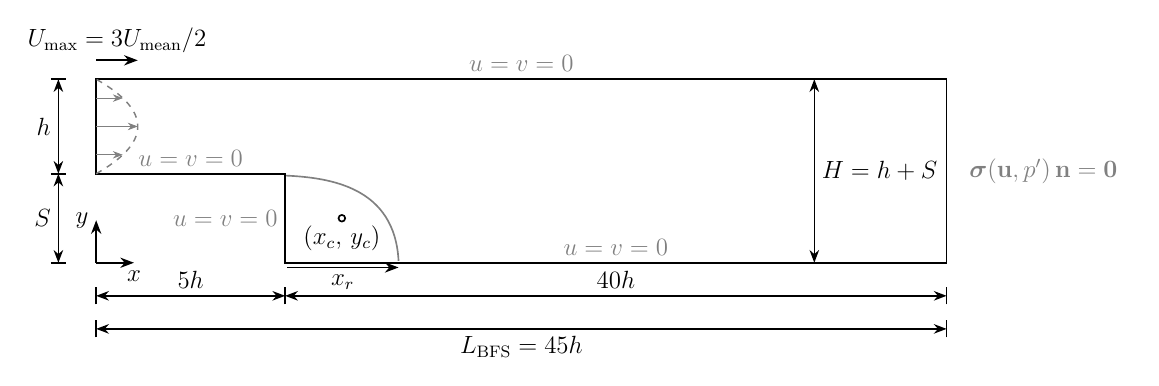}
    \caption{Backward-facing-step configuration and prescribed boundary conditions}
    \label{fig:BFS_scheme}
\end{figure}

The physical domain consists of a two-dimensional backward-facing step configuration within $\Omega
=
\bigl((0,45)\times(0,H)\bigr)
\setminus
\bigl([0,5]\times[0,S]\bigr)$, as shown in Figure~\ref{fig:BFS_scheme}. The inlet channel has a height \(h=1\) m and extends over \(0<x<5h\). The downstream channel height is \(H=1.9423\) m, giving a step height \(S=H-h=0.9423\) m and an expansion ratio \(H/h=1.9423\).

The fluid properties are set to \(\rho=1\) kg/m\(^3\) and \(\mu=1.029\) Pa s. At the inlet, \(x=0\), a parabolic velocity profile with mean velocity \(U_{\mathrm{mean}}=102.9\) m/s is prescribed as
\begin{equation}
\mathbf{u}_{\mathrm{in}}(y)
=
\left(
\frac{
6U_{\mathrm{mean}}(y-S)(H-y)
}{
h^2
},
0
\right),
\qquad
y\in[S,H].
\end{equation}

The characteristic length and velocity are defined as \(L=h=1\) m and \(U=U_{\mathrm{mean}}=102.9\) m/s, respectively, yielding $\mathrm{Re}_L=\frac{\rho U L}{\mu}=100$ for the incompressible case. Using \(D_h=2h\) as an alternative characteristic length gives \(\mathrm{Re}_{D_h}=200\). 

For the isentropic formulation, the air properties defined in Section~\ref{subsec:common_physical} are used. The same numerical value, $\rho_{\mathrm{ref}} = 1\,\mathrm{kg\,m^{-3}}$, is used as the characteristic density for normalization in the isentropic configuration. Using the same viscosity gives \(\rm Re_L = 100\), while the reference Mach number is \(\mathrm{Ma}_{\mathrm{ref}} = U/c_0 = 0.3\). In the present BFS configuration, \(p_{\mathrm{ref}}\) is taken as the atmospheric static reference pressure 101 325 Pa.

The remaining boundary conditions are prescribed as follows. No-slip Dirichlet conditions are imposed on all solid walls. At the outlet, \(x=45h\), a zero-traction Neumann condition is prescribed as shown in Figure~\ref{fig:BFS_scheme}. The traction operator is evaluated using the corresponding incompressible or isentropic stress tensor defined in Section~\ref{sec:2Gob}.

\subsubsection{FEM reference solution}

\begin{figure}[!htbp]
    \centering
    \includegraphics[width=0.495\linewidth]{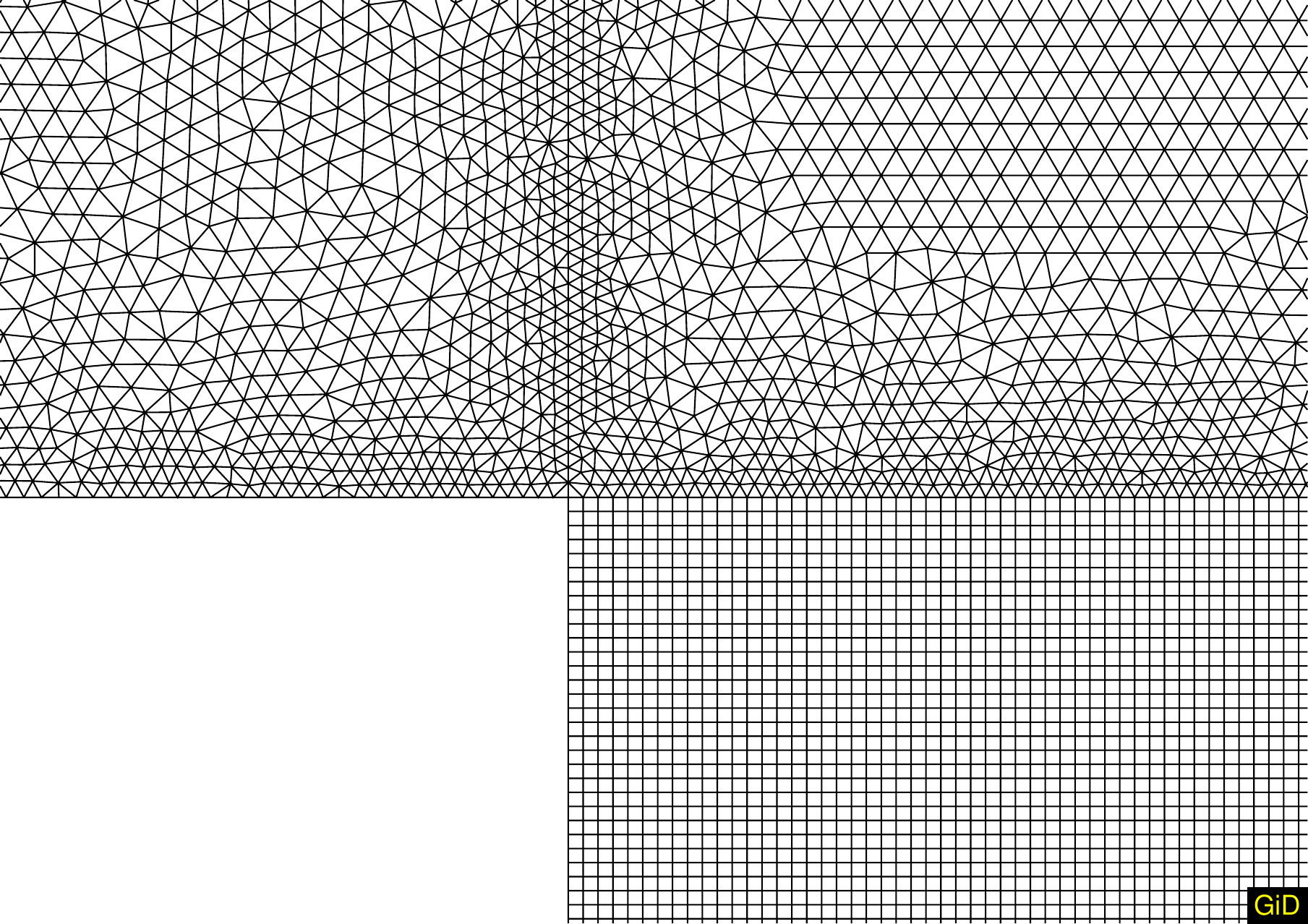}
    \includegraphics[width=0.495\linewidth]{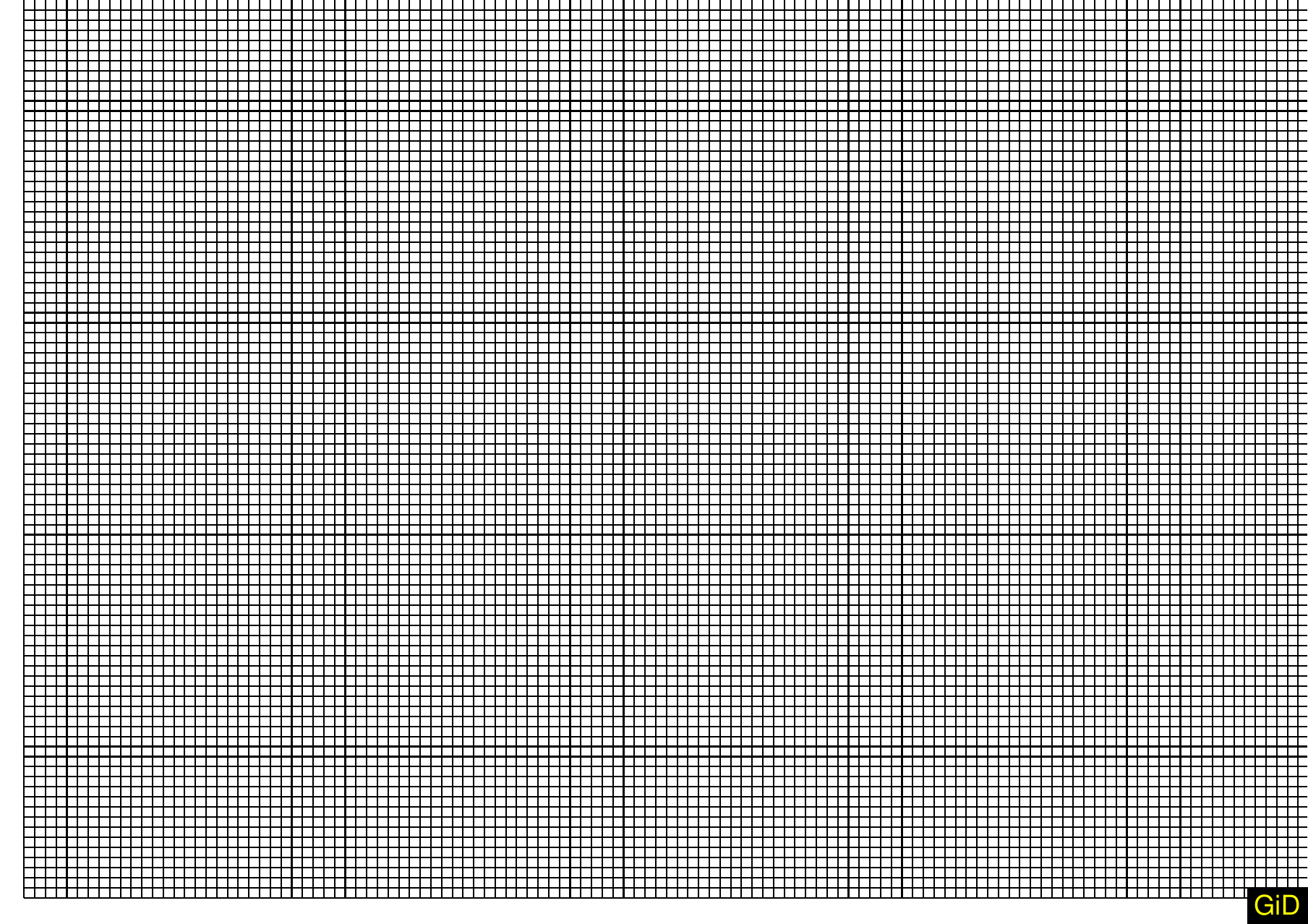}
    \caption{Details of the FEM mesh used for the BFS reference solution. Left panel shows the interface between triangular and quadrilateral elements at the step corner. Right panel shows the quadrilateral mesh adjacent to the lower wall in the downstream recirculation region}
    \label{fig:BFS_MESH}
\end{figure}

The FEM reference solution is computed on an unstructured hybrid mesh of linear \(P1/Q1\) elements, comprising approximately \(463\,046\) triangular elements and \(400\,000\) quadrilateral elements. The characteristic element size is \(h_{K,\max}=0.1\) m in the far field, with refinement to \(h_K=0.01\) m along the boundary. Two local refinement regions are defined around the step: the upper refinement region \(x\in[4,15]\), \(y\in[0.9423,1.9423]\) uses triangular elements of size \(5\times10^{-3}\), while the recirculation region \(x\in[5,15]\), \(y\in[0,0.9423]\) uses quadrilateral elements of comparable size to resolve the near-wall flow and reattachment region. The same mesh and stabilization parameters are employed for both the incompressible and isentropic formulations. The refined mesh regions around the step are shown
in Figure~\ref{fig:BFS_MESH}.

A steady-state Picard tolerance of \(10^{-8}\) is used for the nonlinear solver. The linear monolithic system is solved using a MUMPS direct solver~\cite{doi:Amestoy2001}.

\subsubsection{PINN configuration}

The general PINN loss formulation introduced in Section~\ref{subsec:3.2.1PINN} is specialized here to the steady BFS problem. Since the problem is stationary, no initial-condition loss is required. The PDE contribution contains the two momentum residuals and the continuity residual, while the boundary contribution is decomposed into separate terms for the inlet, outlet, upper wall, upstream bottom wall, downstream bottom wall, and vertical step wall.

Both flow formulations use the same general PINN framework, while the governing residuals are defined according to the corresponding incompressible or isentropic equations. In the isentropic case, the velocity and pressure perturbation are the independent network outputs, while the thermodynamic pressure, density, and local speed of sound are recovered according to the common implementation defined in Section~\ref{subsec:common_physical}. The formulation-dependent Cauchy stress tensor is used in the outlet traction residual.

For the collocation procedure, \(N_r\) denotes the batch size associated with each PDE residual component, whereas \(N_{\mathrm{BC}}\) denotes the batch size associated with each boundary contribution. Interior and boundary points are resampled at every training step. No additional problem-specific adaptive sampling strategy is employed for the BFS cases. 

The selected PINN configurations for the incompressible and isentropic BFS simulations are summarized in Table~\ref{tab:pinn_config_bfs}. No additional pointwise pressure constraint is imposed, since an outlet traction condition is prescribed in both formulations.

\begin{table}[!htbp]
\caption{Selected PINN configurations for the incompressible and
isentropic backward-facing-step simulations. Boundary batch sizes
are specified per boundary segment.}
\label{tab:pinn_config_bfs}
\fontsize{8.5}{10.2}\selectfont
\setlength{\tabcolsep}{3pt}
\renewcommand{\arraystretch}{1.05}
\begin{tabular*}{\textwidth}{@{\extracolsep{\fill}}ll@{}}
\begin{tabular}[t]{@{}lcc@{}}
\toprule
\textbf{Parameter} & \textbf{Inc.} & \textbf{Isen.} \\
\midrule
\textbf{Architecture} & & \\
\cmidrule(lr){1-3}
Architecture & Modified MLP & Modified MLP \\
Layers & 6 & 5 \\
Neurons per layer & 128 & 128 \\
Activation function & GELU & tanh \\
FF scale & 16.0 & 10.0 \\
FF dim. & 256 & 256 \\
RWF $(mean, std)$ & $(0.7,\,0.1)$ & $(0.5,\,0.1)$ \\
\addlinespace[0.5em]
\textbf{Training} & & \\
\cmidrule(lr){1-3}
Residual batch size & 256 & 256 \\
Boundary batch size & 256 & 256 \\
Training steps & 300\,000 & 300\,000 \\
PRNG seed & 123 & 123 \\
\bottomrule
\end{tabular}
&
\begin{tabular}[t]{@{}lcc@{}}
\toprule
\textbf{Parameter} & \textbf{Inc.} & \textbf{Isen.} \\
\midrule
\textbf{Loss weighting} & & \\
\cmidrule(lr){1-3}
Weighting scheme & NTK & NTK \\
Initial $\lambda_{\mathrm{BC}}$ & 1.0 & 2.0 \\
Initial $\lambda_{\mathrm{PDE}}$ $(r_c,r_u,r_v)$ & 1.0 & 1.0 \\
Weight $\beta_\lambda$ & 0.9 & 0.9 \\
Weight update & 1\,000 & 1\,000 \\
\addlinespace[0.5em]
\textbf{Optimization} & & \\
\cmidrule(lr){1-3}
Optimizer & SOAP & SOAP \\
Initial learning rate & $10^{-3}$ & $10^{-3}$ \\
First-moment decay $\beta_1$ & 0.9 & 0.9 \\
LR decay rate & 0.9 & 0.9 \\
LR decay steps & 10\,000 & 10\,000 \\
Warm-up steps & 10\,000 & 5\,000 \\
\bottomrule
\end{tabular}
\end{tabular*}
\end{table}

\subsubsection{Flow observables and evaluation}

The qualitative characterization of the flow structure is done using the line integral convolution (LIC) visualization technique. The reattachment length is defined as
\[
\frac{x_r}{S}
=
\frac{x_{\mathrm{reatt}}-x_{\mathrm{step}}}{S}.
\]
Here, \(x_{\mathrm{reatt}}\) denotes the global streamwise coordinate of reattachment, and \(x_{\mathrm{step}}=5h\) is the step location. The reattachment coordinate is estimated by linear interpolation across the negative-to-positive sign change of the streamwise velocity at the first interior sampling layer adjacent to the downstream bottom wall. The reattachment length is then obtained as \(x_r=x_{\mathrm{reatt}}-x_{\mathrm{step}}\).

The primary vortex center is identified as the point \((x_v,y_v)\), expressed in global coordinates, where \(u(x_v,y_v)=v(x_v,y_v)=0\). This point is obtained by bilinear interpolation of the velocity components within the quadrilateral element containing the center. The coordinates are measured relative to the step corner: \(x_c=x_v-x_{\mathrm{step}}\) and \(y_c=y_v\), where \(x_{\mathrm{step}}=5h\), and are normalized by the step height \(S\). The same procedure is applied to the FEM and PINN solutions.

\subsection{Aeolian tones setup}

The objective of the aeolian-tone benchmark is to assess whether the PINN reproduces the dominant spectral components of the pressure fluctuations generated by vortex shedding in isentropic flow past a circular cylinder. The flow is simulated in a truncated computational domain with PML damping. The assessment compares the PINN and FEM pressure histories and their spectra at selected locations around the cylinder.

\subsubsection{Physical configuration}
The physical configuration consists of a two-dimensional circular cylinder embedded in a finite computational domain. The computational domain is defined as $\Omega=\left\{\mathbf{x}\in\mathbb{R}^2:r_i<\|\mathbf{x}\|<R_{\rm out}\right\}$ centered at \(\mathbf{x}_{\rm ctr}=(0,0)\), where \(r_i=D/2=0.5\) m is the cylinder radius, \(D=1\) m is the cylinder diameter, and \(R_{\rm out}=10\) m denotes the outer radius of the computational domain.

\begin{figure}[!htbp]
    \centering
    \includegraphics[width=1.0\linewidth]{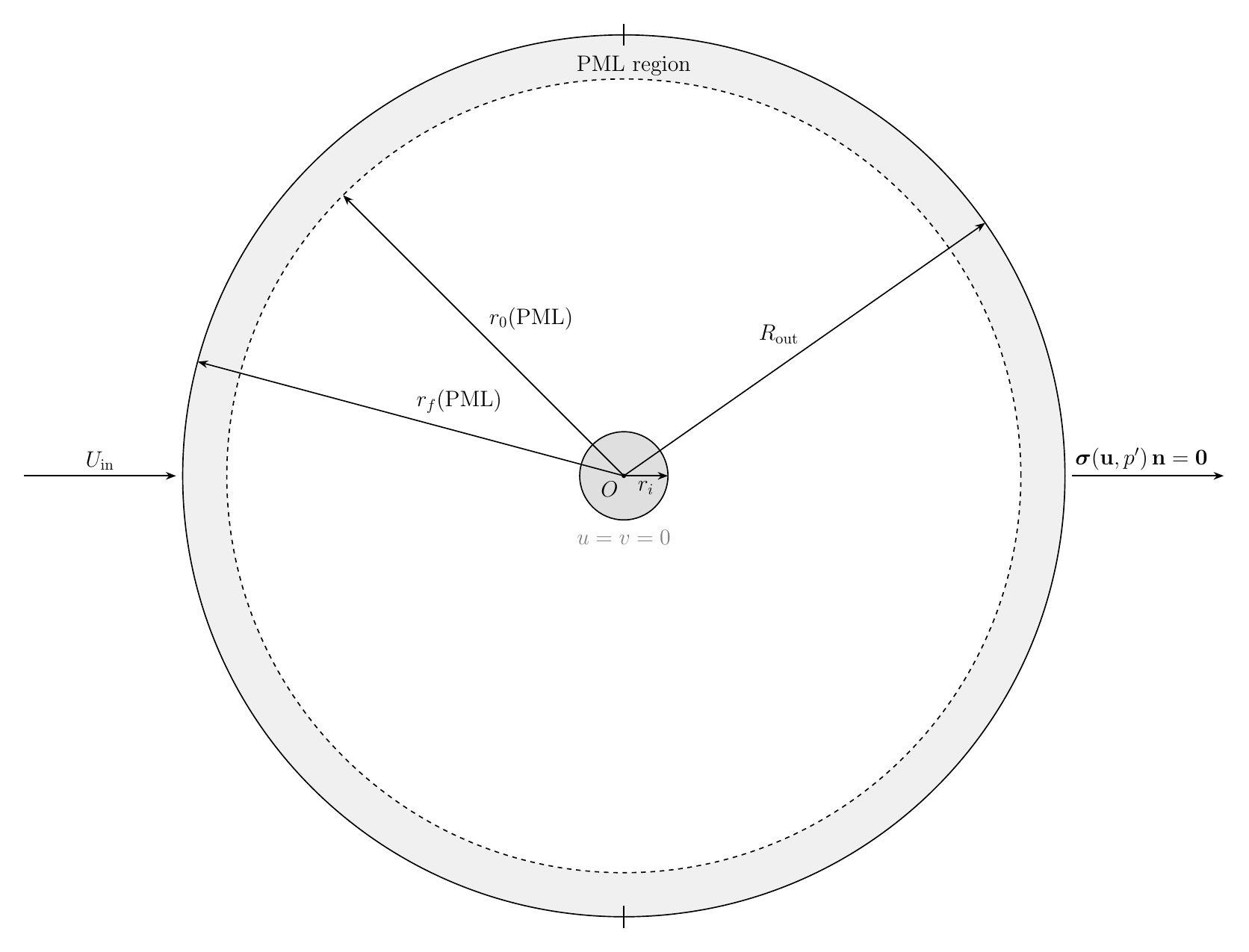}
    \caption{Aeolian-tone configuration showing the cylinder, physical domain, PML region, and prescribed boundary conditions}
    \label{fig:Aeolian_scheme}
\end{figure}

The computational domain consists of a physical-flow region and an outer absorbing layer, defined as
\begin{equation}
{\Omega}_{\rm phys}
=
\left\{
\mathbf{x}\in\mathbb{R}^2:
r_i<\|\mathbf{x}\|<r_0
\right\},
\qquad
{\Omega}_{\rm PML}
=
\left\{
\mathbf{x}\in\mathbb{R}^2:
r_0<\|\mathbf{x}\|<r_f
\right\},
\end{equation}
where \(r_0=9\) m denotes the physical--PML interface and \(r_f=R_{\rm out}\) is the outer boundary of the computational domain. Its formulation is described in Section~\ref{subsec:2.4PML}. Figure~\ref{fig:Aeolian_scheme} shows the computational configuration, including the physical region, PML, and prescribed boundary conditions.

A uniform inflow velocity $\mathbf{u}_{\mathrm{in}}=(U_{\mathrm{in}},0)$, with $U_{\mathrm{in}}=20~\mathrm{m/s}$, is prescribed on the left semicircular boundary. A zero-traction condition, $\boldsymbol{\sigma}(\mathbf{u},p^{\prime})\mathbf{n}=\mathbf{0}$, is prescribed on the right semicircular boundary. Both conditions are applied on the corresponding portions of the outer boundary $r=R_{\rm out}$. A no-slip condition is imposed on the cylinder surface, $r=r_i$.

Only the isentropic formulation is considered for this benchmark. The reference normalization density and dynamic viscosity are set to $\rho_{\rm ref}=1\,\mathrm{kg/m^3}$ and $\mu=0.2\,\mathrm{Pa\,s}$, respectively. The thermodynamic properties correspond to air, with \(c_0=343\) m/s and \(\gamma=1.4\). The characteristic velocity and length scales are chosen as \(U=U_{\mathrm{in}}=20\) m/s and \(L=D=1\) m, respectively, yielding $\mathrm{Re}=\rho_{\rm{ref}}U_{\mathrm{in}}L/\mu=100$ and  $\mathrm{Ma}_{\rm{ref}}=0.0583$. The PML damping amplitude is set to \(\alpha_{\mathrm{PML}}=0.01\). The static reference pressure \(p_{\mathrm{ref}}\) is taken as the atmospheric pressure $101\,325$ Pa.

\subsubsection{FEM reference solution}
The isentropic FEM simulation is initialized from an incompressible flow solution and advanced until a developed isentropic flow state is obtained. The FEM state at \(t_{\mathrm{FEM}}=4\,\mathrm{s}\) is selected as the initial state for the PINN simulation. For this benchmark, time is measured from this state, \(t=t_{\mathrm{FEM}}-4\,\mathrm{s}\). The FEM reference trajectory is obtained by continuing the same isentropic simulation over the comparison interval.

\begin{figure}[!htbp]
    \centering
    \includegraphics[width=0.495\linewidth]{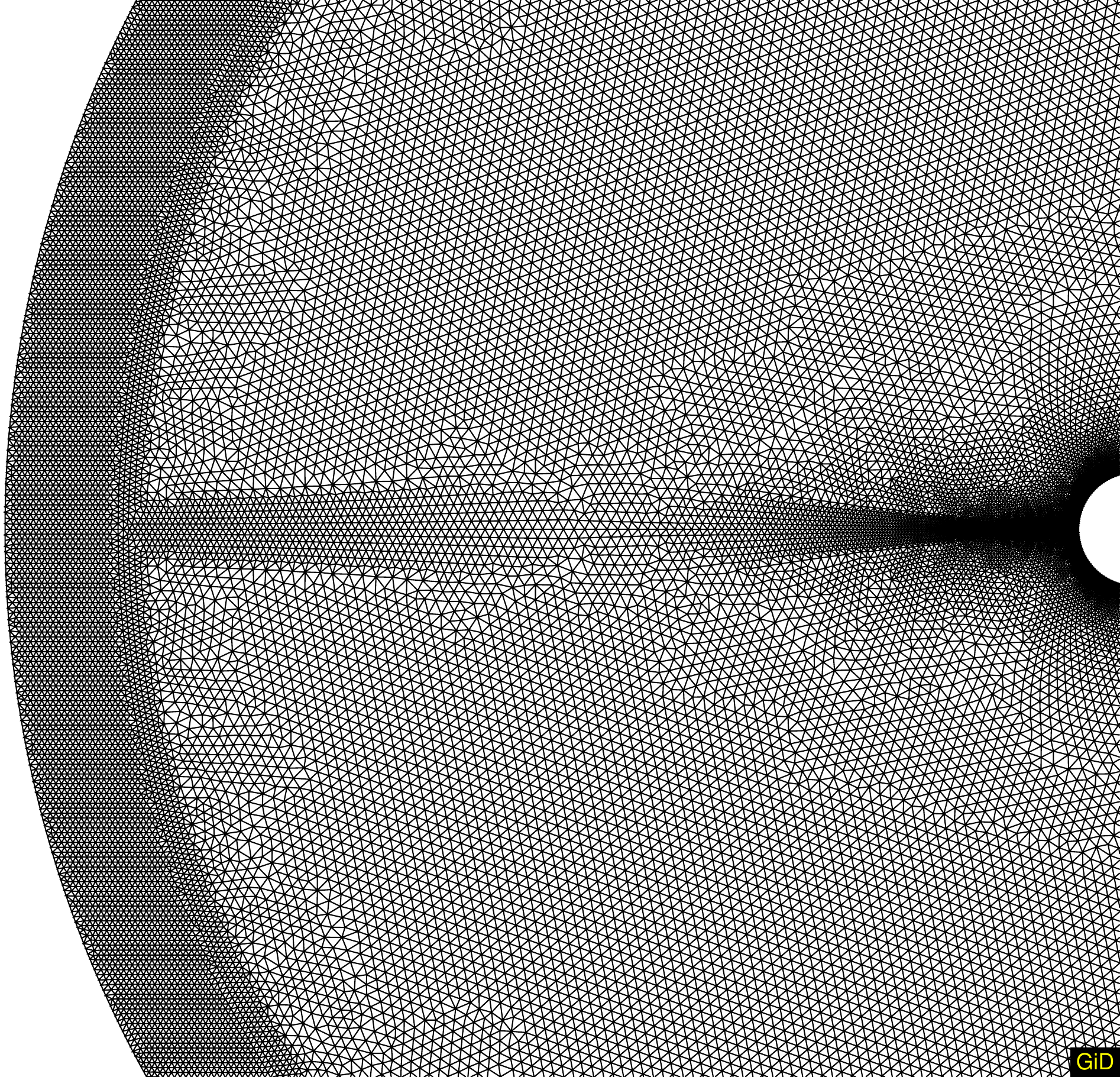}
    \includegraphics[width=0.495\linewidth]{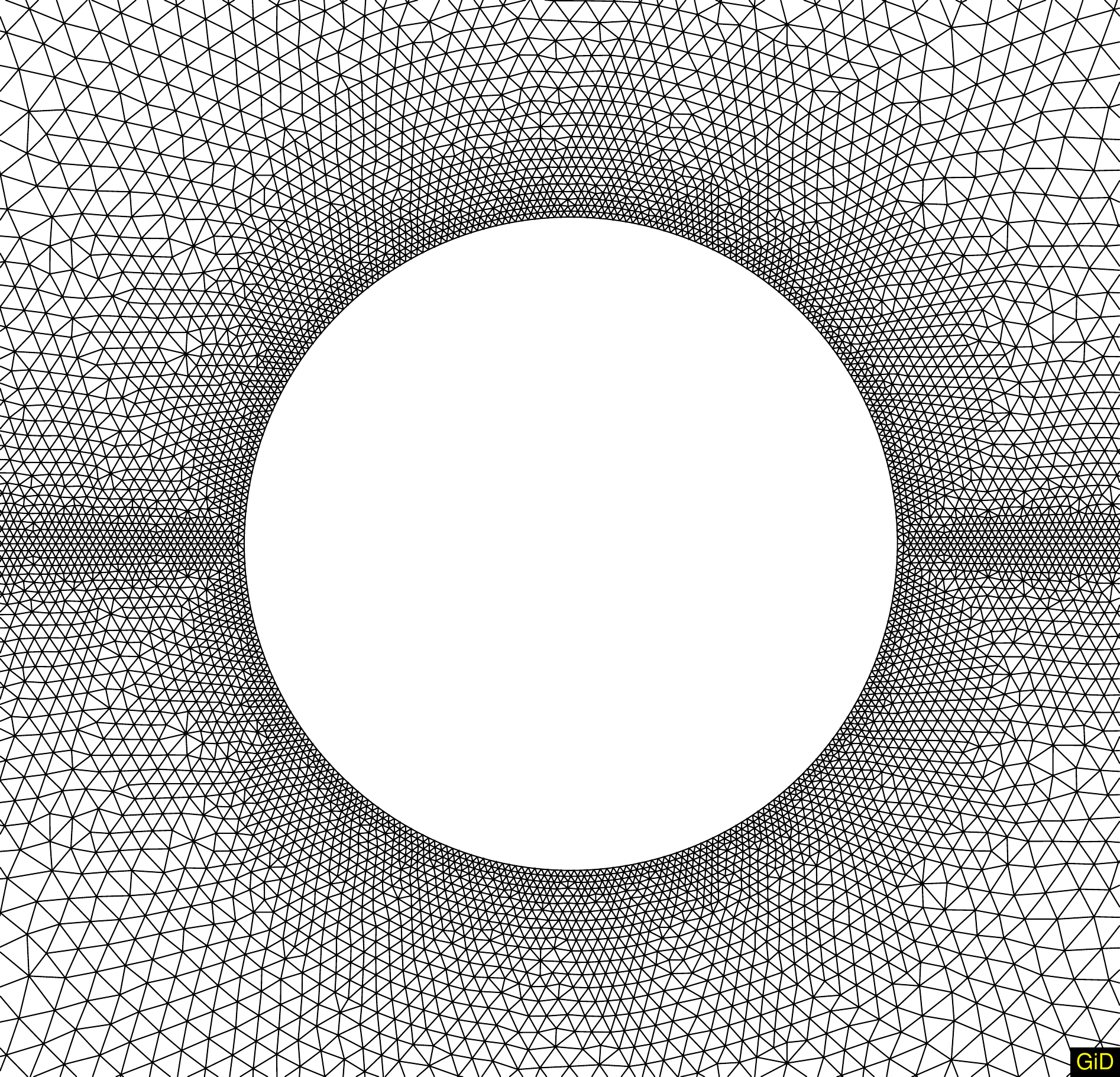}
    \caption{FEM reference mesh showing the upstream portion of the domain (left) and the local refinement around the cylinder (right)}
    \label{fig:Aeolian_mesh}
\end{figure}

The finite element discretization consists of a two-dimensional unstructured mesh comprising $139\,854$ linear triangular elements, with a global characteristic element size of \(h_K=0.1\) m, as shown in Figure~\ref{fig:Aeolian_mesh}. Local refinement to \(h_K=0.01\) m is applied around the cylinder, while the maximum element size in the PML region is set to \(h_K=0.05\) m. These refinements provide increased spatial resolution in the vicinity of the cylinder and within the absorbing layer. The same physical PML configuration is employed in the FEM and PINN simulations.

The BDF2 scheme, initialized with a BDF1 step, is employed for temporal discretization with a constant time step of $\Delta t=0.001\,\mathrm{s}$. The nonlinear problem is solved using Picard iterations, with a maximum of six iterations per time step and a convergence tolerance of $10^{-6}$. The resulting monolithic linear systems are solved using the iterative BiCGSTAB method~\cite{Vorst1992}, with a relative tolerance of $10^{-6}$. For this benchmark, the FEM reference trajectory is computed using the ASGS/VMS formulation with dynamic subscales and tracking enabled.

\subsubsection{PINN configuration}
The transient isentropic PINN approximates the two velocity components and the normalized pressure perturbation through the network outputs \((u_\theta,v_\theta,p_\theta)\). The thermodynamic state is recovered from the predicted pressure according to the reconstruction procedure described in Section~\ref{subsec:common_physical}.

The PDE loss is composed of separate contributions for the \(x\)-momentum, \(y\)-momentum, and continuity residuals. The boundary loss is evaluated independently on the inlet, outlet, and cylinder boundaries, while the initial-condition loss is imposed separately on the \(u_{\rm IC}\), \(v_{\rm IC}\), and \(p_{\rm IC}\) fields. For the first temporal window, these fields are obtained from the developed isentropic FEM state defining \(t=0\); for subsequent windows, they are provided by the terminal PINN prediction of the preceding window. Separate collocation sets are employed for the PDE, boundary, and initial-condition contributions, using a fixed PRNG seed for reproducibility.

The PDE collocation domain includes both the physical-flow region and the PML. The damping coefficient \(\alpha(\mathbf{x})\) vanishes outside the absorbing layer, while the PML contributions are activated within it. The prescribed dimensional reference velocity is \(\mathbf{u}_{\mathrm{ref}}=(U,0)\), corresponding to \(\mathbf{u}_{\mathrm{ref}}^{*}=(1,0)\) in the normalized PML terms, and the pressure perturbation is damped towards zero.

The temporal domain decomposition described in Section~\ref{subsec:temporal_strategies} is used to subdivide the transient simulation into consecutive training windows. The total PINN temporal interval of \(3\) s is divided into \(300\) windows of size $\Delta t_w=0.01~\mathrm{s}$. Within each temporal window, a continuous-time PINN formulation is employed, with temporal derivatives evaluated through automatic differentiation rather than a BDF discretization.

NTK-based loss weighting is employed together with causal weighting to balance the different loss contributions and account for the temporal evolution within each time window. The causal weighting is applied independently within each temporal window using \(32\) temporal chunks. For the coupled momentum and continuity equations, causal weights are computed from the individual residual components and combined by taking their minimum at each temporal chunk. The resulting common causal weight is applied to the governing-equation residual contributions. Table~\ref{tab:pinn_config_aeolian} summarizes the PINN configuration used for the main aeolian-tone results.

\begin{table}[!htbp]
\caption{PINN configuration adopted for the aeolian-tone benchmark. Training parameters are specified per temporal window, and initial loss weights are assigned to the corresponding individual components.}
\label{tab:pinn_config_aeolian}
\centering
\fontsize{8.5}{10.2}\selectfont
\setlength{\tabcolsep}{4pt}
\renewcommand{\arraystretch}{1.05}
\begin{tabular}{@{}l@{\hspace{3em}}l@{}}
\begin{tabular}[t]{@{}lc@{}}
\toprule
\textbf{Parameter} & \textbf{Config.} \\
\midrule
\textbf{Architecture} & \\
\cmidrule(lr){1-2}
Architecture & MLP \\
Layers & 6 \\
Neurons per layer & 128 \\
Activation function & GELU \\
FF scale & 2.5 \\
FF dim. & 64 \\
RWF $(mean, std)$ & $(1.5,\,0.1)$ \\
\addlinespace[0.5em]
\textbf{Training} & \\
\cmidrule(lr){1-2}
Total simulation time & $3.0~\mathrm{s}$ \\
Temporal windows & 300 \\
Window duration & $0.01~\mathrm{s}$ \\
Windows per training run & 1 \\
IC batch size & 256 \\
Cylinder batch size & 256 \\
Inlet batch size & 256 \\
Outlet batch size & 256 \\
Residual batch size & 512 \\
Training steps/window & 200\,000 \\
PRNG seed & 123 \\
\bottomrule
\end{tabular}
&
\begin{tabular}[t]{@{}lc@{}}
\toprule
\textbf{Parameter} & \textbf{Config.} \\
\midrule
\textbf{Loss weighting} & \\
\cmidrule(lr){1-2}
Weighting scheme & NTK \\
Initial $\lambda_{\mathrm{IC}}$ $(u,v,p)$ & 1.0 \\
Initial $\lambda_{\mathrm{BC}}$ & 1.0 \\
Initial $\lambda_{\mathrm{PDE}}$ $(r_c,r_u,r_v)$ & 5.0 \\
Weight $\beta_\lambda$ & 0.9 \\
Weight update & 1\,000 \\
\addlinespace[0.5em]
\textbf{Optimization} & \\
\cmidrule(lr){1-2}
Optimizer & SOAP \\
Initial learning rate & $10^{-3}$ \\
First-moment decay $\beta_1$ & 0.95 \\
LR decay rate & 0.9 \\
LR decay steps & 3\,000 \\
Warm-up steps & 7\,000 \\
\addlinespace[0.5em]
\textbf{Causal weighting} & \\
\cmidrule(lr){1-2}
Causal weighting & Yes \\
Causal tolerance $\varepsilon_c$ & 1.0 \\
Causal chunks & 32 \\
\bottomrule
\end{tabular}
\end{tabular}
\end{table}

\subsubsection{Probe-based temporal and spectral analysis}
\label{subsec:aeolian_spectral_analysis}

To assess the temporal and spectral behavior of the flow, velocity and pressure histories are extracted at selected monitoring points around the cylinder. The pressure probes are located at $(0,2)$, $(0,6)$, $(-2,0)$, $(-4,0)$, $(-6,0)$, $(-3,3)$, and $(3,0)$, with coordinates expressed in meters relative to the cylinder center. These locations sample different regions of the flow, including positions above the cylinder, along the upstream and downstream centerline, and diagonally upstream. Following the observations reported in~\cite{SEKHAVATI2025114258}, upstream probes are considered particularly relevant for examining acoustic fluctuations, whereas locations closer to the cylinder and its wake may contain stronger hydrodynamic contributions.

For the FEM solution, the signals are extracted by spatial interpolation at the prescribed probe coordinates. The PINN fields are evaluated directly at the same locations and physical times. In addition to the pressure histories, the temporal evolution of the velocity components is examined at $(0,6)$ for $u$ and $(3,0)$ for $v$. All pressure comparisons employ the same dimensional pressure-perturbation convention. 

The spectral analysis is performed over the common interval $t\in[0.2,3.0]$~s, after excluding the initial 0.2~s of the transient PINN simulation. The signals are sampled with a temporal spacing of $\Delta t_s = 0.001$~s, consistent with the FEM reference. The mean is subtracted from each signal and a Hann window is applied. The discrete Fourier transform is then computed using the real-valued fast Fourier transform (rFFT) without zero-padding, yielding a one-sided amplitude spectrum whose amplitudes are corrected for the coherent gain of the window. The frequency resolution is therefore determined by the duration of the retained signal,
\begin{equation}
\Delta f
=
\frac{1}{N_{\rm FFT}\Delta t_s}
\approx
0.357~\mathrm{Hz},
\end{equation}
where $N_{\rm FFT}$ is the number of temporal samples. Spectral peaks are identified as the local maxima of the amplitude spectrum within the frequency range $0<f\leq40~\mathrm{Hz}$, and the reported frequencies correspond to the centers of the associated frequency bins. The corresponding frequencies and amplitudes are compared between FEM and PINN at the same probe locations.

The characteristic vortex-shedding frequency $f_s$ is also expressed through the Strouhal number,
\begin{equation}
\mathrm{St}
=
\frac{f_sD}{U},
\end{equation}
where $D$ is the cylinder diameter and $U$ is the prescribed inflow velocity.

\section{Numerical results and discussion\label{sec5:numerical}}
\subsection{Manufactured-solution verification}

\subsubsection{Steady formulations}
The steady incompressible and isentropic MMS cases are evaluated using the baseline and advanced PINN configurations reported in Table~\ref{tab:mms_steady_config}. Table~\ref{tab:mms_steady_baseline_vs_advanced} presents the relative $L^2$ and $L^\infty$ errors after $200\,000$ training steps. The advanced configuration reduces the $L^2$ errors by factors of approximately $44$--$70$ for the incompressible formulation and $54$--$88$ for the isentropic formulation, depending on the field.

\begin{table}[!htbp]
\centering
\small
\caption{Relative $L^2$ and $L^\infty$ errors for the steady MMS benchmarks, comparing the baseline and advanced PINN configurations. Errors are computed using the amplitude-normalized measures defined in Section~\ref{sec:Comp_and_cvg} on a uniform $200\times200$ verification grid. All results correspond to $200\,000$ training steps.}
\label{tab:mms_steady_baseline_vs_advanced}
\renewcommand{\arraystretch}{1.3}
\footnotesize
\setlength{\tabcolsep}{3pt}
\begin{tabular}{@{} l c c c c c c @{}}
\toprule
\textbf{Configuration}
& \textbf{$L^2(u)$}
& \textbf{$L^2(v)$}
& \textbf{$L^2(p)$}
& \textbf{$L^\infty(u)$}
& \textbf{$L^\infty(v)$}
& \textbf{$L^\infty(p)$} \\
\midrule

Incomp., baseline
& $1.08\times10^{-4}$
& $1.14\times10^{-4}$
& $1.92\times10^{-4}$
& $1.55\times10^{-3}$
& $1.56\times10^{-3}$
& $1.07\times10^{-3}$ \\

Incomp., advanced
& $1.89\times10^{-6}$
& $1.64\times10^{-6}$
& $4.41\times10^{-6}$
& $4.96\times10^{-6}$
& $5.15\times10^{-6}$
& $1.29\times10^{-5}$ \\

\midrule

Isen., baseline
& $1.23\times10^{-4}$
& $1.29\times10^{-4}$
& $1.28\times10^{-4}$
& $1.78\times10^{-3}$
& $1.80\times10^{-3}$
& $1.52\times10^{-3}$ \\

Isen., advanced
& $1.40\times10^{-6}$
& $1.58\times10^{-6}$
& $2.37\times10^{-6}$
& $4.26\times10^{-6}$
& $5.18\times10^{-6}$
& $8.58\times10^{-6}$ \\

\bottomrule
\end{tabular}
\end{table}

Both formulations exhibit baseline relative $L^2$ errors of order $10^{-4}$, with no systematic accuracy penalty associated with the isentropic formulation in this benchmark. The advanced configurations achieve errors of order $10^{-6}$ for all fields, with the isentropic case showing slightly lower $L^2$ errors, particularly for pressure. The reduction is also observed in the maximum pointwise errors, although their relative magnitudes remain field-dependent.

\begin{figure}[!htbp]
    \centering
    \includegraphics[width=0.495\linewidth]{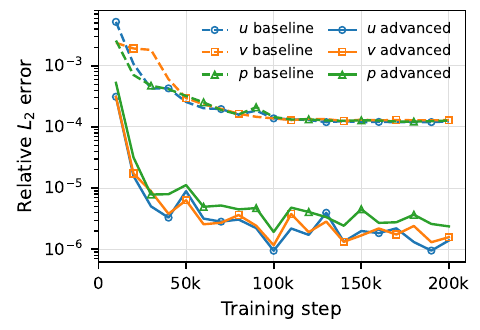} \hfill
    \includegraphics[width=0.495\linewidth]{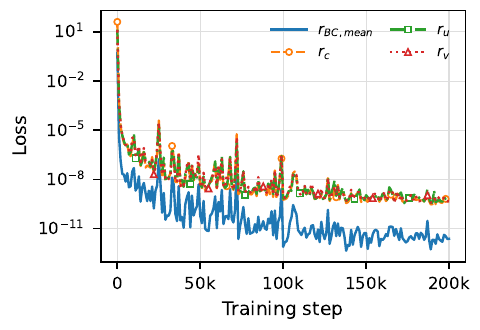}
    \caption{Training evolution for the steady isentropic MMS benchmark. Relative $L^2$ errors of the velocity and pressure fields for the    baseline and advanced configurations, evaluated every $10\,000$ training steps (left). Evolution of the representative boundary loss and the individual PDE residual losses for the advanced configuration, evaluated every $1\,000$ training steps (right)}
    \label{fig:MMS_Ste_L2-ERROR}
\end{figure}

Figure~\ref{fig:MMS_Ste_L2-ERROR} examines the training evolution for the steady isentropic MMS case, comparing the baseline and advanced $L^2$ errors (left) and the representative loss components of the advanced configuration (right). The reported boundary loss corresponds to the mean of the eight velocity boundary contributions, while the pressure-anchor loss is not displayed.

The baseline errors decrease rapidly during the initial training stage and subsequently remain of order $10^{-4}$ from approximately $100\,000$ steps onward. The advanced configuration reaches substantially lower errors, although non-monotonic fluctuations are observed between checkpoints. During the final training stages, the PDE residual losses reach orders of $10^{-9}$--$10^{-10}$, while the representative boundary loss remains around $10^{-12}$--$10^{-11}$. The continued reduction of these losses does not necessarily correspond to a monotonic decrease in the relative $L^2$ error. Accordingly, the $200\,000$-step budget is retained as a common comparison point rather than an optimal stopping criterion.

\subsubsection{Unsteady formulations}
At the reference horizon $T=0.25$, Table~\ref{tab:mms_unsteady_selected} reports the temporal RMS of the relative $L^2$ errors for the selected incompressible and isentropic configurations after $150\,000$ training steps. 
Pressure exhibits the largest error in both formulations, while the selected isentropic configuration yields lower errors for all three fields in this benchmark.

\begin{table}[!htbp]
\centering
\small
\caption{Temporal RMS of the amplitude-normalized \(L^2\) errors for the
selected unsteady MMS configurations at \(T=0.25\). The RMS values are
computed over 11 uniformly distributed evaluation times,
\(t=\{0,0.025,\ldots,0.25\}\). All results correspond to
\(150\,000\) training steps.}
\label{tab:mms_unsteady_selected}
\renewcommand{\arraystretch}{1.3}
\begin{tabular}{@{} l c c c @{}}
\toprule
\textbf{Formulation}
& \textbf{\(\mathrm{RMS}_t[L^2(u)]\)}
& \textbf{\(\mathrm{RMS}_t[L^2(v)]\)}
& \textbf{\(\mathrm{RMS}_t[L^2(p)]\)} \\
\midrule

Incompressible
& \(1.01\times10^{-3}\)
& \(1.35\times10^{-3}\)
& \(5.95\times10^{-3}\) \\

Isentropic
& \(5.63\times10^{-4}\)
& \(4.10\times10^{-4}\)
& \(2.58\times10^{-3}\) \\

\bottomrule
\end{tabular}
\end{table}

\begin{figure}[ht]
    \centering
    \includegraphics[width=0.495\linewidth]{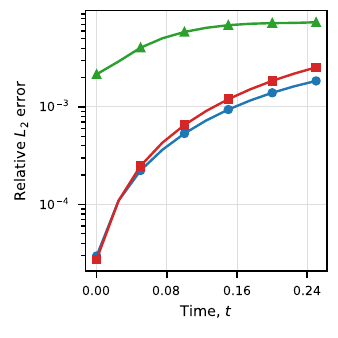}
    \includegraphics[width=0.495\linewidth]{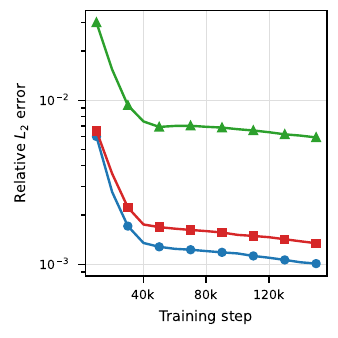}
    \newline
    \includegraphics[width=0.495\linewidth]{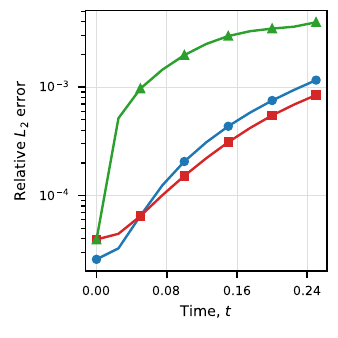}
    \includegraphics[width=0.495\linewidth]{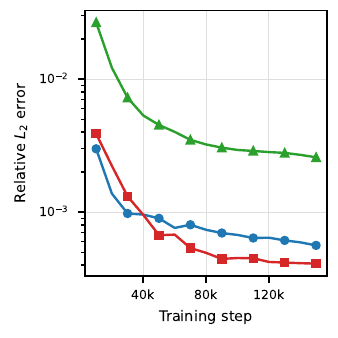}
    \newline\includegraphics[width=0.3\linewidth]{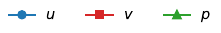}
    \caption{Relative $L^2$ errors for the unsteady MMS at $T=0.25$. Temporal distribution after $150\,000$ training steps (left) and error evolution during training (right), for the incompressible (top) and isentropic (bottom) formulations} 
    \label{fig:mms_unst_L2evol}
\end{figure}

Figure~\ref{fig:mms_unst_L2evol} shows the temporal distribution of the $L^2$ errors and their evolution with the number of training steps. The errors vary over the normalized time interval, while increasing the training budget generally reduces their magnitude, although the rate of improvement becomes progressively smaller. Non-monotonic variations are also observed, particularly for pressure. The $150\,000$-step training budget is therefore used as a common comparison budget rather than as an optimal stopping criterion. 

The training configurations selected at $T = 0.25$ are kept fixed across the tested temporal horizons $T = 0.1, 0.25, 0.5, 1.0$, and 2.0, without further hyperparameter tuning. Table~\ref{tab:mms_unsteady_horizon} shows a pronounced deterioration of the incompressible configuration for $T\geq1$, reaching a global RMS of $1.34$ at $T=2$, compared with $1.57\times10^{-2}$ for the isentropic configuration. The isentropic errors do not increase monotonically with the temporal horizon.

\begin{table}[!htbp]
\centering
\small
\caption{Sensitivity to temporal horizon of the selected unsteady MMS
configurations. The configurations selected at $T = 0.25$ are kept fixed without further hyperparameter tuning for all temporal horizons. The reported quantity is
\(\mathrm{RMS}_{\mathrm{global}}\), computed over 11 uniformly distributed
evaluation times for each temporal horizon.}
\label{tab:mms_unsteady_horizon}
\renewcommand{\arraystretch}{1.3}
\begin{tabular}{@{} l c c c c c @{}}
\toprule
\textbf{Formulation}
& \(\mathbf{T=0.10}\)
& \(\mathbf{T=0.25}\)
& \(\mathbf{T=0.50}\)
& \(\mathbf{T=1.00}\)
& \(\mathbf{T=2.00}\) \\
\midrule

Incompressible
& \(4.82\times10^{-3}\)
& \(3.57\times10^{-3}\)
& \(1.45\times10^{-2}\)
& \(1.58\times10^{-1}\)
& \(1.34\) \\

Isentropic
& \(1.35\times10^{-3}\)
& \(1.55\times10^{-3}\)
& \(6.13\times10^{-3}\)
& \(4.20\times10^{-3}\)
& \(1.57\times10^{-2}\) \\

\bottomrule
\end{tabular}
\end{table}

The selected incompressible configuration employs temporal causal weighting, whereas the isentropic configuration does not. To examine its effect on global approximation accuracy at $T=1$, Table~\ref{tab:mms_unsteady_ablation_T1} presents a sequential ablation of the incompressible configuration. With all other training settings unchanged, the global RMS error is approximately $42$ times higher with causal weighting than without it ($1.58\times10^{-1}$ versus $3.80\times10^{-3}$). Thus, causal weighting adversely affects global approximation accuracy for this configuration and temporal horizon. The error obtained without causal weighting is comparable to the $4.20\times10^{-3}$ obtained with the selected isentropic configuration. Subsequent removal of NTK weighting and replacement of SOAP with Adam progressively increase the error, although it remains below that of the original causally weighted configuration.

\begin{table}[!htbp]
\centering
\small
\caption{Ablation study of the selected training components for the incompressible unsteady MMS problem at \(T=1\). The Advanced case corresponds to the selected configuration, while A1--A3 denote successive removal of causal weighting, NTK-based loss weighting, and SOAP, respectively. All cases use the same network architecture, training budget, and evaluation procedure.}
\label{tab:mms_unsteady_ablation_T1}
\renewcommand{\arraystretch}{1.3}
\footnotesize
\setlength{\tabcolsep}{3pt}
\begin{tabular}{@{} l c c c c c c c @{}}
\toprule
\textbf{Case}
& \textbf{SOAP}
& \textbf{NTK}
& \textbf{Causal}
& \textbf{\(\mathrm{RMS}_t[L^2(u)]\)}
& \textbf{\(\mathrm{RMS}_t[L^2(v)]\)}
& \textbf{\(\mathrm{RMS}_t[L^2(p)]\)}
& \textbf{\(\mathrm{RMS}_{\mathrm{global}}\)} \\
\midrule

Advanced
& \(\checkmark\)
& \(\checkmark\)
& \(\checkmark\)
& \(6.05\times10^{-2}\)
& \(9.77\times10^{-2}\)
& \(2.48\times10^{-1}\)
& \(1.58\times10^{-1}\) \\

A1
& \(\checkmark\)
& \(\checkmark\)
& --
& \(2.46\times10^{-3}\)
& \(2.09\times10^{-3}\)
& \(5.74\times10^{-3}\)
& \(3.80\times10^{-3}\) \\

A2
& \(\checkmark\)
& --
& --
& \(3.49\times10^{-3}\)
& \(2.36\times10^{-3}\)
& \(9.89\times10^{-3}\)
& \(6.21\times10^{-3}\) \\

A3
& --
& --
& --
& \(1.41\times10^{-2}\)
& \(1.17\times10^{-2}\)
& \(3.44\times10^{-2}\)
& \(2.25\times10^{-2}\) \\

\bottomrule
\end{tabular}
\end{table}

Conversely, at the shorter horizon $T=0.1$, introducing causal weighting into the selected isentropic configuration reduces the global RMS from $1.35\times10^{-3}$ to $8.17\times10^{-4}$, an improvement of approximately $40\%$. Additional training-sensitivity results, including the interaction between causal weighting and Fourier features, are reported in~\ref{app:mms_unsteady_extended_ablation}.

\subsubsection{Discussion}
For the steady MMS benchmarks, the selected advanced configuration reduces the relative $L^2$ errors from approximately $10^{-4}$ to $10^{-6}$ for both formulations. However, in the unsteady cases, the training configurations selected at $T=0.25$ do not maintain the same accuracy across other temporal horizons, with a non-monotonic response observed for the isentropic case. The ablation studies further reveal that causal weighting can have contrasting effects under the tested conditions: removing it substantially improves the incompressible results at $T=1$, whereas introducing it improves the isentropic results at $T=0.1$. These observations do not establish a general trend for causal weighting or a ranking of the governing formulations; rather, they show that the accuracy differences observed between them are also influenced by the chosen training strategy. Thus, the effectiveness of the selected advanced features depends on the configuration and temporal horizon considered.

Unlike the stabilized FEM formulation employed in this work, the PINN formulation enforces the governing equations through strong-form residuals without introducing analogous stabilization terms. The architectural and training strategies examined here can improve the resulting approximations, but they operate on the network representation and optimization process and are not equivalent to FEM stabilization. In view of the training sensitivity observed in MMS, advanced features and configuration choices constitute an important source of variation in PINN accuracy, without establishing that they are the sole cause of the numerical difficulties encountered.

\subsection{Backward-facing-step problem}
\subsubsection{Global field comparison}

\begin{figure}[!htbp]
    \centering
    \begin{subfigure}{0.49\textwidth}
        \centering
        \includegraphics[width=\linewidth]{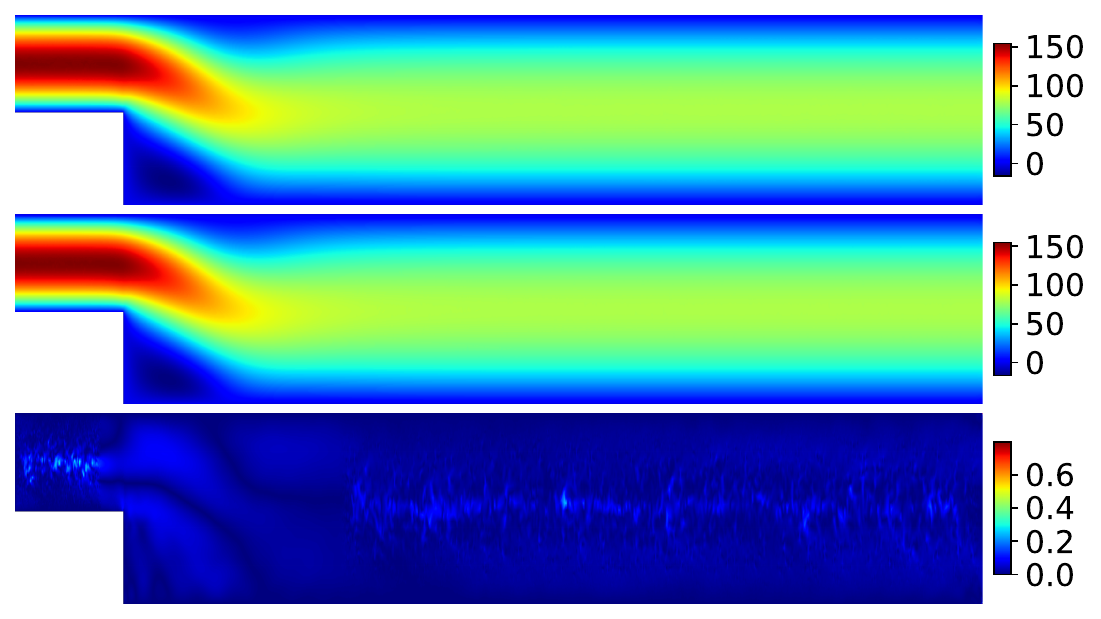}
        \caption{Incompressible, \(u\)}
        \label{fig:bfs_u_incomp}
    \end{subfigure}
    \hfill
    \begin{subfigure}{0.49\textwidth}
        \centering
        \includegraphics[width=\linewidth]{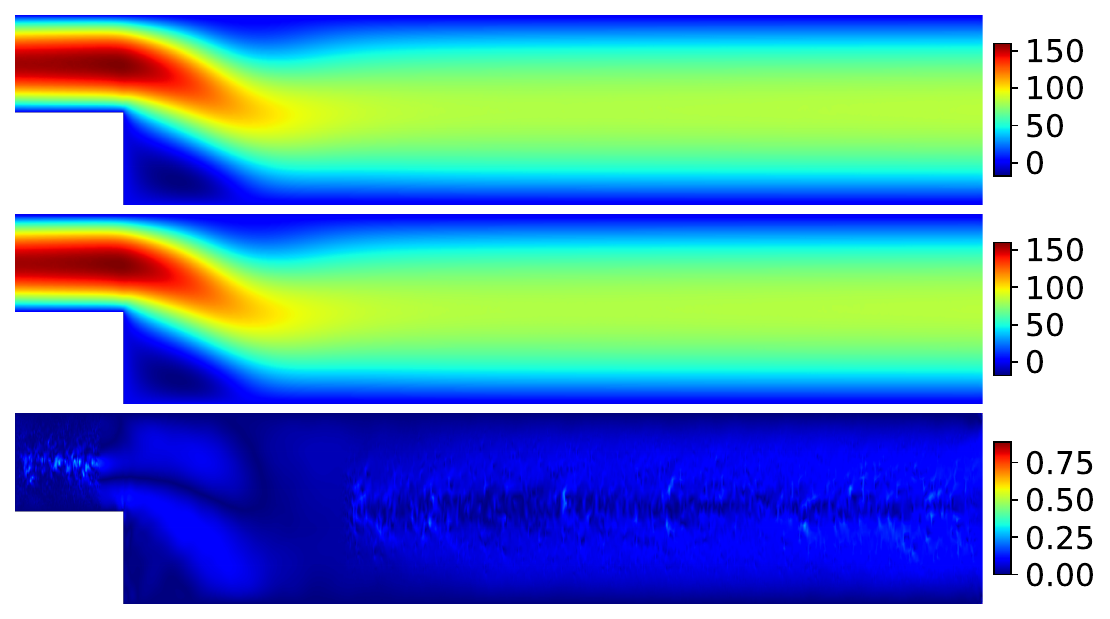}
        \caption{Isentropic, \(u\)}
        \label{fig:bfs_u_isen}
    \end{subfigure}

    \vspace{0.3cm}
    \begin{subfigure}{0.49\textwidth}
        \centering
        \includegraphics[width=\linewidth]{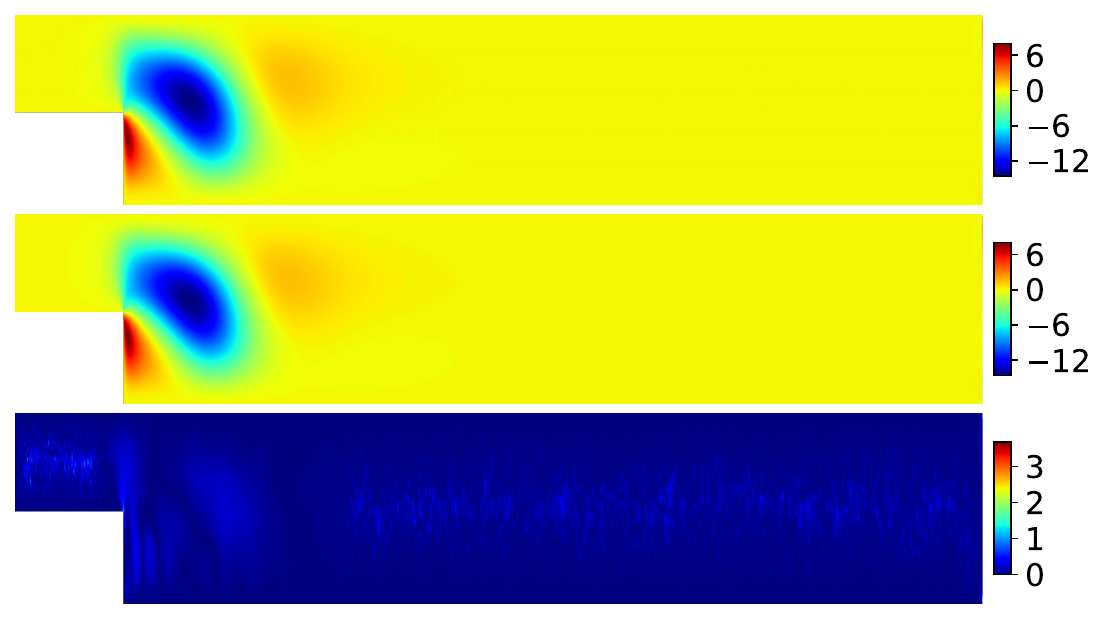}
        \caption{Incompressible, \(v\)}
        \label{fig:bfs_v_incomp}
    \end{subfigure}
    \hfill
    \begin{subfigure}{0.49\textwidth}
        \centering
        \includegraphics[width=\linewidth]{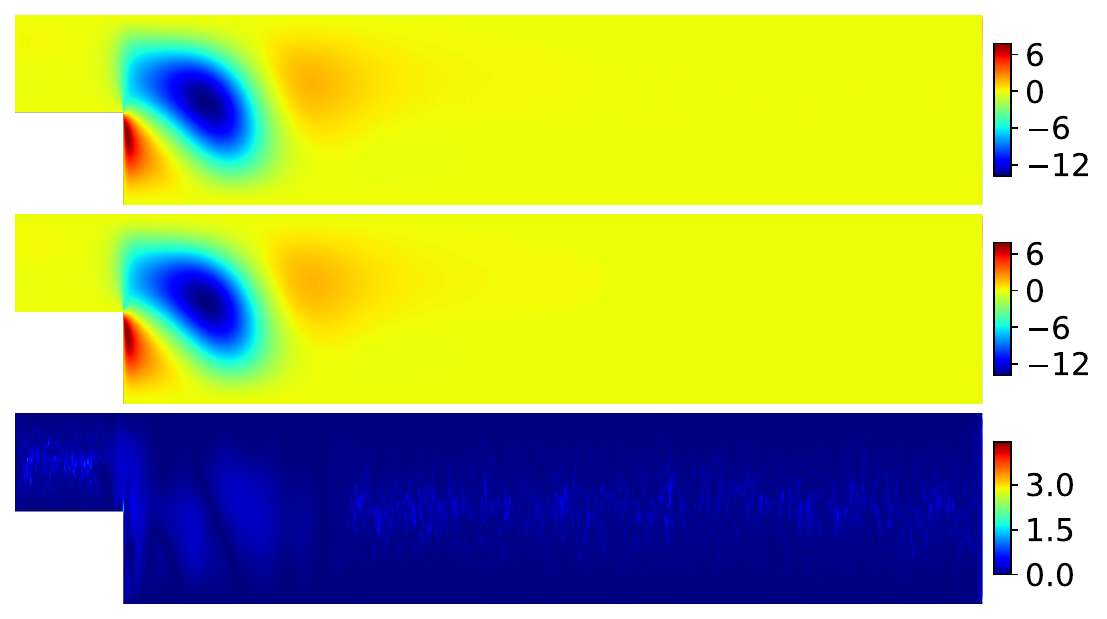}
        \caption{Isentropic, \(v\)}
        \label{fig:bfs_v_isen}
    \end{subfigure}

    \vspace{0.3cm}
    \begin{subfigure}{0.49\textwidth}
        \centering
        \includegraphics[width=\linewidth]{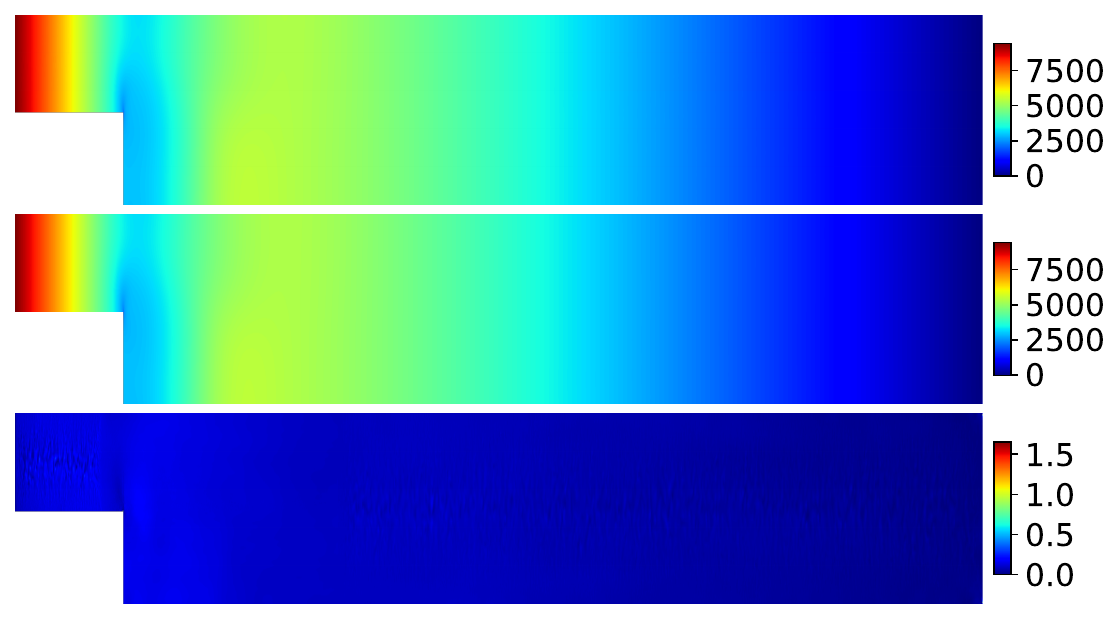}
        \caption{Incompressible, \(p\)}
        \label{fig:bfs_p_incomp}
    \end{subfigure}
    \hfill
    \begin{subfigure}{0.49\textwidth}
        \centering
        \includegraphics[width=\linewidth]{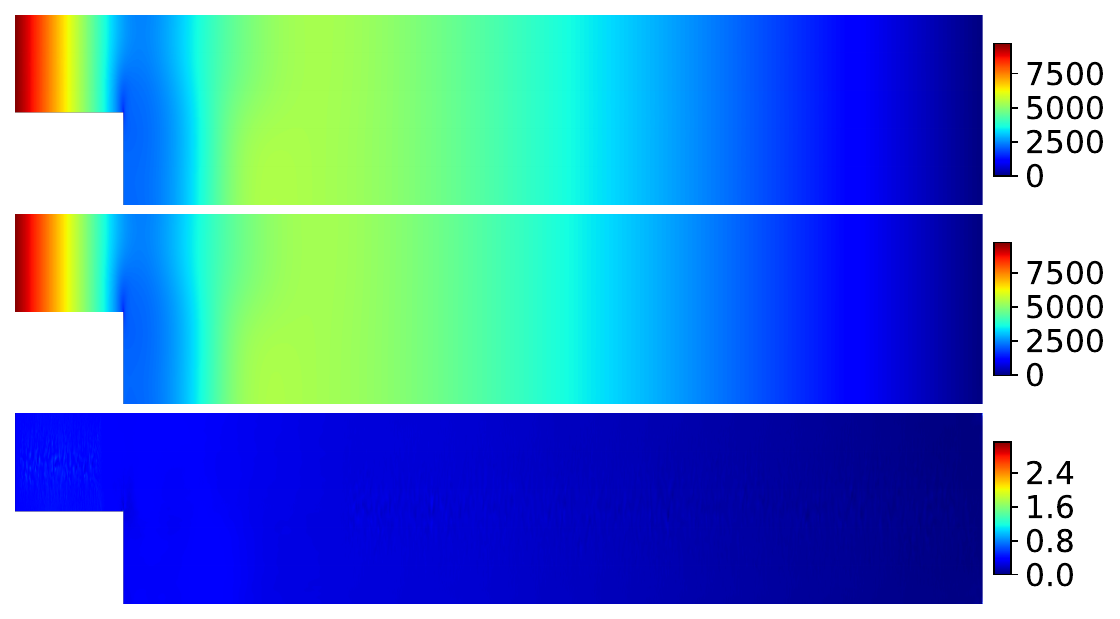}
        \caption{Isentropic, \(p\)}
        \label{fig:bfs_p_isen}
    \end{subfigure}

    \caption{Comparison of the \(u\), \(v\), and \(p\) fields for the incompressible and isentropic BFS. Each subfigure shows, from top to bottom, the FEM reference, the PINN prediction, and the absolute error expressed as a percentage of the maximum absolute value of the corresponding FEM field}
    \label{fig:bfs_contours}
\end{figure}

For both incompressible and isentropic formulations, the relative $L^2$ errors are of order $10^{-4}$--$10^{-3}$, with the lowest errors obtained for the $u$ component (Table~\ref{tab:bfs_field_errors}). The corresponding FEM reference fields, PINN predictions, and normalized absolute errors are compared in Figure~\ref{fig:bfs_contours}. The $v$ component exhibits the largest disparity between global and maximum errors, while the isentropic formulation presents a larger pressure error than the incompressible case. The largest discrepancies are spatially localized, particularly near the step.

\begin{table}[!htbp]
\centering
\small
\caption{Amplitude-normalized relative \(L^2\) and \(L^\infty\) errors for the incompressible and isentropic BFS benchmarks. PINN predictions are evaluated at the FEM solution points. All results correspond to \(300\,000\) training steps.}
\label{tab:bfs_field_errors}
\renewcommand{\arraystretch}{1.3}
\footnotesize
\setlength{\tabcolsep}{3pt}
\begin{tabular}{@{} l c c c c c c @{}}
\toprule
\textbf{Formulation}
& \textbf{\(L^2(u)\)}
& \textbf{\(L^2(v)\)}
& \textbf{\(L^2(p)\)}
& \textbf{\(L^\infty(u)\)}
& \textbf{\(L^\infty(v)\)}
& \textbf{\(L^\infty(p)\)} \\
\midrule

Incompressible
& \(3.01\times10^{-4}\)
& \(9.19\times10^{-4}\)
& \(1.21\times10^{-3}\)
& \(7.99\times10^{-3}\)
& \(3.69\times10^{-2}\)
& \(1.66\times10^{-2}\) \\

Isentropic
& \(4.50\times10^{-4}\)
& \(1.09\times10^{-3}\)
& \(3.04\times10^{-3}\)
& \(8.39\times10^{-3}\)
& \(4.22\times10^{-2}\)
& \(2.12\times10^{-2}\) \\

\bottomrule
\end{tabular}
\end{table}

\begin{figure}[!htbp]
    \centering
    \includegraphics[width=1.0\linewidth]{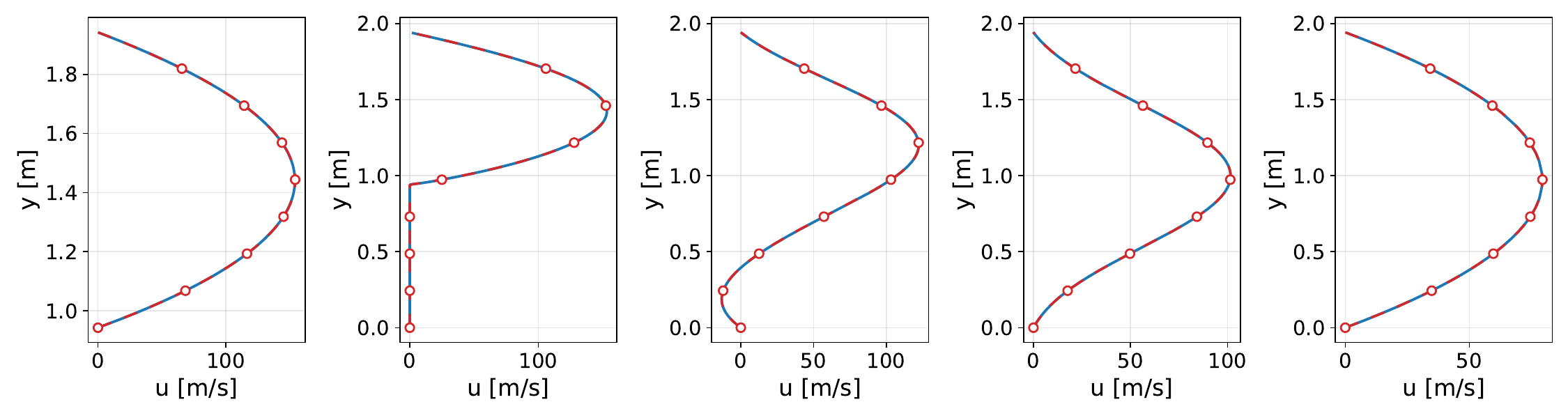}
    \includegraphics[width=1.0\linewidth]{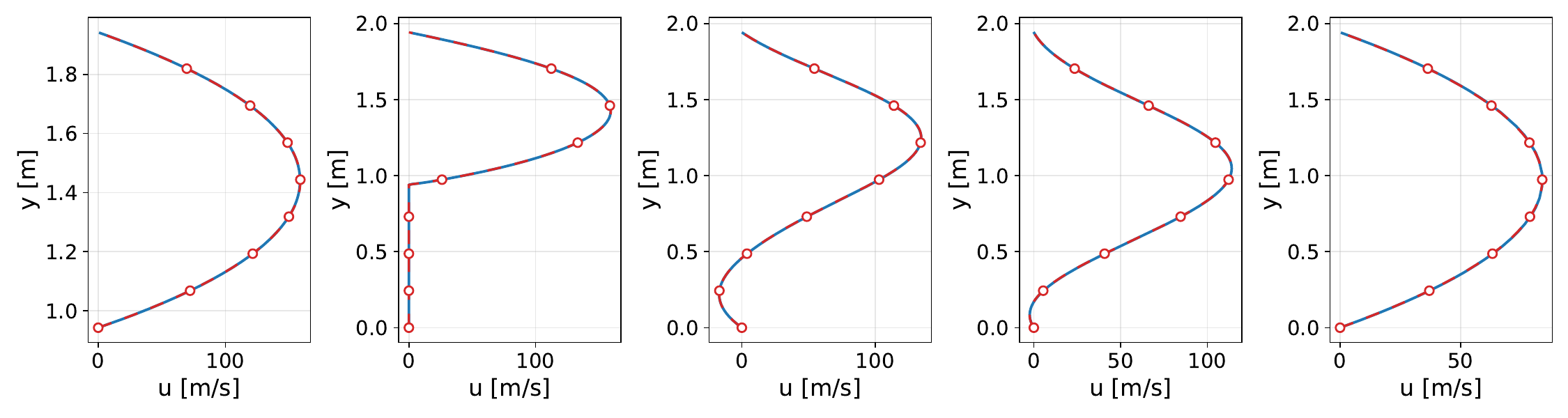}
    \newline
    \includegraphics[width=0.3\linewidth]{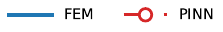}
    \caption{Comparison of the FEM and PINN \(u\)-velocity profiles at selected streamwise locations for the incompressible (top) and isentropic (bottom) BFS formulations}
    \label{fig:bfs_profiles}
\end{figure}

Figure~\ref{fig:bfs_profiles} compares the $u$-velocity profiles at $x=4$, $5$, $8$, $10$, and $40$~m. The FEM and PINN profiles show close agreement at all selected locations for both formulations, including the separated-flow region.

\begin{figure}[ht]
    \centering
    \includegraphics[width=1.0\linewidth]{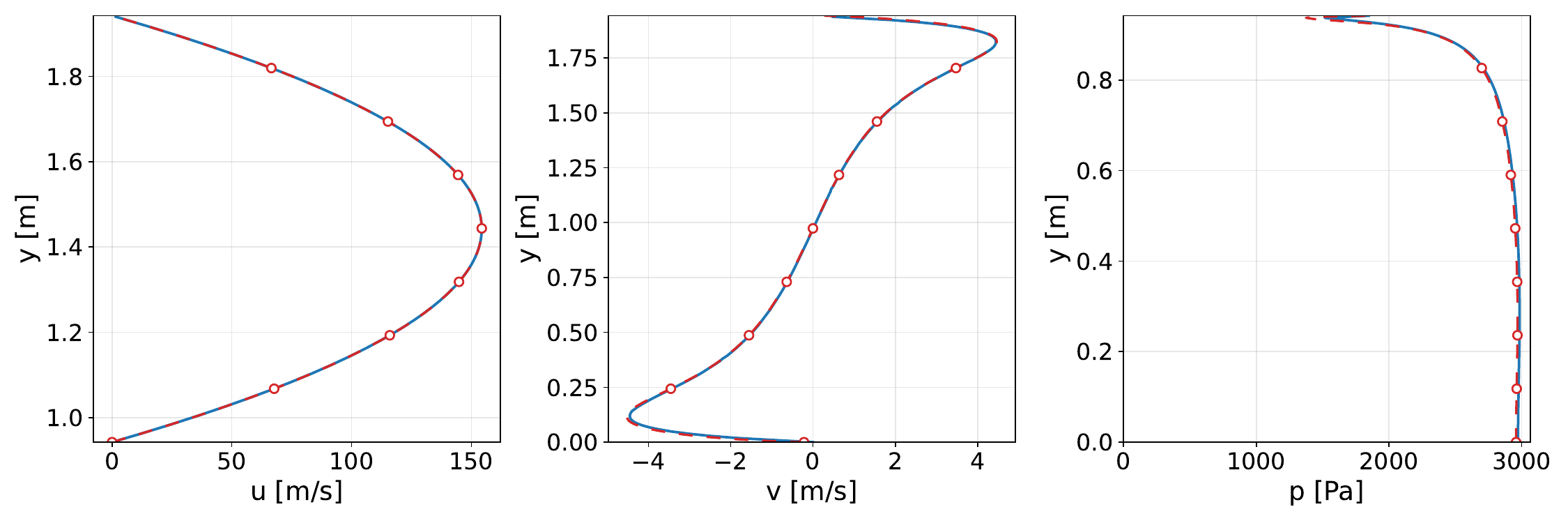}
    \includegraphics[width=1.0\linewidth]{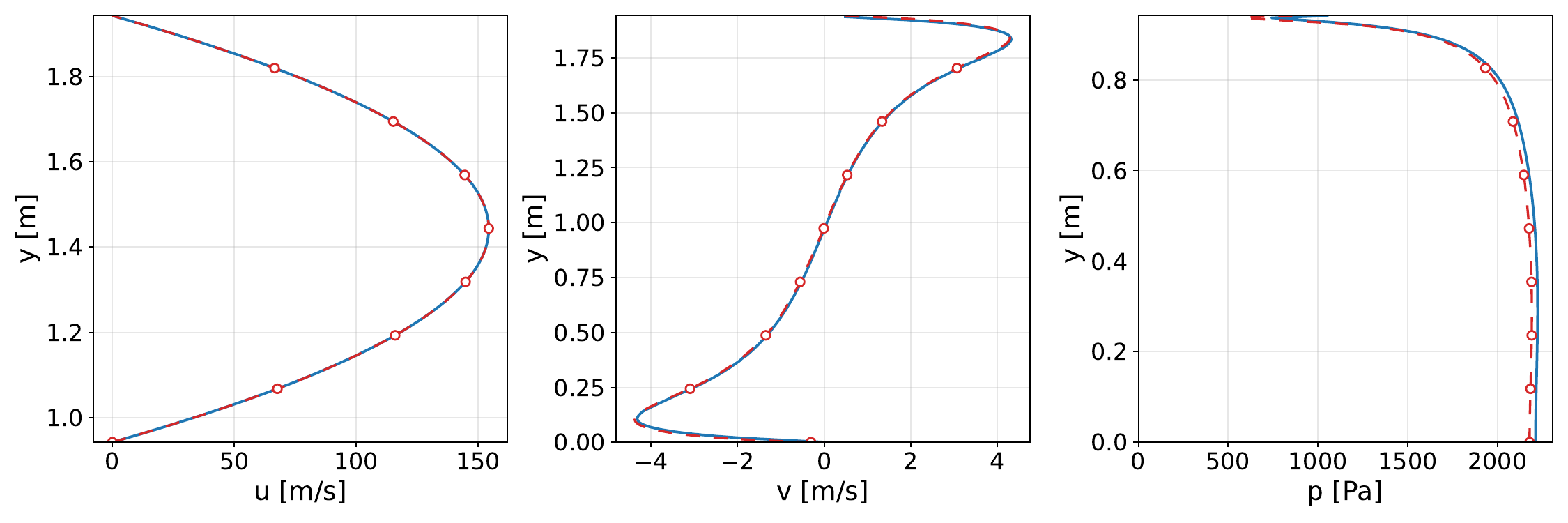}
    \newline
    \includegraphics[width=0.3\linewidth]{8.profiles_legend.pdf}
    \caption{Comparison of representative FEM and PINN boundary profiles for the incompressible (top) and isentropic (bottom) BFS formulations. From left to right: inlet \(u\)-velocity, outlet \(v\)-velocity, and pressure along the vertical step boundary}
    \label{fig:bfs_boundaries}
\end{figure}

Figure~\ref{fig:bfs_boundaries} compares representative boundary profiles. The prescribed inlet velocity is closely reproduced in both formulations. At the outlet, the FEM solution exhibits a non-uniform transverse velocity profile, consistent with the zero-traction condition, which constrains velocity gradients without prescribing the transverse velocity itself. The PINN reproduces this profile with small localized deviations. The largest boundary-level discrepancies occur in the pressure distribution along the vertical step, particularly near its corner. A small pressure offset is also observed over part of this boundary in the isentropic case.

\subsubsection{Flow separation and recirculation}
\begin{figure}[htpb]
    \centering
    \includegraphics[width=1.0\linewidth]{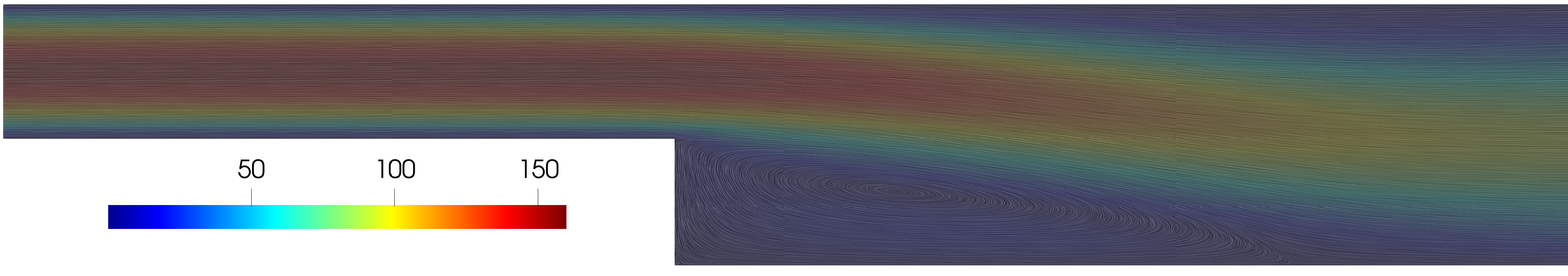}
    \\
    \includegraphics[width=1.0\linewidth]{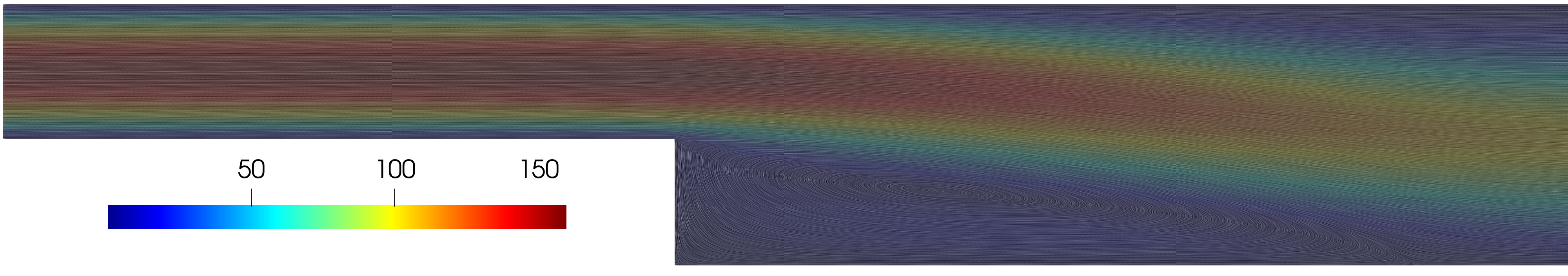}
        \caption{Velocity-field topology for the incompressible (top) and isentropic (bottom) BFS formulations visualized using surface LIC. The representation highlights the primary recirculation region downstream of the step and its larger streamwise extension in the isentropic case}
    \label{fig:BFS_streamcomp}
\end{figure}

The PINN reproduces the primary recirculation structure observed in the FEM solution for both formulations, as illustrated by the LIC representations in Figure~\ref{fig:BFS_streamcomp}.

Table~\ref{tab:bfs_reattachment_lit} compares the incompressible reattachment length with selected experimental and numerical references. The present FEM and PINN values, $4.8908$ and $4.8951$, respectively, lie within the reported literature range of $4.86$--$4.90$, with a FEM--PINN difference of approximately $0.09\%$.

\begin{table}[!htbp]
    \centering
        \caption{Comparison of the primary recirculation length for the backward-facing-step benchmark at \(Re_{D_h}=200\) and \(ER=H/h=1.9423\), reproducing the geometry of Armaly et al. The values attributed to Armaly et al.\,and Kanna et al.\,are those reproduced in the validation study of Kumar and Vengadesan, where they were used as reference data for comparison.}
    \label{tab:bfs_reattachment_lit}
    \begin{tabular}{lcc}
        \hline
        Source & \(x_r/S\) & Observation \\
        \hline
        Armaly et al. (1983)~\cite{Armaly_Durst_Pereira_Schönung_1983}
            & 4.8700 & Experimental \\
        Kanna et al. (2006)~\cite{Kanna01032006}
            & 4.8700 & Numerical \\
        Erturk (2008)~\cite{ERTURK2008633}
            & 4.9000 & Numerical \\
        Kumar and Vengadesan (2019)~\cite{KUMAR2019954}
            & 4.8600 & Numerical \\
        \hline
        FEM, present work
            & 4.8908 & Numerical \\
        PINN, present work
            & 4.8951 & Numerical \\
        \hline
    \end{tabular}
\end{table}

Table~\ref{tab:bfs_reattachment} reports the reattachment length $x_r/S$ and the normalized vortex-center coordinates $(x_c/S,y_c/S)$ for both formulations. All FEM--PINN differences remain below $0.4\%$, with the largest discrepancy occurring in $x_c/S$ for the isentropic case ($0.35\%$).

\begin{table}[!htbp]
\centering
\small
\caption{Reattachment length \(x_r/S\) and vortex-center coordinates \((x_c/S,y_c/S)\) for the incompressible and isentropic backward-facing-step benchmarks. Lengths are normalized by the step height \(S\). The percentage difference is defined as \(100|Q_{\mathrm{PINN}}-Q_{\mathrm{FEM}}|/|Q_{\mathrm{FEM}}|\), where \(Q\) denotes the corresponding normalized recirculation quantity.}
\label{tab:bfs_reattachment}
\renewcommand{\arraystretch}{1.35}
\begin{tabular}{@{} l l c c c @{}}
\toprule
\textbf{Case} & \textbf{Quantity}
& \textbf{FEM} & \textbf{PINN} & \textbf{Diff. (\%)} \\
\midrule

\multirow{3}{*}{Incompressible}
& \(x_r/S\) & \(4.8908\) & \(4.8951\) & \(0.09\) \\
& \(x_c/S\) & \(1.7481\) & \(1.7462\) & \(0.11\) \\
& \(y_c/S\) & \(0.5847\) & \(0.5855\) & \(0.13\) \\

\addlinespace

\multirow{3}{*}{Isentropic}
& \(x_r/S\) & \(5.8288\) & \(5.8361\) & \(0.13\) \\
& \(x_c/S\) & \(2.0887\) & \(2.0960\) & \(0.35\) \\
& \(y_c/S\) & \(0.5863\) & \(0.5865\) & \(0.03\) \\

\bottomrule
\end{tabular}
\end{table}

\begin{figure}[ht]
    \centering
    \includegraphics[width=0.495\linewidth]{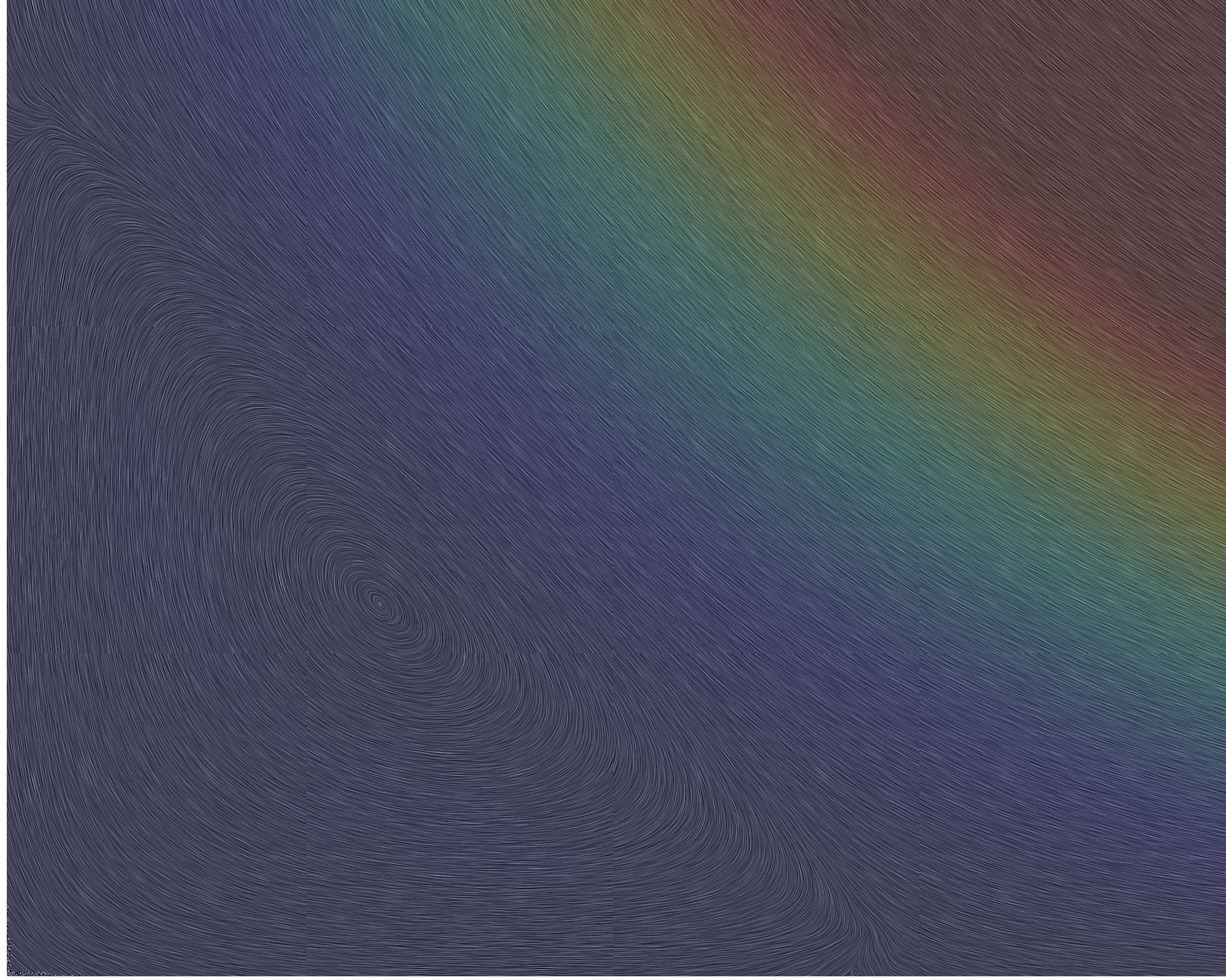}
    \label{fig:bfs_corner_fem}
    \includegraphics[width=0.495\linewidth]{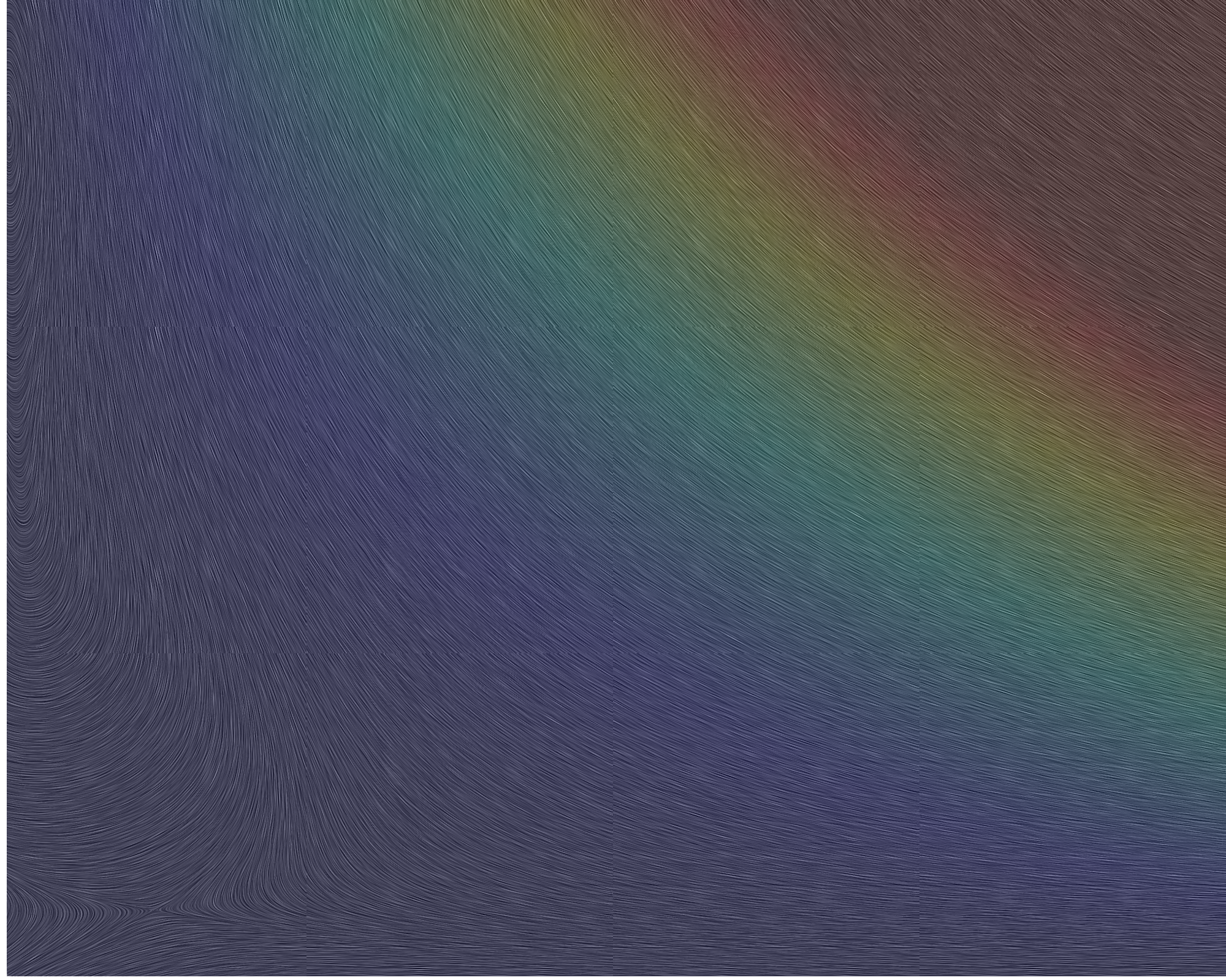}
    \label{fig:bfs_corner_pinn}
    \caption{Local comparison of the isentropic BFS flow topology near the step corner: FEM (left) and PINN (right). The secondary recirculation structure visible in the FEM solution is less clearly reproduced by the PINN}
    \label{fig:bfs_local}
\end{figure}

Despite the close agreement in the primary recirculation quantities, Figure~\ref{fig:bfs_local} reveals a localized discrepancy near the step corner. The FEM solution resolves a small secondary recirculation structure that is less clearly reproduced by the PINN, although the primary flow topology remains preserved. 

\subsubsection{Discussion}
The reattachment length increases by approximately $19.2\%$ from the incompressible to the isentropic configuration in both FEM and PINN, while the streamwise vortex-center position increases by $19.5\%$ and $20.0\%$, respectively. In contrast, the variation in $y_c/S$ remains below $0.3\%$. These formulation-dependent changes are substantially larger than the corresponding FEM--PINN discrepancies, which remain below $0.4\%$ for all the reported primary recirculation observables.

The incompressible BFS reattachment length predicted by
the PINN agrees with the literature, supporting the
accuracy of this primary flow observable. Across both formulations, the PINN reproduces the FEM fields with small global errors, although the agreement varies among fields, with larger pressure discrepancies in the isentropic case. The close agreement in these observables indicates that the PINN resolves the formulation-dependent changes in the main separated-flow structure. Nevertheless, this agreement does not imply uniform local fidelity, as the small secondary recirculation near the step corner is less clearly reproduced by the PINN than by FEM. The transferability of the selected isentropic PINN configuration to other Mach numbers is further examined in~\ref{app:bfs_ma_transfer}. The results show relative FEM--PINN differences below 0.31\% in the reattachment length over the range $0.01 \leq \mathrm{Ma} \leq 0.4$, without additional hyperparameter tuning.

\subsection{Aeolian tones problem}
\subsubsection{Comparison of flow fields}
\begin{figure}[!htbp]
    \centering
    \includegraphics[width=1.0\linewidth]{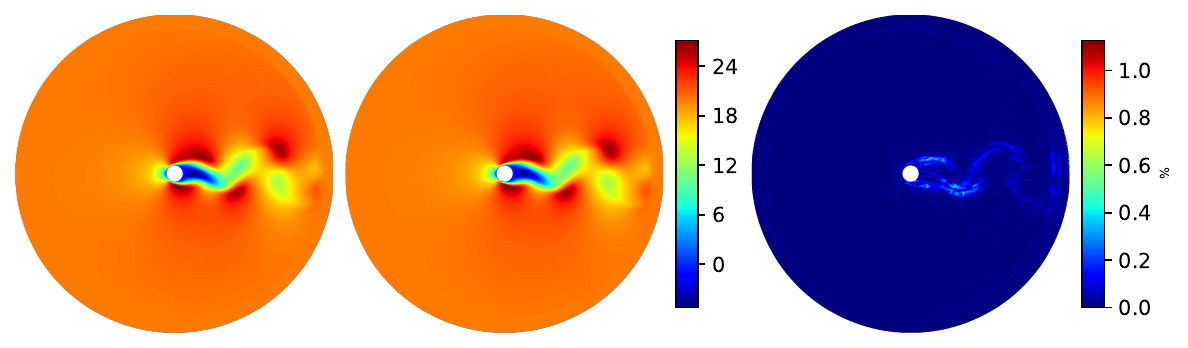}
    \includegraphics[width=1.0\linewidth]{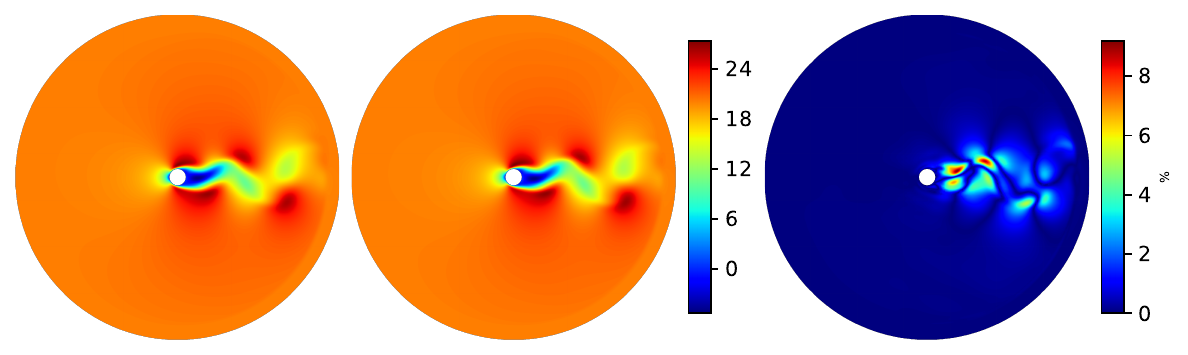}
    \includegraphics[width=1.0\linewidth]{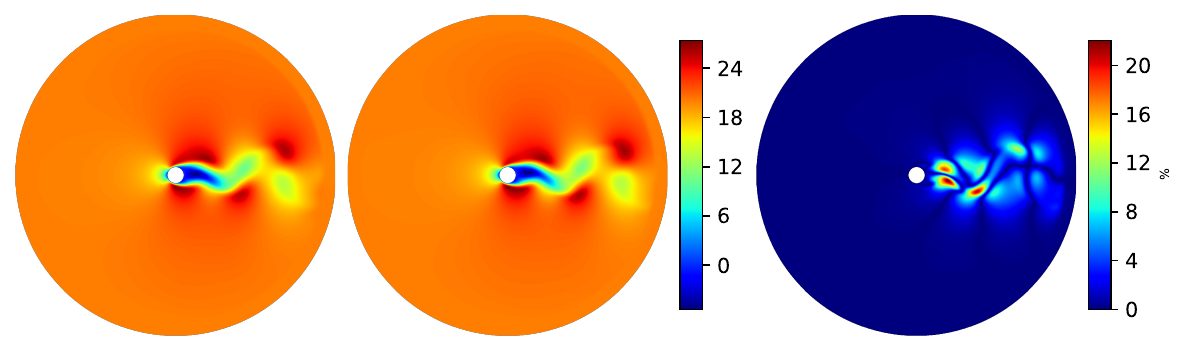}
    \caption{\(u\)-velocity snapshots at \(t=0, 1, 2\,\mathrm{s}\) (top to bottom). From left to right: PINN prediction, FEM reference, and normalized absolute error (\%). In each row, both fields use the FEM color scale}
    \label{fig:aeolian_contoursu}
\end{figure}

\begin{figure}[!htbp]
    \centering
    \includegraphics[width=1.0\linewidth]{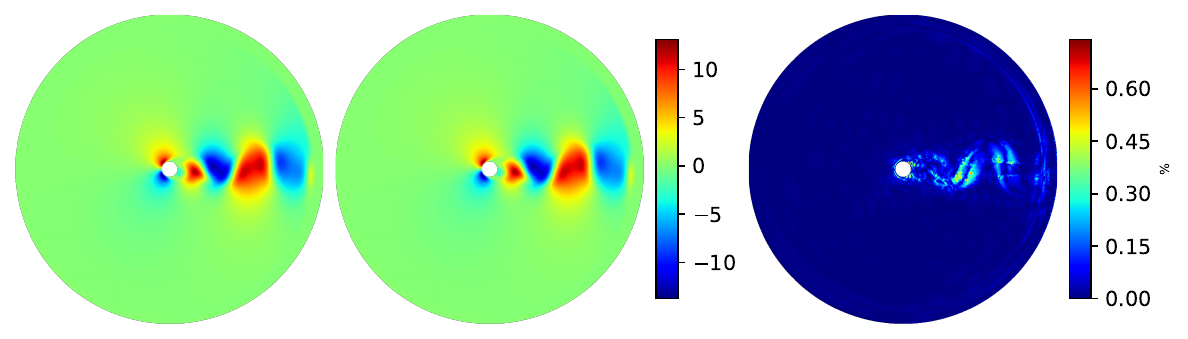}
    \includegraphics[width=1.0\linewidth]{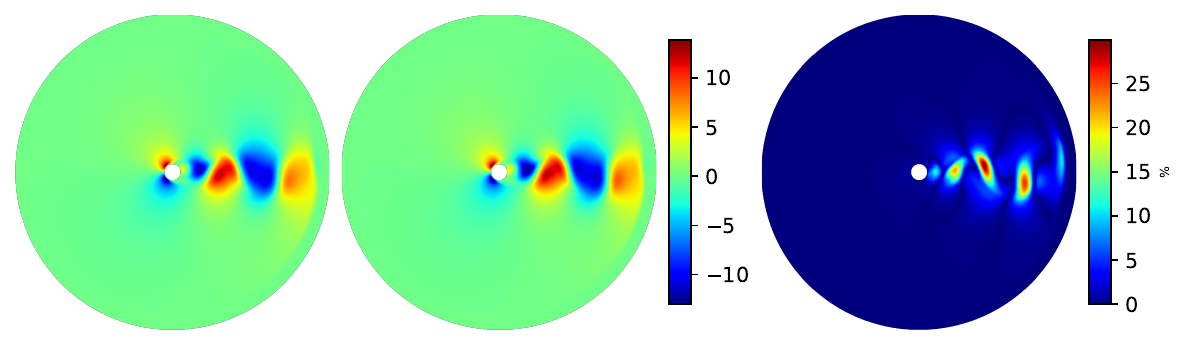}
    \includegraphics[width=1.0\linewidth]{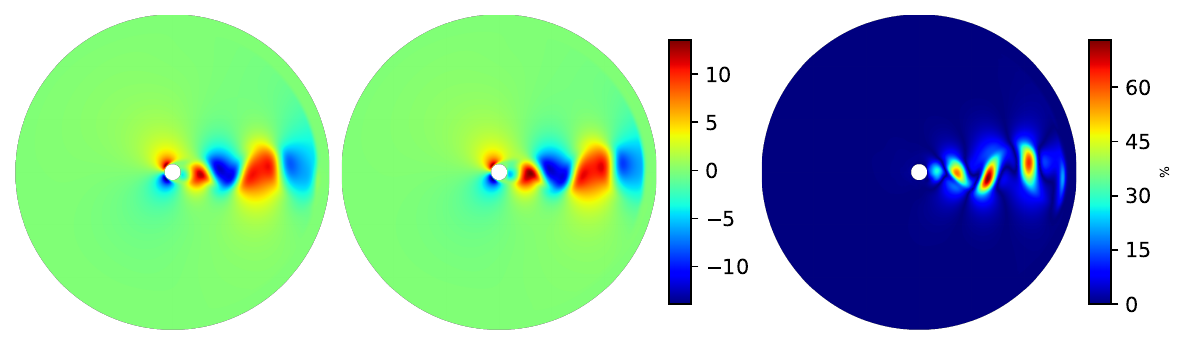}
    \caption{\(v\)-velocity snapshots at \(t=0, 1, 2\,\mathrm{s}\) (top to bottom). From left to right: PINN prediction, FEM reference, and normalized absolute error (\%). In each row, both fields use the FEM color scale}
    \label{fig:aeolian_contoursv}
\end{figure}

\begin{figure}[ht]
    \centering
    \includegraphics[width=1.0\linewidth]{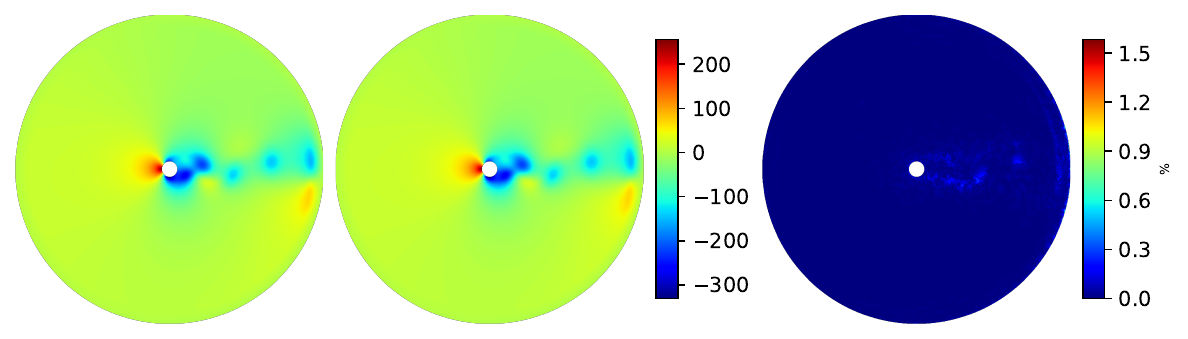}
    \includegraphics[width=1.0\linewidth]{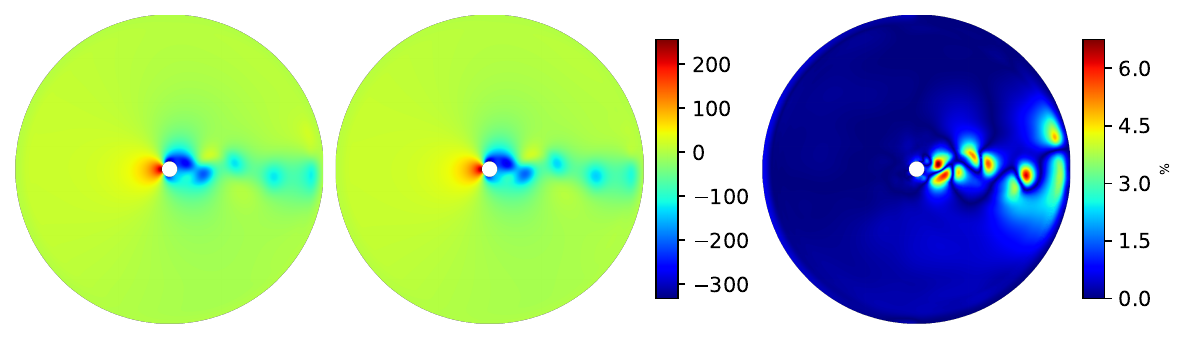}
    \includegraphics[width=1.0\linewidth]{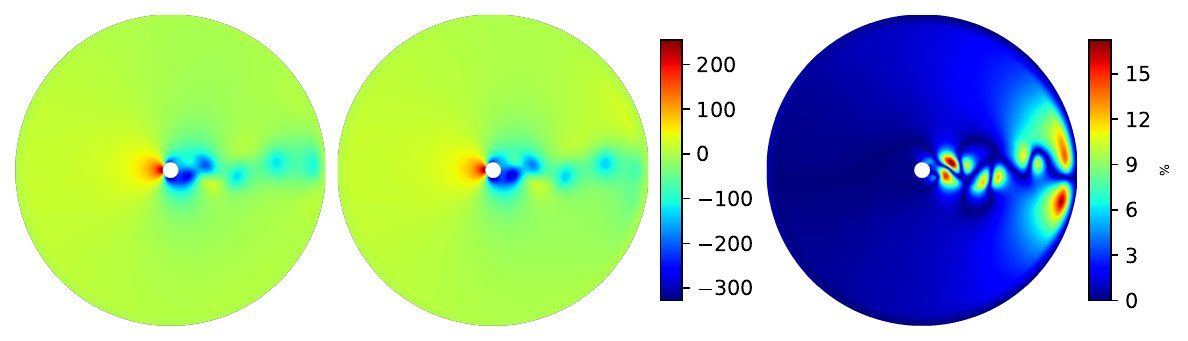}
    \caption{Pressure snapshots at \(t=0, 1, 2\,\mathrm{s}\) (top to bottom). From left to right: PINN prediction, FEM reference, and normalized absolute error (\%). In each row, both fields use the FEM color scale}
    \label{fig:aeolian_contoursp}
\end{figure}

To characterize the spatial representation of the solution, the FEM reference fields, PINN predictions, and normalized absolute errors are presented in Figures~\ref{fig:aeolian_contoursu}, \ref{fig:aeolian_contoursv}, and \ref{fig:aeolian_contoursp} for \(u\), \(v\), and \(p\), respectively. The selected instants are \(t=0\), \(1\), and \(2\,\mathrm{s}\). The initial instant assesses the ability of the neural representation to reproduce the FEM-based initial condition, whereas the subsequent instants illustrate the evolution of the spatial discrepancies as the transient flow develops.

The main wake structures are reproduced in both velocity components, although the discrepancies increase with time and are more pronounced for $v$. The error patterns are consistent with a relative displacement of the vortical structures. Pressure discrepancies are observed both within the flow domain and near the PML interface, with their spatial distribution changing over time. As quantified in Table~\ref{tab:aeolian_field_errors}, the relative $L^2$ error of $v$ increases from $3.63\times10^{-3}$ at $t=0$ to $1.07\times10^{-1}$ at $t=3\,\mathrm{s}$, with a corresponding maximum normalized error of $1.09$.

\begin{table}[!htbp]
\centering
\small
\caption{Relative \(L^2\) and \(L^\infty\) errors of the PINN solution with respect to the FEM reference at selected times of the aeolian-tone simulation. Errors are reported for the two velocity components and pressure.}
\label{tab:aeolian_field_errors}
\renewcommand{\arraystretch}{1.30}
\footnotesize
\setlength{\tabcolsep}{3pt}
\begin{tabular}{@{} c c c c c c c @{}}
\toprule
\textbf{Time (s)}
& \textbf{\(L^2(u)\)}
& \textbf{\(L^2(v)\)}
& \textbf{\(L^2(p)\)}
& \textbf{\(L^\infty(u)\)}
& \textbf{\(L^\infty(v)\)}
& \textbf{\(L^\infty(p)\)} \\
\midrule

\(0.0\)
& \(1.11\times10^{-3}\)
& \(3.63\times10^{-3}\)
& \(2.01\times10^{-3}\)
& \(1.33\times10^{-2}\)
& \(3.78\times10^{-2}\)
& \(1.70\times10^{-2}\) \\

\(1.0\)
& \(7.97\times10^{-3}\)
& \(2.67\times10^{-2}\)
& \(1.01\times10^{-2}\)
& \(9.13\times10^{-2}\)
& \(2.99\times10^{-1}\)
& \(6.79\times10^{-2}\) \\

\(2.0\)
& \(2.01\times10^{-2}\)
& \(6.87\times10^{-2}\)
& \(3.24\times10^{-2}\)
& \(2.19\times10^{-1}\)
& \(7.29\times10^{-1}\)
& \(1.72\times10^{-1}\) \\

\(3.0\)
& \(3.07\times10^{-2}\)
& \(1.07\times10^{-1}\)
& \(5.05\times10^{-2}\)
& \(3.17\times10^{-1}\)
& \(1.09\times10^{0}\)
& \(2.89\times10^{-1}\) \\

\bottomrule
\end{tabular}
\end{table}

\begin{figure}[!htbp]
  \centering
  \begin{subfigure}[b]{0.24\linewidth}
    \includegraphics[width=\linewidth]{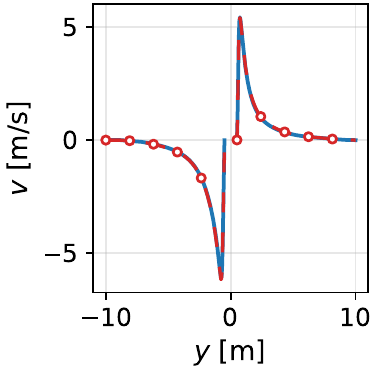}
    \phantomcaption
  \end{subfigure}\hfill
  \begin{subfigure}[b]{0.24\linewidth}
    \includegraphics[width=\linewidth]{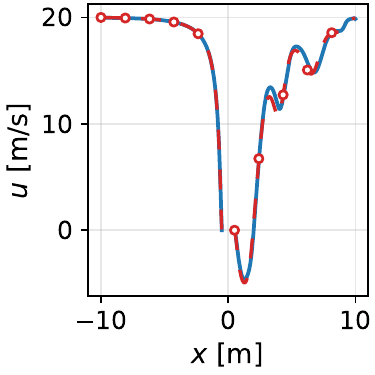}
    \phantomcaption
  \end{subfigure}\hfill
  \begin{subfigure}[b]{0.24\linewidth}
    \includegraphics[width=\linewidth]{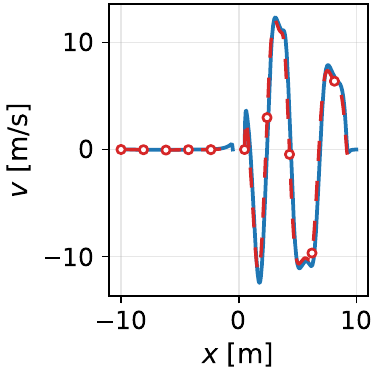}
    \phantomcaption
  \end{subfigure}\hfill
  \begin{subfigure}[b]{0.24\linewidth}
    \includegraphics[width=\linewidth]{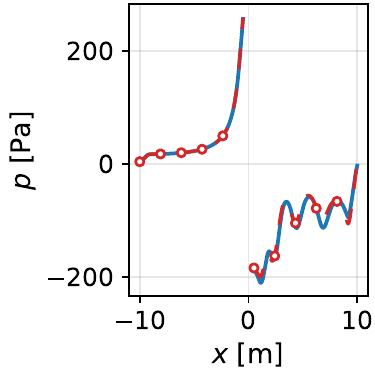}
    \phantomcaption
  \end{subfigure}

  \vspace{1ex}
  \begin{subfigure}[b]{0.24\linewidth}
    \includegraphics[width=\linewidth]{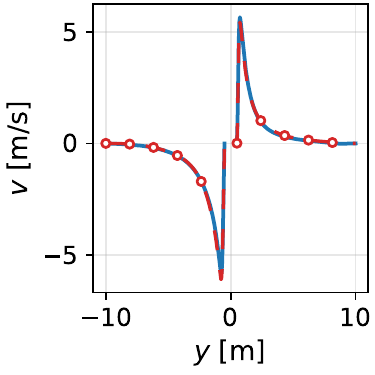}
    \phantomcaption
  \end{subfigure}\hfill
  \begin{subfigure}[b]{0.24\linewidth}
    \includegraphics[width=\linewidth]{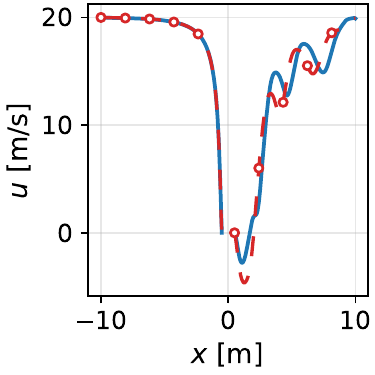}
    \phantomcaption
  \end{subfigure}\hfill
  \begin{subfigure}[b]{0.24\linewidth}
    \includegraphics[width=\linewidth]{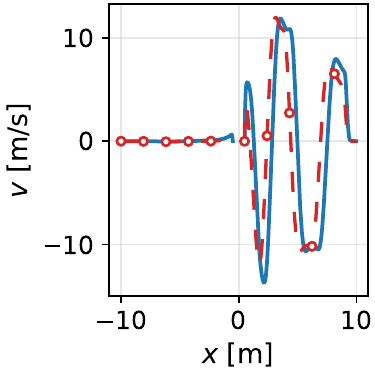}
    \phantomcaption
  \end{subfigure}\hfill
  \begin{subfigure}[b]{0.24\linewidth}
    \includegraphics[width=\linewidth]{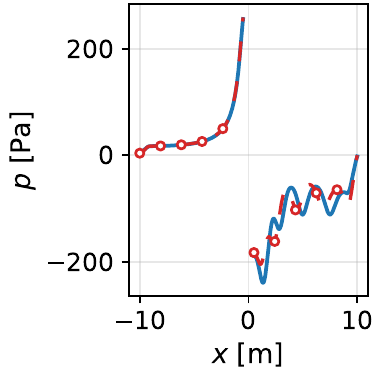}
    \phantomcaption
  \end{subfigure}
  \newline
  \includegraphics[width=0.3\linewidth]{8.profiles_legend.pdf}

  \caption{Comparison of FEM and PINN profiles at $t=1\,\mathrm{s}$ (top) and $t=3\,\mathrm{s}$ (bottom). From left to right: vertical $v$-velocity profile at $x=0$ and horizontal profiles of $u$, $v$, and $p$ at $y=0$}
  \label{fig:aeolian_cuts}
\end{figure}

Figure~\ref{fig:aeolian_cuts} compares vertical $v$-velocity profiles and horizontal profiles of $u$, $v$, and $p$ at $t=1$ and $3\,\mathrm{s}$. At $t=1\,\mathrm{s}$, FEM and PINN exhibit close agreement, whereas more pronounced differences appear at $t=3\,\mathrm{s}$, particularly in the wake downstream of the cylinder. The horizontal profiles reveal a relative streamwise displacement of the wake structures, while the agreement remains closer in regions away from the wake. 

\subsubsection{Temporal wake dynamics}
\begin{figure}[!htbp]
    \centering
    \includegraphics[width=0.24\linewidth]{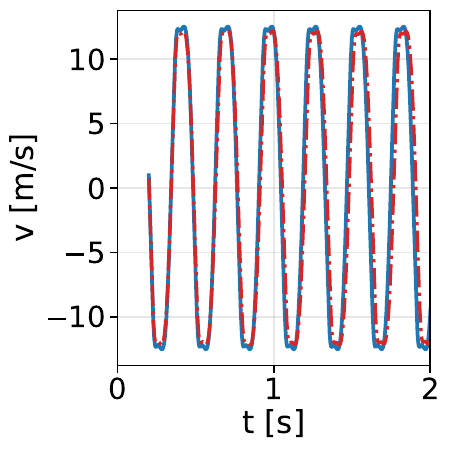}
    \includegraphics[width=0.24\linewidth]{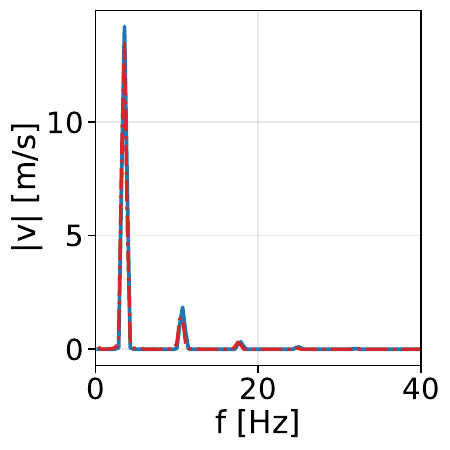}
    \includegraphics[width=0.24\linewidth]{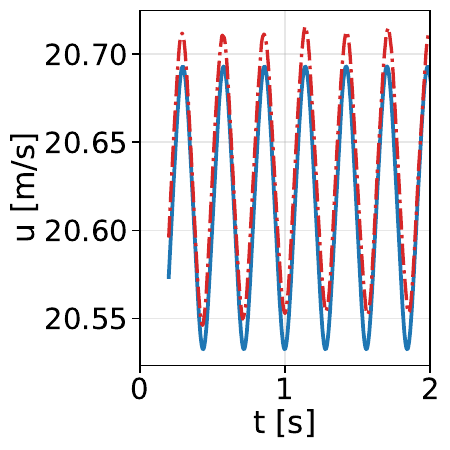}
    \includegraphics[width=0.24\linewidth]{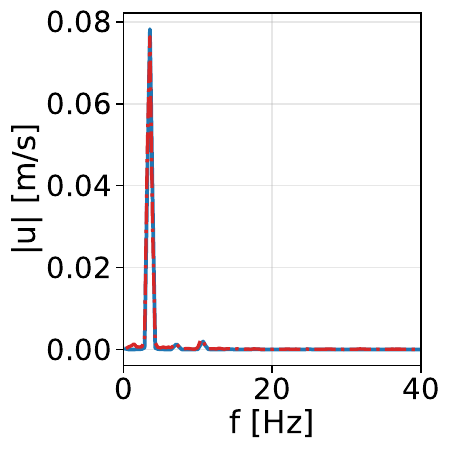}
    \includegraphics[width=0.3\linewidth]{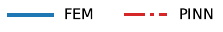}
    \caption{Velocity histories and Fourier spectra from FEM and PINN for $v$ at $(3,0)$ within the wake and $u$ at $(0,6)$ above the cylinder}
    \label{fig:aeolian_vel_fft}
\end{figure}

The temporal velocity signals obtained with FEM and PINN exhibit similar oscillatory behavior, although their agreement differs between the selected probes. Figure~\ref{fig:aeolian_vel_fft} compares the velocity
histories and Fourier spectra for $v$ at $(3,0)$,
within the wake, and $u$ at $(0,6)$, above the cylinder. The temporal histories are shown over $t\in[0.2,2.0]$~s, while the spectra are computed over $t\in[0.2,3.0]$~s. The $u$-velocity signals exhibit modest differences in their mean levels and amplitudes, whereas the wake $v$-velocity signals initially remain closely synchronized before developing a progressive phase offset.

Both methods identify the same resolved shedding frequency, $f_s\simeq3.570\,\mathrm{Hz}$, with a spectral resolution of approximately $\Delta f=0.357\,\mathrm{Hz}$. Using $D=1$ and $U=20$, the corresponding Strouhal number is $St=f_sD/U\simeq0.1785$. For incompressible flow past a circular cylinder at $Re=100$, reported values are typically around $St=0.16$--$0.17$~\cite{zhong2016}. Mittal and Tezduyar~\cite{MITTAL1998229} reported $St=0.170$ for a low-Mach compressible calculation at the same Reynolds number. Although the formulations differ, the present Strouhal number is broadly comparable to the reported reference values.

\subsubsection{Pressure spectra}
\begin{figure}[ht]
    \centering
    \includegraphics[width=0.4\linewidth]{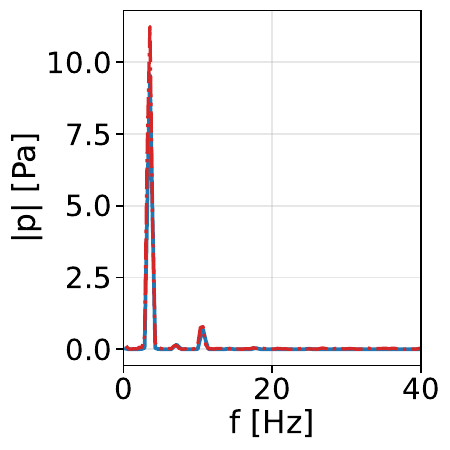}
    \includegraphics[width=0.4\linewidth]{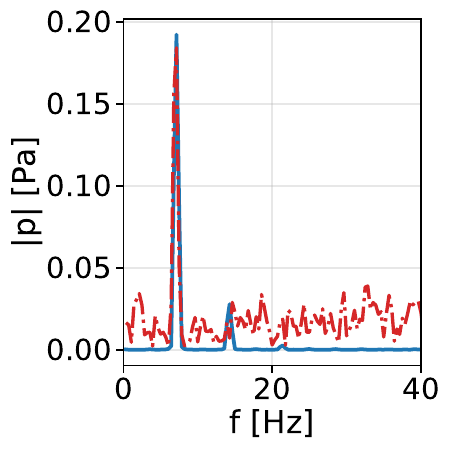}
    \hspace{0.4\linewidth}\includegraphics[width=0.3\linewidth]{16.fft_legend.pdf}
    \caption{Pressure Fourier spectra obtained with FEM and PINN at $(0,6)$ above the cylinder and $(-6,0)$ along the upstream centerline}
    \label{fig:aeolian_fft_p}
\end{figure}

The dominant pressure-spectrum component varies with probe location, occurring near $f_s\simeq 3.57$~Hz at $(0,6)$ above the cylinder and near $2f_s\simeq 7.14$~Hz at $(-6,0)$ along the upstream centerline. These spectra are compared in Figure~\ref{fig:aeolian_fft_p} over the interval $t\in[0.2,3.0]$~s. The other selected probes exhibit a similar location-dependent organization of the fundamental frequency and its harmonics. A component near $3f_s\simeq10.71\,\mathrm{Hz}$ is also present in both FEM and PINN spectra. This spatial distribution is consistent with the interpretation reported by Sekhavati et al.~\cite{SEKHAVATI2025114258}, who distinguish the dominant mechanical component associated with vortex shedding from lower-amplitude acoustic pressure fluctuations. In particular, the predominance of $2f_s$ at the upstream probes is consistent with the acoustic component identified in that work, while components near both \(f_s\) and \(2f_s\) are present in the spectra at probes above and diagonally upstream of the cylinder.

Table~\ref{tab:aeolian_pressure_spectrum} compares the dominant pressure-spectrum components at seven representative probes. FEM and PINN identify the same dominant frequency bins, whereas the corresponding spectral amplitudes differ by $4.19\%$--$24.92\%$, depending on the probe location.

\begin{table}[ht]
\centering
\small
\caption{Comparison of the dominant spectral components obtained from the FEM and PINN pressure signals at selected probes. Both methods identify the same dominant frequency bins. The relative amplitude difference is defined as $100|A_{\mathrm{PINN}}-A_{\mathrm{FEM}}|/A_{\mathrm{FEM}}$. Frequencies are evaluated over the common interval $t\in[0.2,3.0]$~s.}
\label{tab:aeolian_pressure_spectrum}
\renewcommand{\arraystretch}{1.30}
\begin{tabular}{@{} c c c c c c @{}}
\toprule
\textbf{Probe}
& \textbf{Component}
& \textbf{$f_{\mathrm{FEM}}=f_{\mathrm{PINN}}$ (Hz)}
& \textbf{$A_{\mathrm{FEM}}$ (Pa)}
& \textbf{$A_{\mathrm{PINN}}$ (Pa)}
& \textbf{$\Delta A$ (\%)} \\
\midrule

$(0,2)$
& $f_s$
& $3.570$
& $12.004$
& $12.739$
& $6.13$ \\

$(0,6)$
& $f_s$
& $3.570$
& $9.554$
& $11.242$
& $17.67$ \\

$(-2,0)$
& $2f_s$
& $7.140$
& $0.313$
& $0.286$
& $8.69$ \\

$(-4,0)$
& $2f_s$
& $7.140$
& $0.229$
& $0.203$
& $11.18$ \\

$(-6,0)$
& $2f_s$
& $7.140$
& $0.192$
& $0.184$
& $4.19$ \\

$(-3,3)$
& $f_s$
& $3.570$
& $3.904$
& $4.877$
& $24.92$ \\

$(3,0)$
& $2f_s$
& $7.140$
& $27.297$
& $23.673$
& $13.28$ \\

\bottomrule
\end{tabular}
\end{table}

The PINN exhibits an elevated spectral background relative to FEM at some probe locations, particularly visible in the lower-amplitude pressure spectrum at $(-6,0)$ in the right panel of Figure~\ref{fig:aeolian_fft_p}. Although the dominant peak remains clearly identifiable, the excess spectral content makes some secondary components less distinguishable when their amplitudes are comparable to this background. Thus, agreement in the dominant frequency bins does not necessarily imply comparable fidelity for lower-amplitude spectral content.

\subsubsection{Training sensitivity}
\begin{figure}[!htbp]
    \centering
    \includegraphics[width=0.99\linewidth]{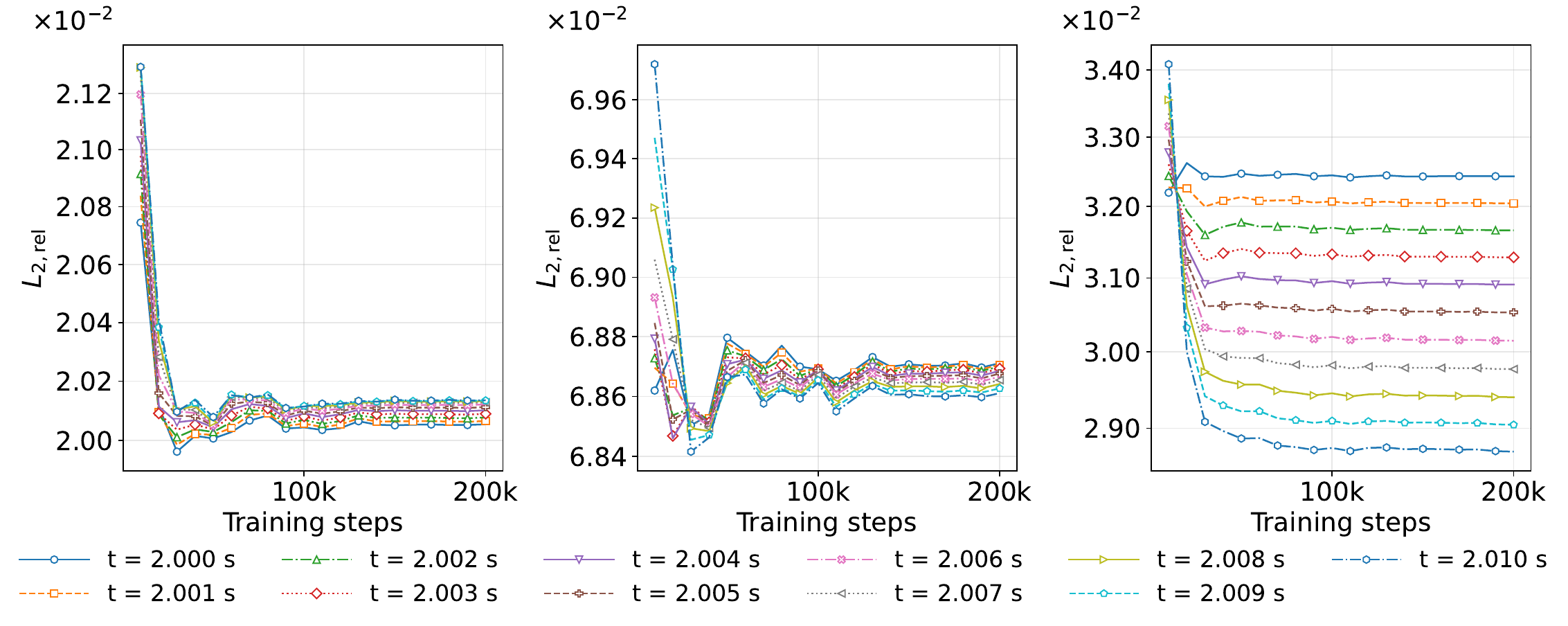}
    \caption{Evolution of the relative \(L^2\) error for \(u\) (left), \(v\) (center), and \(p\) (right) during the optimization of the representative temporal window \(t\in[2,2.01]\)~s}
    \label{fig:aeolian_l2_training}
\end{figure}

During the optimization of the representative temporal window $t\in[2.0,2.01]$~s, the velocity errors decrease substantially during the first $100\,000$ training steps, followed by smaller variations and fluctuations, as shown in Figure~\ref{fig:aeolian_l2_training}. For pressure, the errors at most evaluated times approach a plateau after approximately $70\,000$ steps, while the behavior at the initial evaluation time remains closer to that observed for the velocity components.

\begin{figure}[!htbp]
    \centering
    \includegraphics[width=0.32\linewidth]{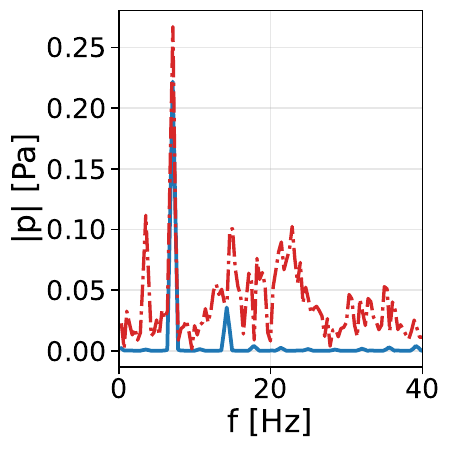}
    \includegraphics[width=0.32\linewidth]{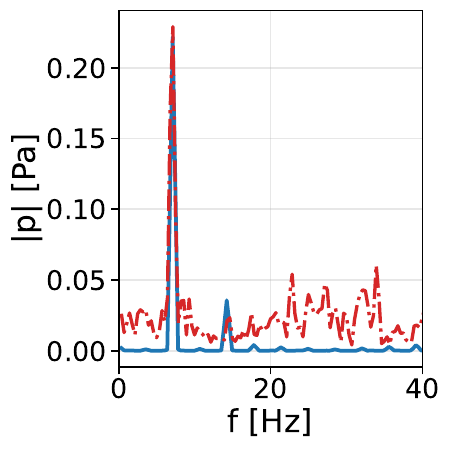}
    \includegraphics[width=0.32\linewidth]{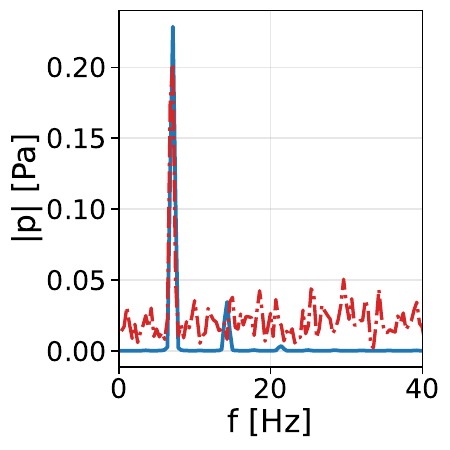}
    \includegraphics[width=0.3\linewidth]{16.fft_legend.pdf}
    \caption{ Pressure Fourier spectra at the probe \((-4,0)\) obtained from independent PINN simulations using $80\,000$, $120\,000$, and $200\,000$ training steps per temporal window, compared with the FEM reference. All spectra are evaluated over the common interval \(t\in[0.2,3.0]\) s using the same processing procedure}
    \label{fig:AEOLIAN_compepoch}
\end{figure}

Figure~\ref{fig:AEOLIAN_compepoch} compares the pressure spectra at $(-4,0)$ obtained from independent PINN simulations using $80\,000$, $120\,000$, and $200\,000$ training steps per temporal window, all evaluated over the common interval $t\in[0.2,3.0]$~s using the same spectral processing procedure. The dominant peak near $2f_s\simeq7.14$~Hz remains identifiable at all three training budgets, although its amplitude varies. Increasing the budget from $80\,000$ to $120\,000$ steps visibly reduces the pronounced excess spectral amplitudes relative to FEM, particularly between approximately 10 and 25~Hz. Increasing the budget further to $200\,000$ steps mainly redistributes the remaining background and secondary peaks, without a uniform reduction across the displayed frequency range. The elevated spectral background persists at all three training budgets. Thus, additional training can reduce or redistribute the excess spectral content, but the tested budgets do not establish monotonic convergence of the spectrum towards the FEM reference.

\subsubsection{Discussion}
Starting from the developed FEM state, the PINN sustains the main oscillatory wake structures and associated pressure fluctuations throughout the investigated interval using consecutive temporal windows with PML damping. This result is relevant in view of the documented difficulties of PINNs in recovering unsteady separated flows and extends the present assessment beyond the steady-flow benchmarks. Moreover, both the flow dynamics and pressure response are obtained directly from the coupled nonlinear isentropic equations, without introducing a separate linearized acoustic model. Raynaud et al.~\cite{RAYNAUD2022111271} reconstructed the periodic wake of a circular cylinder from simulated measurements using a ModalPINN with a truncated Fourier representation in time. In the present study, the shedding frequency is extracted from the predicted time histories. 

Although the dominant wake structures are reproduced, the instantaneous FEM--PINN discrepancies increase over time, particularly in the transverse velocity component within the wake, where the temporal signals also develop a progressive phase shift. Nevertheless, both methods identify the same resolved shedding-frequency bin and its principal harmonics, while the pressure spectra exhibit a comparable spatial organization of the dominant components. In particular, the predominance of $2f_s$ at the upstream probes is consistent with the acoustic contribution identified in the literature. Thus, agreement in the resolved dominant spectral characteristics can coexist with increasing instantaneous errors and phase differences, highlighting the complementary information provided by spatial, temporal, and spectral evaluations.

The spatial extent of the domain limits the acoustic assessment in the aeolian-tone benchmark. We use an outer radius of \(10D\) to keep the coupled PINN problem computationally manageable. Song et al.~\cite{SONG2024113319} evaluated far-field acoustic directivity on a circle of radius \(75D\) centered on a fixed cylinder using a cascaded lattice Boltzmann method with a PML. The present assessment is limited to vortex dynamics and associated pressure fluctuations within the compact domain. Extending the PINN solution to larger domains would require resolving the near-cylinder flow structures and the longer acoustic wavelengths over a greater spatial extent.

Agreement in the dominant frequency bins does not guarantee agreement in peak amplitudes or comparable fidelity for weaker components. At some probes, the elevated spectral background in the PINN makes secondary components harder to distinguish when their amplitudes are comparable to that background. At $(-4,0)$, the dominant peak remains identifiable at all three training budgets, but additional training does not uniformly reduce the spectral discrepancies relative to FEM. The diminishing reductions in field errors observed during training of the representative window (Figure~\ref{fig:aeolian_l2_training}) are therefore insufficient to judge spectral fidelity. The training budget should be assessed against the observables of interest.

\section{Conclusions}
\label{sec:6concl}

This study developed and implemented a PINN solver for isentropic Navier--Stokes flows using a normalized velocity--pressure formulation that retains the nonlinear pressure--density coupling. The solver was verified and evaluated through manufactured solutions, steady separated flows, and a transient cylinder-flow problem, with the corresponding incompressible formulation included for verification and comparison. For the steady MMS problems, the selected advanced training configurations reduced the relative $L^2$ errors to the order of $10^{-6}$, whereas the unsteady MMS results revealed that the effectiveness of training configurations varies across temporal horizons. In the BFS benchmark, the PINN reproduced the primary recirculation observables in both formulations with close agreement against FEM, including the formulation-dependent changes in the separated-flow structure, although localized secondary structures remained more challenging to resolve. Reusing the selected isentropic configuration for reference Mach numbers from 0.01 to 0.4 yielded FEM--PINN differences below 0.31\% in reattachment length without further tuning. In the aeolian-tone benchmark, starting from a developed FEM state, the solver sustained vortex shedding and the associated pressure fluctuations in a truncated domain using PML damping and sequential training over consecutive time windows. Despite increasing instantaneous discrepancies and phase differences, the dominant resolved spectral components and their spatial organization were recovered, while spectral amplitudes and weaker components exhibited lower fidelity. At the upstream probe examined, increasing the training budget reduced or redistributed excess spectral content, but the elevated spectral background persisted across the tested budgets.

The present results are restricted to two-dimensional configurations with a reference Reynolds number of $Re = 100$ and low to moderate Mach conditions (reference Mach numbers of 0.0583, 0.1, and 0.3 in the main isentropic benchmarks). Extension to three-dimensional, turbulent, or higher-Mach flows remains to be assessed. For the BFS and aeolian-tone benchmarks, accuracy is assessed relative to numerical FEM reference solutions. Although PML damping is incorporated into the governing residuals, its absorbing effectiveness has not been independently quantified through a controlled reflection analysis; future work will examine this aspect through dedicated wave-propagation benchmarks involving alternative boundary treatments. In addition, the compact domain adopted to keep the computational cost manageable means that the results establish the recovery of the principal wake dynamics and selected pressure-spectrum characteristics, but not the accuracy of acoustic-wave propagation into the far field.

The selected configurations were trained on a single GPU with at most 4~GB of memory, showing that the solver is practical under modest computational resources. This does not, however, establish computational competitiveness with FEM, and a systematic assessment of computational cost and scalability remains outside the scope of this study. More importantly, the results show that PINN fidelity depends on the physical observable considered: good agreement in global field errors or primary flow quantities does not necessarily imply comparable accuracy in localized structures, instantaneous evolution, or spectral amplitudes. These findings motivate more systematic, problem-dependent training and assessment procedures to improve the reliability, consistency, and reproducibility of PINN solutions for increasingly demanding flow problems.

\backmatter

\section*{Statements and Declarations}

\subsection*{Funding}

Tomás Gandara acknowledges doctoral scholarship support from Chile’s Agencia Nacional de Investigación y Desarrollo (ANID), Subdirección de Capital Humano, through the Beca de Doctorado en el Extranjero, Becas Chile, Convocatoria 2022 (folio 72220287).

\subsection*{Competing interests}

Ramon Codina is a member of the Advisory Board of \textit{Machine Learning for Computational Science and Engineering}. The authors declare no other competing interests.

\subsection*{Data availability}

The numerical data underlying the comparisons reported in this article are available from the corresponding author upon reasonable request.

\subsection*{Code availability}
The PINN solver is based on a modified version of the publicly available JAXPI library~\cite{wang2023expertsguidetrainingphysicsinformed}, whose license restricts redistribution of modified code; permission has been requested and, if granted, the implementation will be shared upon reasonable request.

\subsection*{Author contributions}
\noindent\textbf{T. G.:} 
Conceptualization, Formal analysis, Investigation, Methodology, Software, Validation, Visualization, Writing -- original draft, Writing -- review \& editing.

\noindent\textbf{R. C.:} 
Conceptualization, Formal analysis, Methodology, Supervision, Validation, Writing -- review \& editing.

\noindent\textbf{J. B.:} Conceptualization, Formal analysis, Methodology, Resources, Supervision, Writing -- review \& editing.

\edef\lastmaintable{\arabic{table}}
\begin{appendices}
\setcounter{table}{\lastmaintable}
\renewcommand{\thetable}{\arabic{table}}
\renewcommand{\theequation}{\Alph{section}.\arabic{equation}}

\renewcommand{\theHequation}{appendix.\Alph{section}.\arabic{equation}}

\section{MMS derivation}
\label{app:mms_derivation}

\subsection{Steady incompressible MMS}

For the steady incompressible formulation, the manufactured solution is defined from the streamfunction
\begin{equation}
\psi_{\mathrm{exact}}(x,y)
=
A\,q(x)q(y),
\end{equation}
with pressure field
\begin{equation}
p_{\mathrm{exact}}(x,y)
=
B\cos(\pi x)\cos(\pi y).
\end{equation}

The velocity components are obtained as
\begin{equation}
u_{\mathrm{exact}}
=
\frac{\partial\psi_{\mathrm{exact}}}{\partial y},
\qquad
v_{\mathrm{exact}}
=
-\frac{\partial\psi_{\mathrm{exact}}}{\partial x},
\end{equation}
and therefore satisfy $\nabla\cdot\mathbf{u}_{\mathrm{exact}}=0$ identically.

The manufactured body-force components are obtained by evaluating the steady incompressible momentum operator on the exact fields,
\begin{align}
f_{x,\mathrm{exact}}
&=
u_{\mathrm{exact}}\frac{\partial u_{\mathrm{exact}}}{\partial x}
+
v_{\mathrm{exact}}\frac{\partial u_{\mathrm{exact}}}{\partial y}
+
\frac{\partial p_{\mathrm{exact}}}{\partial x}
-
\frac{1}{\mathrm{Re}}\nabla^2u_{\mathrm{exact}},
\\
f_{y,\mathrm{exact}}
&=
u_{\mathrm{exact}}\frac{\partial v_{\mathrm{exact}}}{\partial x}
+
v_{\mathrm{exact}}\frac{\partial v_{\mathrm{exact}}}{\partial y}
+
\frac{\partial p_{\mathrm{exact}}}{\partial y}
-
\frac{1}{\mathrm{Re}}\nabla^2v_{\mathrm{exact}}.
\end{align}

\subsection{Unsteady incompressible MMS}
\label{subsec:MMS_incomp_unsteady}

The unsteady incompressible manufactured solution uses the same spatial construction together with the prescribed temporal dependence,
\begin{equation}
\psi_{\mathrm{exact}}(x,y,t)
=
A\,q(x)q(y)\,g_u(t),
\end{equation}
and
\begin{equation}
p_{\mathrm{exact}}(x,y,t)
=
B\cos(\pi x)\cos(\pi y)\,g_p(t).
\end{equation}

The velocity components are obtained from the streamfunction,
\begin{equation}
u_{\mathrm{exact}}
=
\frac{\partial\psi_{\mathrm{exact}}}{\partial y},
\qquad
v_{\mathrm{exact}}
=
-\frac{\partial\psi_{\mathrm{exact}}}{\partial x},
\end{equation}
and remain divergence-free for all \(t\).

The corresponding manufactured body-force components are obtained by evaluating the unsteady incompressible momentum operator on the exact fields,
\begin{align}
f_{x,\mathrm{exact}}
&=
\frac{\partial u_{\mathrm{exact}}}{\partial t}
+
u_{\mathrm{exact}}\frac{\partial u_{\mathrm{exact}}}{\partial x}
+
v_{\mathrm{exact}}\frac{\partial u_{\mathrm{exact}}}{\partial y}
+
\frac{\partial p_{\mathrm{exact}}}{\partial x}
-
\frac{1}{\mathrm{Re}}\nabla^2u_{\mathrm{exact}},
\\
f_{y,\mathrm{exact}}
&=
\frac{\partial v_{\mathrm{exact}}}{\partial t}
+
u_{\mathrm{exact}}\frac{\partial v_{\mathrm{exact}}}{\partial x}
+
v_{\mathrm{exact}}\frac{\partial v_{\mathrm{exact}}}{\partial y}
+
\frac{\partial p_{\mathrm{exact}}}{\partial y}
-
\frac{1}{\mathrm{Re}}\nabla^2v_{\mathrm{exact}}.
\end{align}

\subsection{Steady isentropic MMS}
\label{subsec:MMS_isen_steady}

For the steady isentropic formulation, the manufactured velocity field is defined from the velocity potential
\begin{equation}
\phi_{\mathrm{exact}}(x,y)
=
A\,q(x)q(y),
\end{equation}
with
\begin{equation}
u_{\mathrm{exact}}
=
\frac{\partial\phi_{\mathrm{exact}}}{\partial x},
\qquad
v_{\mathrm{exact}}
=
\frac{\partial\phi_{\mathrm{exact}}}{\partial y}.
\end{equation}

The divergence of the manufactured velocity field is
\begin{equation}
\nabla\cdot\mathbf{u}_{\mathrm{exact}}
=
\nabla^2\phi_{\mathrm{exact}},
\end{equation}
and is not identically zero.

The manufactured pressure perturbation is prescribed as
\begin{equation}
p_{\mathrm{exact}}(x,y)
=
B\cos(\pi x)\cos(\pi y).
\end{equation}

The corresponding thermodynamic pressure is
\begin{equation}
p_{\mathrm{abs,exact}}
=
p_0+p_{\mathrm{exact}},
\end{equation}
where \(p_0\) denotes the reference thermodynamic pressure used for the MMS. The density and speed of sound are recovered algebraically as
\begin{equation}
\rho_{\mathrm{exact}}
=
\left(
\frac{p_{\mathrm{abs,exact}}}{p_0}
\right)^{1/\gamma},
\qquad
c_{\mathrm{exact}}^2
=
\gamma
\frac{p_{\mathrm{abs,exact}}}{\rho_{\mathrm{exact}}}.
\end{equation}

The manufactured momentum source terms are obtained by evaluating the steady isentropic momentum operator on the exact fields,
\begin{align}
f_{x,\mathrm{exact}}
&=
\rho_{\mathrm{exact}}
\left(
u_{\mathrm{exact}}\frac{\partial u_{\mathrm{exact}}}{\partial x}
+
v_{\mathrm{exact}}\frac{\partial u_{\mathrm{exact}}}{\partial y}
\right)
+
\frac{\partial p_{\mathrm{exact}}}{\partial x}
\notag\\
&\quad -\frac{1}{\mathrm{Re}}\nabla^2u_{\mathrm{exact}}
-
\frac{1}{3\mathrm{Re}}
\frac{\partial}{\partial x}
\left(\nabla\cdot\mathbf{u}_{\mathrm{exact}}\right),
\\
f_{y,\mathrm{exact}}
&=
\rho_{\mathrm{exact}}
\left(
u_{\mathrm{exact}}\frac{\partial v_{\mathrm{exact}}}{\partial x}
+
v_{\mathrm{exact}}\frac{\partial v_{\mathrm{exact}}}{\partial y}
\right)
+
\frac{\partial p_{\mathrm{exact}}}{\partial y}
\notag\\
&\quad -\frac{1}{\mathrm{Re}}\nabla^2v_{\mathrm{exact}}
-
\frac{1}{3\mathrm{Re}}
\frac{\partial}{\partial y}
\left(\nabla\cdot\mathbf{u}_{\mathrm{exact}}\right).
\end{align}

Because the manufactured fields do not in general satisfy the homogeneous pressure-based continuity equation, the corresponding manufactured continuity source is defined as
\begin{equation}
S_{\mathrm{exact}}
=
\frac{1}{c_{\mathrm{exact}}^2}
\left(
u_{\mathrm{exact}}\frac{\partial p_{\mathrm{exact}}}{\partial x}
+
v_{\mathrm{exact}}\frac{\partial p_{\mathrm{exact}}}{\partial y}
\right)
+
\rho_{\mathrm{exact}}\nabla\cdot\mathbf{u}_{\mathrm{exact}}.
\end{equation}

\subsection{Unsteady isentropic MMS}
\label{subsec:MMS_isen_unsteady}

The unsteady isentropic manufactured solution is constructed from the same spatial potential and pressure fields as the steady case, together with the prescribed temporal dependence,
\begin{equation}
\phi_{\mathrm{exact}}(x,y,t)
=
A\,q(x)q(y)\,g_u(t),
\end{equation}
and
\begin{equation}
p_{\mathrm{exact}}(x,y,t)
=
B\cos(\pi x)\cos(\pi y)\,g_p(t).
\end{equation}

The velocity components are given by
\begin{equation}
u_{\mathrm{exact}}
=
\frac{\partial\phi_{\mathrm{exact}}}{\partial x},
\qquad
v_{\mathrm{exact}}
=
\frac{\partial\phi_{\mathrm{exact}}}{\partial y}.
\end{equation}

The thermodynamic pressure is reconstructed as
\begin{equation}
p_{\mathrm{abs,exact}}
=
p_0+p_{\mathrm{exact}},
\end{equation}
and the density and speed of sound are recovered according to
\begin{equation}
\rho_{\mathrm{exact}}
=
\left(
\frac{p_{\mathrm{abs,exact}}}{p_0}
\right)^{1/\gamma},
\qquad
c_{\mathrm{exact}}^2
=
\gamma
\frac{p_{\mathrm{abs,exact}}}{\rho_{\mathrm{exact}}}.
\end{equation}

The exact initial conditions are prescribed for the independent solution variables at \(t=0\),
\begin{equation}
u_{\mathrm{exact}}(\mathbf{x},0),
\qquad
v_{\mathrm{exact}}(\mathbf{x},0),
\qquad
p_{\mathrm{exact}}(\mathbf{x},0).
\end{equation}

The manufactured momentum source terms are obtained by evaluating the unsteady isentropic momentum operator on the exact fields,
\begin{align}
f_{x,\mathrm{exact}}
&=
\rho_{\mathrm{exact}}
\left(
\frac{\partial u_{\mathrm{exact}}}{\partial t}
+
u_{\mathrm{exact}}\frac{\partial u_{\mathrm{exact}}}{\partial x}
+
v_{\mathrm{exact}}\frac{\partial u_{\mathrm{exact}}}{\partial y}
\right)
\nonumber\\
&\quad
+
\frac{\partial p_{\mathrm{exact}}}{\partial x}
-
\frac{1}{\mathrm{Re}}\nabla^2u_{\mathrm{exact}}
-
\frac{1}{3\mathrm{Re}}
\frac{\partial}{\partial x}
\left(\nabla\cdot\mathbf{u}_{\mathrm{exact}}\right),
\\
f_{y,\mathrm{exact}}
&=
\rho_{\mathrm{exact}}
\left(
\frac{\partial v_{\mathrm{exact}}}{\partial t}
+
u_{\mathrm{exact}}\frac{\partial v_{\mathrm{exact}}}{\partial x}
+
v_{\mathrm{exact}}\frac{\partial v_{\mathrm{exact}}}{\partial y}
\right)
\nonumber\\
&\quad
+
\frac{\partial p_{\mathrm{exact}}}{\partial y}
-
\frac{1}{\mathrm{Re}}\nabla^2v_{\mathrm{exact}}
-
\frac{1}{3\mathrm{Re}}
\frac{\partial}{\partial y}
\left(\nabla\cdot\mathbf{u}_{\mathrm{exact}}\right).
\end{align}

The manufactured continuity source is
\begin{equation}
S_{\mathrm{exact}}
=
\frac{1}{c_{\mathrm{exact}}^2}
\left(
\frac{\partial p_{\mathrm{exact}}}{\partial t}
+
u_{\mathrm{exact}}\frac{\partial p_{\mathrm{exact}}}{\partial x}
+
v_{\mathrm{exact}}\frac{\partial p_{\mathrm{exact}}}{\partial y}
\right)
+
\rho_{\mathrm{exact}}\nabla\cdot\mathbf{u}_{\mathrm{exact}}.
\end{equation}

\section{MMS unsteady extended ablation}
\label{app:mms_unsteady_extended_ablation}

At \(T=0.1\), Fourier embeddings and causal weighting individually reduce the global RMS relative to the common SOAP--NTK configuration. However, their combination does not provide an additive improvement: the configuration with causal weighting alone gives the lowest global RMS, despite the combined configuration providing lower errors for the velocity fields. The results are presented in Table~\ref{tab:mms_unsteady_feature_interaction}. This example illustrates the redistribution of accuracy among the predicted variables and the non-additive interaction between training extensions. Further tests with RWF, GradNorm, and Modified MLP showed similarly configuration-dependent behavior, supporting the use of selected representative configurations rather than a universal ranking of individual techniques.

\begin{table}[!htbp]
\centering
\small
\caption{Illustrative sensitivity to selected training extensions for the isentropic unsteady MMS problem at \(T=0.1\). All cases use the same \(5\times64\) MLP, SOAP optimizer, NTK-based loss weighting, and \(150\,000\) training steps. The Advanced case corresponds to the configuration selected at \(T=0.25\), while A1--A3 add Fourier features, causal weighting, or both. The reported values are temporal RMS errors computed over 11 uniformly distributed evaluation times.}
\label{tab:mms_unsteady_feature_interaction}
\renewcommand{\arraystretch}{1.3}
\begin{tabular}{@{} l c c c c c c @{}}
\toprule
\textbf{Case}
& \textbf{FF}
& \textbf{Causal}
& \textbf{\(\mathrm{RMS}_t[L^2(u)]\)}
& \textbf{\(\mathrm{RMS}_t[L^2(v)]\)}
& \textbf{\(\mathrm{RMS}_t[L^2(p)]\)}
& \textbf{\(\mathrm{RMS}_{\mathrm{global}}\)} \\
\midrule

Advanced
& --
& --
& \(9.78\times10^{-5}\)
& \(1.42\times10^{-4}\)
& \(2.33\times10^{-3}\)
& \(1.35\times10^{-3}\) \\

A1
& \(\checkmark\)
& --
& \(1.15\times10^{-4}\)
& \(1.16\times10^{-4}\)
& \(2.01\times10^{-3}\)
& \(1.16\times10^{-3}\) \\

A2
& --
& \(\checkmark\)
& \(1.29\times10^{-4}\)
& \(1.13\times10^{-4}\)
& \(1.40\times10^{-3}\)
& \(8.17\times10^{-4}\) \\

A3
& \(\checkmark\)
& \(\checkmark\)
& \(9.62\times10^{-5}\)
& \(8.12\times10^{-5}\)
& \(2.23\times10^{-3}\)
& \(1.29\times10^{-3}\) \\

\bottomrule
\end{tabular}
\end{table}

\section{BFS isentropic Mach-number transfer}
\label{app:bfs_ma_transfer}

The transferability of the PINN training configuration selected for $\mathrm{Ma}=0.3$ is examined by considering additional reference Mach numbers while keeping the nominal Reynolds number fixed at $Re_L=100$. The same network architecture, training strategy, and hyperparameters are employed without further case-specific tuning. Table~\ref{tab:bfs_ma_transfer} presents the reattachment length $x_r/S$ predicted by FEM and PINN for Mach numbers ranging from 0.01 to 0.4, together with their relative percentage differences.

\begin{table}[htbp]
\centering
\caption{Reattachment length $x_r/S$ for the isentropic BFS at different reference Mach numbers, with $Re_L=100$. The relative difference is computed with respect to the FEM prediction.}
\label{tab:bfs_ma_transfer}
\begin{tabular}{lccc}
\toprule
$\mathrm{Ma}_{\mathrm{ref}}$
& FEM $x_r/S$
& PINN $x_r/S$
& Diff. (\%) \\
\midrule
0.01 & 5.4181 & 5.4254 & 0.1345 \\
0.05 & 5.4284 & 5.4391 & 0.1984 \\
0.10 & 5.4607 & 5.4687 & 0.1466 \\
0.20 & 5.5936 & 5.6071 & 0.2419 \\
0.30 & 5.8288 & 5.8361 & 0.1251 \\
0.40 & 6.1922 & 6.2113 & 0.3095 \\
\bottomrule
\end{tabular}
\end{table}

The relative differences remain below 0.31\% for all the Mach numbers considered, indicating that the selected PINN configuration maintains a consistent accuracy in predicting the reattachment length across the investigated range. Both solvers predict a monotonic increase in $x_r/S$ with the reference Mach number under the prescribed isentropic flow conditions. These results support the transferability of the selected training configuration for the present BFS benchmark, without requiring further hyperparameter adjustments.

\end{appendices}

\bibliography{cite}
\end{document}